\documentclass[12pt,letterpaper]{article}
\usepackage[utf8]{inputenc}
\usepackage{lmodern}
\usepackage{geometry}
\usepackage{color}
\usepackage{float,placeins}
\usepackage{amsmath,amsthm,amssymb}
\usepackage{graphicx,booktabs,needspace}
\usepackage[authoryear]{natbib}

\usepackage{caption}
\usepackage{setspace,url,fullpage}
\usepackage[multiple]{footmisc}

\newtheorem{theorem}{Theorem}[section]

\newtheorem{corollary}[theorem]{Corollary}
\newtheorem{proposition}[theorem]{Proposition}
\newtheorem{definition}[theorem]{Definition}
\newtheorem{lemma}[theorem]{Lemma}

\usepackage[hypertexnames=false,colorlinks=true,linkcolor=blue,filecolor=blue,citecolor=blue,urlcolor=blue]{hyperref}
\usepackage{mathtools}
\usepackage{enumitem}
\DeclareUnicodeCharacter{FF0C}{,}
\numberwithin{equation}{section}
\newcommand{\E}{\mathbb E}
\newcommand{\ind}{\mathbf 1}

\newcommand{\dd}{\,\mathrm d}
\newcommand{\Pp}{\mathbb P}
\newcommand{\Id}{\mathrm{Id}}
\newcommand{\papertitle}{Ramsey Taxation and Public Debt in Continuous Time}
\newcommand{\authorone}{Weijian Li}
\newcommand{\authortwo}{Haozhe Wu}
\newcommand{\authorthree}{Shenghao Zhu}

\hypersetup{
  pdftitle={Ramsey Taxation and Public Debt in Continuous Time},
  pdfsubject={Version 64, December 20, 2026},
  pdfauthor={Weijian Li; Haozhe Wu; Shenghao Zhu},
  pdfkeywords={Ramsey taxation, public debt, fiscal insurance, incomplete markets, commitment, stationary distributions}
}

\begin{document}
	\newgeometry{margin=1in}
	\begingroup
	\singlespacing
	\hypersetup{urlcolor=black}
	\urlstyle{same}

	\title{\fontsize{17.28}{21}\selectfont\bfseries\papertitle}
	\author{%
		\normalsize
		\begin{tabular}[t]{@{}c@{}}
			\authorone\\
			National School of Development, Peking University\\
			Beijing, China\\[0.3em]
			\authortwo\\
			National School of Development, Peking University\\
			Beijing, China\\[0.3em]
			\authorthree\thanks{\href{mailto:zhushenghao@yahoo.com}{\nolinkurl{zhushenghao@yahoo.com}}}\\
			Department of Economics\\
			University of International Business and Economics\\
			Beijing, China
		\end{tabular}%
	}
	\date{\normalsize December 20, 2026}
	\maketitle
    \vspace{-0.45cm}

	\begin{abstract}
Can a government insure itself against spending shocks by accumulating risk-free assets?
We study continuous-time Ramsey taxation with full commitment, Markov spending, and a
single short-term risk-free account. With quasi-linear preferences and a finite limit
on public assets, we give a condition on spending transitions under which the effects
of initial debt vanish in finite time. Optimal debt paths facing the same spending
history meet almost surely and coincide thereafter. The joint distribution of debt and spending
converges exponentially to a unique stationary law. With constant relative risk
aversion, interest income on a fixed stock of assets can rise with spending and
cover it in every state without labor taxes. Past promises determine how much
of its wealth a government can use. In our baseline economy, two governments
at the asset limit face the same high spending. One must retain all its assets
to honor an inherited promise. The other optimally draws them down when it can choose
its initial promise. We establish sufficient conditions for an optimum and bound
long-run average interest rates. Near the first best, the welfare loss is quadratic in
the debt gap under an inherited promise supporting constant debt. Choosing the initial
promise reduces the loss to cubic order. Local simulations show progressively slower
adjustment as the gap narrows.
\end{abstract}


	\restoregeometry
	\endgroup
	\onehalfspacing

\section{Introduction}\label{sec:intro}

Two governments hold the same stock of assets, the most either can sustain.
Both face high spending today and the same distribution of future spending.
Will they draw down their assets? In our baseline economy, one must keep its
entire stock intact. It entered the high-spending state from a low-spending
state and must honor the consumption promise it made for that transition.
The other government makes its first fiscal plan today. It draws down assets
under every optimal plan.

This example raises three questions. Can a government eliminate distortionary
taxes by accumulating only risk-free assets?
Does its balance sheet tell us how much of those assets it can use when spending
rises? How long do inherited debt and promises affect fiscal policy, and how
much welfare do households lose as a result?

In \citet{source4}, borrowing to smooth taxes gives temporary spending increases
lasting effects on public debt. State-contingent claims allow the government in
\citet{lucas-stokey-1983} to arrange in advance to repay less when fiscal needs
are high. Restricting borrowing to risk-free debt, \citet{source3} recover a
version of the random-walk prediction for taxes. In their quasi-linear economy
with natural limits, a government can accumulate enough assets to finance peak
spending out of interest income and rebate excess earnings in other states
through lump-sum transfers.

The timing and use of interest income matter for fiscal insurance. Without lump-sum transfers, returning
wealth to households can require distortionary labor subsidies, as
\citet*{source10} show. \citet{bhandari-evans-golosov-sargent-2017} relate the
government's long-run portfolio to the fiscal risks it can hedge and study how
quickly debt reverts to its mean. Here a spending shock leaves the balance of
the risk-free account unchanged but can immediately alter the rate it earns
thereafter. A government may thus earn more on its assets precisely when it
needs the revenue.

We study a continuous-time economy with a representative household and exogenous
spending that follows a finite-state Markov chain. The government commits at
date zero to a contingent plan for labor taxes and short-term risk-free debt.
It can subsidize labor but cannot levy lump-sum taxes or make lump-sum transfers.

Future taxes affect both primary surpluses and the marginal utility households
attach to consumption when those surpluses accrue. Which promises can the
government afford to keep? \citet{kydland-prescott-1980} determine recursively
which combinations of capital and past marginal utility admit an equilibrium
continuation. \citet{judd-feng-yeltekin-muller-2024} compute endogenous debt
limits when the government can choose spending. We characterize feasible pairs of debt and promised
marginal utility in each spending state.

\citet*{jiang-sargent-wang-2025,jiang-sargent-wang-2026} show how short-term
debt and a tax rate set by the preceding government can implement a Ramsey
plan. In their deterministic continuous-time formulation, cumulative liabilities
times marginal utility serve as the endogenous state. We take full commitment
as given and study what a government inherits at a random spending transition.
The government chooses initial marginal utility only once. Under
\emph{synchronized resets}, the plan fixes at each regime entry the proportional
change in marginal utility for each possible next switch. At that switch,
debt is continuous and the government must deliver the promised marginal utility.

With quasi-linear preferences the interest rate equals the discount rate.
We impose a finite limit on public assets. Suppose the spending chain is
irreducible and every lower state can jump directly to the highest spending
state. Optimal debt starting in the interior almost surely never reaches the
borrowing limit but reaches the asset limit in finite time. Consider two
economies that differ only in initial debt and face the same spending path.
Their debt paths preserve their order. By the time the more indebted government
reaches the asset limit, the paths must have met. Taxes and debt coincide
thereafter. The joint law of spending and debt converges uniformly and
exponentially in total variation to a unique stationary distribution.

With constant relative risk aversion, the interest rate enters the
government budget and the household Euler equation with opposite signs.
The interest terms cancel in the dynamics of debt times marginal utility,
which we call effective debt. In one example
without rate bounds, every sequence of policies approaching the welfare
supremum requires interest rate spikes of both signs, and no policy attains
the supremum.

With synchronized resets, bounds on rates and promises, and limited household
borrowing capacity, an optimum exists whenever a feasible plan exists.
Under additional regularity conditions, an optimal plan with a free initial
promise can keep both rates and promises uniformly away from their bounds
only at the first best. We also bound long-run average rates. Any shortfall
from the discount rate reflects jumps in marginal utility at spending transitions.

In our baseline economy, interest income on a fixed stock of assets exactly
covers spending in both states at zero labor taxes. The government can
therefore implement the first best using only a risk-free account. In a
second economy the two states require different asset holdings at zero taxes.
Debt continuity then rules out the first best.

Near the baseline first best, choosing initial marginal utility offsets the
first-order effect of inherited debt on effective debt. The welfare loss is
cubic in the initial debt gap. It would be quadratic if the government
inherited the promise that supports constant debt at its initial level.
Both governments can adjust debt after entry.

Debt can adjust rapidly when the government chooses its initial promise.
In a separate local simulation with inherited tax-smoothing promises, the
median time needed to halve the debt gap roughly doubles with each successive
halving. For the inherited promises in the welfare comparison, we prove that
no uniform exponential rate of mean-square convergence holds near the first best.

Section~\ref{sec:model-general} presents the economy.
Sections~\ref{sec:quasi-linear-results} and~\ref{sec:general-utility-results}
study the two preference specifications. Section~\ref{sec:simulation} examines
fiscal insurance, welfare and debt adjustment.

\section{Model and General Setup}\label{sec:model-general}

Time is continuous, $t\in[0,\infty)$. The economy consists of a continuum of households of measure one.
The representative household initially holds $b_0$ units of government debt and supplies labor at rate
$l_t$. One unit of labor produces one unit of output, yielding the resource constraint $c_t+G_t=l_t$.
The government finances expenditures through labor income taxes and short-term risk-free bonds. At the
instantaneous risk-free rate $r_t$, a bond of maturity $dt$ has price $e^{-r_tdt}=1-r_tdt+o(dt)$.

Government expenditure takes values in
\begin{equation}
\mathcal G=\{g_1,\ldots,g_m\},\qquad 0<g_1<\cdots<g_m,\quad m\ge2.
\label{eq:generator}
\end{equation}
Write $G_t=g_{I_t}$, where $I_t$ is a continuous-time Markov chain with generator $Q=(q_{ij})$ satisfying
\begin{equation}
q_{ij}\ge0\quad(i\ne j),\qquad q_{ii}=-\sum_{j\ne i}q_{ij}.
\label{eq:transition}
\end{equation}
Let $a_i=-q_{ii}$ and $a_{\max}=\max_i a_i<\infty$. The chain has finitely many actual jumps on every
finite time interval almost surely.

The transition matrix is $e^{tQ}$. When $Q$ is irreducible, it has a unique stationary row vector $\nu$,
with $\nu Q=0$, $\nu_i>0$ and $\sum_i\nu_i=1$. Initial expenditure may have any distribution. In
general, $\mathbb E_iG_t=(e^{tQ}g)_i$, where $g=(g_1,\ldots,g_m)^\top$. Online Appendix~\ref*{app:ql-impl}
records the finite-chain probability facts.

The expenditure chain generates the completed, right-continuous natural filtration $\mathbb F^I$ on the
canonical path space $D([0,\infty);\{1,\ldots,m\})$. Policies depend on observed regime histories. Under
each admissible enlargement of the filtration, the conditional transition intensities remain $q_{ij}$.

Define transition counts and compensated counts by
\begin{equation}
N_{ij}(t)=\sum_{0<s\le t}\mathbf1_{\{I_{s-}=i,I_s=j\}},\qquad
\widetilde N_{ij}(t)=N_{ij}(t)-\int_0^t\mathbf1_{\{I_{s-}=i\}}q_{ij}\,ds.
\label{eq:comp-count}
\end{equation}
Each $\widetilde N_{ij}$ is a locally square-integrable martingale. Distinct actual transition counts
have no simultaneous jumps, and $dG_t=\sum_{i\ne j}(g_j-g_i)dN_{ij}(t)$. Flow integrals may use $G_t$ or
$G_{t-}$; stochastic jump integrands are predictable.

\subsection{Households}\label{sec:common-households}
Given the tax process, government expenditure and risk-free interest rate, the representative household
chooses consumption, labor and bond holdings to maximize
\begin{equation}
\mathcal U_0(c,l)=\mathbb E\int_0^\infty e^{-\rho t}[u(c_t)-h(l_t)]dt,
\qquad \rho>0.
\label{eq:household-utility}
\end{equation}
Consumption utility $u$ is increasing, concave and continuously differentiable on $(0,\infty)$, and
labor disutility $h$ is increasing, strictly convex and continuously differentiable on $[0,\infty)$. The
household enters with bond holdings $b_0$. A positive position $b_t$ represents a claim on the
government. The household budget constraint is
\begin{equation}
db_t=[r_tb_t+(1-\tau_t)l_t-c_t]dt.
\label{eq:household-budget}
\end{equation}
An admissible plan consists of progressively measurable consumption and labor processes with $c_t>0$ and
$l_t\geq0$ almost everywhere, and an adapted, absolutely continuous bond position satisfying \eqref{eq:household-budget} and
the pathwise no-Ponzi condition
\begin{equation}
\mathbb P\!\left(\liminf_{T\to\infty}e^{-\int_0^T r_s\,ds}\,b_T\geq0\right)=1.
\label{eq:unres-npz}
\end{equation}
Each household takes taxes and prices as given and compares plans with the same initial wealth $b_0$. At
finite dates the household can borrow subject to its budget and the pathwise solvency condition.
Sections~\ref{sec:quasi-linear-results} and~\ref{sec:general-utility-results} specify the integrability
conditions for each preference class. Resource feasibility and market clearing apply to the equilibrium
allocation.

The household maximizes \eqref{eq:household-utility} over all admissible plans. An interior optimum satisfies the intratemporal
first-order condition and the Euler equation for risk-free bonds,
\begin{equation}
(1-\tau_t)u'(c_t)=h'(l_t),\qquad
 \mathbb E_t[du'(c_t)]=(\rho-r_t)u'(c_t)dt.
\label{eq:household-foc}
\end{equation}

\subsection{The Government's Full-Commitment Problem}\label{sec:common-government}\label{sec:common-primal}
Government debt $B_t$ is positive for net liabilities and negative for net assets. Bond-market clearing
requires $b_t=B_t$. The government finances expenditures and interest payments with labor-tax revenue
and short-term risk-free debt. Its budget constraint is
\begin{equation}
dB_t=[r_tB_t+g_{I_t}-\tau_tl_t]dt.
\label{eq:public-budget}
\end{equation}
Debt paths are locally absolutely continuous, including at expenditure and tax-rate jumps.

Fix initial debt $B_0=b_0$, an initial regime $i_0$, and a preference specification. At date zero, the
government commits to a contingent plan for taxes and debt. We take commitment as given.
The time consistency of debt policy under institutional restrictions is a separate question
studied by \citet{dominguez-2010}. Let $\Pi(B_0,i_0)$ denote the set of strict,
nonanticipative policies on $\mathbb F^I$ that induce a competitive equilibrium as defined in
Section~\ref{sec:common-equilibrium}. Each policy maps the full observed history into fiscal actions and
induces equilibrium allocations and prices. Its ex ante welfare is
\begin{equation}
J_{B_0,i_0}(\pi):=\mathbb E_{i_0}\left[\int_0^\infty e^{-\rho t}
 [u(c_t^\pi)-h(l_t^\pi)]\,\dd t\right].
\label{eq:time0-primal-welfare}
\end{equation}
The government chooses a policy to maximize ex ante household welfare \eqref{eq:household-utility}. The date-zero Ramsey problem is
\begin{equation}
{\mathcal V(B_0,i_0):=\sup_{\pi\in\Pi(B_0,i_0)}J_{B_0,i_0}(\pi).}
\label{eq:time0-primal-problem}
\end{equation}

\subsection{Competitive Equilibrium}\label{sec:common-equilibrium}
\begin{definition}[Competitive Equilibrium with a Finite-State Chain]\label{res:equilibrium}
Given $B_0=b_0$, $i_0$ and $Q$, a competitive equilibrium consists of fiscal policies $(\tau,B)$,
household choices $(c,l,b)$ and a risk-free rate $r$ satisfying the following conditions.
\begin{enumerate}[label=\textup{(\roman*)},leftmargin=2.5em,itemsep=0.4em,topsep=0.4em]
\item \textup{Household optimality.} Given $(\tau,G,r)$, the household maximizes \eqref{eq:household-utility} over admissible
plans subject to \eqref{eq:household-budget} and \eqref{eq:unres-npz}.
\item \textup{Government budget.} Taxes and debt satisfy \eqref{eq:public-budget}.
\item \textup{Market clearing.} Goods and bond markets clear, so $c_t+g_{I_t}=l_t$ and $b_t=B_t$.
\item \textup{Information and admissibility.} Policies are nonanticipative, and all processes satisfy
the integrability and admissibility conditions of the model. Any permitted filtration enlargement
preserves the conditional generator $Q$.
\end{enumerate}
\end{definition}
An equilibrium induced by an optimal date-zero full-commitment policy is a Ramsey competitive equilibrium.

\section{Quasi-Linear Preferences}\label{sec:quasi-linear-results}

With linear consumption utility, the household Euler equation fixes the risk-free rate at $\rho$. Debt
is then the only continuous state variable. The economic benchmark is the discrete-time economy of
\citet[Section~3.1]{source10}, hereafter FHZ. In continuous time a spending shock changes the tax rate
immediately while debt remains continuous. This distinction matters both for verifying an optimal policy
at the debt limits and for the time it takes debt to reach them.

\subsection{The Quasi-Linear Ramsey Problem}\label{sec:ql-control}\label{sec:ql-tax-control}

Set $u(c)=c$, $h(0)=0$ and $h'(l)=\gamma_l l^\chi$, with $\gamma_l,\chi>0$. Labor supply is
$l(\tau)=[(1-\tau)/\gamma_l]^{1/\chi}$. Revenue $Z(\tau)=\tau l(\tau)$ peaks at $\tau^L=\chi/(1+\chi)$,
with maximum $\overline Z$. Assume $g_m<l(\tau^L)$ so that consumption is positive throughout the
increasing branch. For each $z\le\overline Z$, let $\tau(z)\le\tau^L$ implement $z$ and write
$\Gamma(z)=l(\tau(z))-h(l(\tau(z)))$. This branch maximizes welfare at given revenue. Since $r=\rho$,
selecting it leaves the debt path unchanged. Corollary~\ref{cor:laffer-capacity} shows why this
reduction can fail under CRRA preferences. Online Appendix~\ref*{app:ql-impl} specifies the household comparison
class, including uniform integrability of discounted negative asset tails, and establishes
implementation.

Let $U=(\overline Z-g_m)/\rho$ and fix a finite lower limit $L<U$. The government chooses progressively
measurable, locally integrable revenue subject to $Z_t\le\overline Z$ and $B_t\in[L,U]$ almost surely at
all dates. From $(i,B)$ its problem is
\begin{equation}
 V_i(B)=\sup_Z\mathbb E_i\int_0^\infty e^{-\rho t}[\Gamma(Z_t)-g_{I_t}]\,dt,
 \qquad \dot B_t=\rho B_t+g_{I_t}-Z_t,\quad B_0=B.
 \label{eq:ql-main-value}
\end{equation}
We take $Q$ irreducible. For upper-boundary exclusion and the resulting global dynamics we also impose
$(Q_U)$, namely $q_{im}>0$ for all $i<m$. Comparison, regularity and verification hold without this
direct-transition condition.

\subsection{Dynamic Programming, the HJB Equation and First-Order
Conditions}\label{sec:ql-controlled-generator}\label{sec:ql-foc}

For any $z_-<\rho L+g_1$, put $A=[z_-,\overline Z]$ and $K^c(p)=\max_{z\in A}\{\Gamma(z)-pz\}$. Write
$K(p)$ for the supremum over all $z\le\overline Z$. The compact Hamiltonian is globally Lipschitz even
though the original tax schedule allows arbitrarily large subsidies.
Restricting $Z$ to $A$ preserves the value. A strict optimum exists and is unique up to $dt\otimes
d\mathbb P_i$ on the canonical chain. The value is continuous and strictly concave in debt. For any bounded stopping time $\theta$, the dynamic programming principle gives
\begin{equation}
 V_i(B)=\sup_{Z\in\mathcal A_i^c(B)}\mathbb E_i\left[
 \int_0^\theta e^{-\rho t}[\Gamma(Z_t)-g_{I_t}]\,dt
 +e^{-\rho\theta}V_{I_\theta}(B_\theta)\right],
 \label{eq:ql-main-dpp}
\end{equation}
where $\mathcal A_i^c(B)$ is the set of feasible controls taking values in $A$ (Online Appendix~\ref*{app:oa}).

During a short holding interval, debt moves at rate $\rho B+g_i-z$. A transition to regime $j$ changes
the continuation value by $V_j(B)-V_i(B)$ at unchanged debt. Applying~\eqref{eq:ql-main-dpp} up to the
earlier of the first transition and a short deterministic horizon gives the coupled HJB system
\begin{equation}
 F_i(B,V,V_i'):=\rho V_i-(QV)_i-(\rho B+g_i)V_i'-K^c(V_i')+g_i=0.
 \label{eq:ql-main-hjb}
\end{equation}

\begin{theorem}[Comparison principle]\label{th:ql-comparison}
Let $u,v\in C([L,U])^m$. Suppose $F_i(B,u,\phi')\le0$ at every upper contact of $u_i$ relative to
$[L,U]$, and $F_i(B,v,\phi')\ge0$ at every lower contact of $v_i$ in $(L,U)$. Then $u_i(B)\le v_i(B)$
for all $i$ and $B\in[L,U]$. The Ramsey value is the unique continuous constrained viscosity solution
of~\eqref{eq:ql-main-hjb}.
\end{theorem}

\noindent\emph{Proof.} Online Appendix~\ref*{app:ob}.

Each scalar $C^1$ test function supplies the derivative of the tested component. The coupling term
retains the values in all regimes. \citet[Theorems~2.1--2.3]{vila-zariphopoulou-1997}
use viscosity methods for a borrowing-constrained investor whose second-order Bellman
equation specifies the value at zero wealth. Here spending transitions couple first-order
equations, and the asymmetric tests let feasibility determine the values at both debt limits.

\begin{theorem}[Interior regularity and classical HJB]\label{th:ql-smooth}
Each $V_i$ belongs to $C^{1,1}_{\mathrm{loc}}((L,U))$. With $p_i=V_i'$, there is $m_V>0$ and, for every
compact interior interval $J$, a finite $C_J$ such that for $B_1<B_2$ in $J$,
\begin{equation}
 m_V(B_2-B_1)\le p_i(B_1)-p_i(B_2)\le C_J(B_2-B_1).
\end{equation}
Throughout the interior, $p_i\le\Gamma'(\rho L+g_1)<\Gamma'(z_-)$, so $K^c(p_i)=K(p_i)$. The HJB
equation holds pointwise with the original Hamiltonian.
\end{theorem}

\noindent\emph{Proof.} Online Appendices~\ref*{app:oa}, \ref*{app:oc} and~\ref*{app:od}.

The local Lipschitz bound controls the debt flow between expenditure jumps. The derivative can become
unbounded as debt approaches the upper limit in the highest spending regime.

The classical HJB now determines the revenue choice at each interior state. Strict concavity of $\Gamma$
makes the first-order condition sufficient for this maximization.

\Needspace{3.2\baselineskip}
\begin{proposition}[Optimal revenue and the interior Euler equation]\label{th:ql-foc}
For $L<B<U$, optimal revenue uniquely maximizes $\Gamma(z)-p_i(B)z$ and satisfies
\begin{equation}
 \Gamma'(z_i(B))=p_i(B),\qquad
 \tau_i^*(B)=\tau(z_i(B)),\qquad b_i(B)=\rho B+g_i-z_i(B).
\end{equation}
The Euler equation $b_i p_i'+(Qp)_i=0$ holds almost everywhere and pointwise wherever $b_i\ne0$. At each
interior zero of $b_i$, $(Qp)_i=0$. Up to the first boundary hit, the shadow price $P_t=p_{I_t}(B_t)$ is
a local martingale with
\begin{equation}
 dP_t=\sum_{i\ne j}[p_j(B_t)-p_i(B_t)]\,d\widetilde N_{ij}(t).
\end{equation}
\end{proposition}

\noindent\emph{Proof.} Online Appendix~\ref*{app:oe}.

Between jumps the change in the shadow
price offsets its expected change at a spending transition. At the transition itself, the price jumps
while debt remains continuous.

\subsection{Debt Dynamics and the Stationary
Distribution}\label{sec:ql-monotone}\label{sec:ql-verify}\label{sec:ql-feedback}\label{sec:ql-stopped-shadow}\label{sec:ql-long-run}\label{sec:ql-ergodic}\label{sec:ql-kfe}\label{sec:ql-two-state}

The optimal revenue rule determines how debt evolves between expenditure shocks. We first compare
economies with different inherited debts along a common expenditure path, then consider how the spending
regime affects the direction of adjustment at a given debt level.

\begin{proposition}[Fiscal responses and debt ordering]\label{th:ql-order}
For a fixed regime $i$ and $L<B_1<B_2<U$, marginal value, labor and consumption are strictly lower at
$B_2$, while revenue and the labor tax are strictly higher. For two optimal paths driven by the same
expenditure history and ordered at date zero,
\begin{equation}
 0\le B_t^{(2)}-B_t^{(1)}\le e^{\rho t}(B_0^{(2)}-B_0^{(1)}),\qquad t\ge0.
\end{equation}
Once the paths meet they coincide thereafter.
\end{proposition}

\noindent\emph{Proof.} Appendix~\ref{app:order} and Online Appendix~\ref*{app:oe}.

To extend the interior policy to the full debt interval, we use the one-sided limits of marginal value.
The highest-expenditure regime requires separate treatment at $U$.

\begin{theorem}[Verification on the closed debt interval]\label{th:ql-verify}
The lower traces $p_i(L+)$ are finite in all regimes, and $p_i(U-)$ is finite for $i<m$. At the
remaining corner $p_m(U-)=-\infty$. Extend $z_i$ continuously by the inverse marginal return at each
finite trace and by $\bar z_m(U)=\overline Z$. The resulting feedback $\bar z$ satisfies
\begin{equation}
 \bar b_i(B):=\rho B+g_i-\bar z_i(B),\qquad
 \bar b_i(L)\ge0,\quad \bar b_i(U)\le0,\quad \bar b_m(U)=0.
\end{equation}
For every initial state, $\dot B_t=\bar b_{I_t}(B_t)$ has a unique feasible absolutely continuous
solution. The policy $Z_t=\bar z_{I_t}(B_t)$ attains~\eqref{eq:ql-main-value} and implements a Ramsey
equilibrium. For every $T>0$, the induced path satisfies
\begin{equation}
 V_i(B)=\mathbb E_{i,B}\left[\int_0^T e^{-\rho t}
 [\Gamma(\bar z_{I_t}(B_t))-g_{I_t}]\,dt
 +e^{-\rho T}V_{I_T}(B_T)\right].
 \label{eq:ql-verification}
\end{equation}
At the singular corner, $\rho V_m(U)=\Gamma(\overline Z)-g_m+(QV(U))_m$.
\end{theorem}

\noindent\emph{Proof.} Appendix~\ref{app:flow} and Online Appendices~\ref*{app:oa}, \ref*{app:oe} and~\ref*{app:of}.

Equation~\eqref{eq:ql-verification} verifies the tax rule during spells at either endpoint.
At $(m,U)$ the Bellman identity values the wait until spending changes without multiplying
zero drift by an infinite derivative.

\begin{theorem}[Direction of debt adjustment and hitting times]\label{th:ql-hitting}
For $B\in(L,U)$,
\begin{equation}
 \min_i b_i(B)<0<\max_i b_i(B).
\end{equation}
Neither endpoint is permanently absorbing. In at least one regime $k$, $\bar b_k(L+x)\sim-\sqrt{2\eta_L
x}$ as $x\downarrow0$ for some $\eta_L>0$.

Under $(Q_U)$, debt starting below $U$ almost surely never reaches $U$ in finite time. Write
$\tau_L=\inf\{t\ge0:B_t=L\}$. There exist $T>0$ and $\epsilon>0$ such that
\begin{equation}
 \sup_{i,B}\mathbb P_{i,B}(\tau_L>nT)\le(1-\epsilon)^n,\qquad n=0,1,\ldots .
\end{equation}
Thus $\tau_L<\infty$ almost surely, with $\sup_{i,B}\mathbb E_{i,B}e^{\lambda\tau_L}<\infty$ for some $\lambda>0$.
\end{theorem}

\begin{proof}
Appendices~\ref{app:ql-sign} and~\ref{app:ql-speed} give the drift signs and the local rate.
Suppose that from some interior state debt almost surely never hits either limit.
Put $q_0=1/(1+\chi)$. By Theorem~\ref{th:ql-smooth} and Proposition~\ref{th:ql-foc},
$q_0-P_t$ is then a nonnegative local martingale bounded away from zero.
Supermartingale convergence gives
\[
 P_t\longrightarrow P_\infty<q_0,\qquad
 Z_t=(\Gamma')^{-1}(P_t)\longrightarrow Z_\infty
 \quad\text{a.s.}
\]
Let $Y_t=\int_0^\infty e^{-\rho s}G_{t+s}\,ds$ be the present value of future spending.
The discounted budget, bounded debt and bounded revenue imply
\[
 Y_t-\left(\frac{Z_t}{\rho}-B_t\right)
 =\int_0^\infty e^{-\rho s}(Z_{t+s}-Z_t)\,ds
 \xrightarrow[t\to\infty]{L^2}0 .
\]
Vanishing mean-square error for a forecast made at $t$ contradicts
$\operatorname{Var}(Y_t\mid\mathcal F_t^I)\ge v_*>0$ (Appendix~\ref{app:ql-risk}).
Hence debt hits a boundary with positive probability.

Under $(Q_U)$, every $i<m$ has negative drift near $U$. In regime $m$,
$p_m(U-)=-\infty$. A finite-time approach to $U$ would therefore force $q_0-p_m(B_t)$
to diverge on a no-switch event of positive probability, contradicting convergence of
the stopped martingale (Appendix~\ref{app:ql-upper} and Online Appendix~\ref*{app:hold}).

Thus from the interior only $L$ can be reached. Each of the finitely many starting
states $(i,U)$ allows entry into the interior and hence a positive probability of
hitting $L$. Comparing all initial debts with these reference paths gives a uniform
positive probability of hitting $L$ within a fixed time. Iteration gives the geometric
tail (Appendix~\ref{app:hit-results}).
\end{proof}

\begin{proposition}[Boundary compensation]
Assume $(Q_U)$. For $B_0<U$, set $p_i(L)=p_i(L+)$ and $P_t=p_{I_t}(B_t)$. Let $\kappa_i=-(Qp(L))_i\ge0$
when $\bar b_i(L)=0$ and $\kappa_i=0$ otherwise. Then
\begin{equation}
 dP_t=\sum_{i\ne j}[p_j(B_t)-p_i(B_t)]\,d\widetilde N_{ij}(t)
 -\mathbf1_{\{B_t=L\}}\kappa_{I_{t-}}\,dt.
\end{equation}
The compensated integral is square-integrable on every finite horizon. Thus $P$ is a supermartingale and
is a martingale up to the first lower hit on each finite horizon.
\end{proposition}

\noindent\emph{Proof.} Appendix~\ref{app:comp}.

The shadow price acquires a nonpositive drift during spells at the asset
limit. Such spells also allow debt paths with different initial conditions
to meet.

\begin{theorem}[Optimal dynamics and uniform convergence]\label{th:ql-mixing}
Under $(Q_U)$ the joint process $(I_t,B_t)$ is Feller and strong Markov on $\mathcal
K=\{1,\ldots,m\}\times[L,U]$. It is positive Harris recurrent and has a unique invariant probability
$\pi$. For some $C,\alpha>0$ its transition kernel satisfies
\begin{equation}
 \sup_{x\in\mathcal K}\|P_t(x,\cdot)-\pi\|_{\mathrm{TV}}\le Ce^{-\alpha t}.
\end{equation}
The law $\pi$ has full interior support, positive mass at $L$ and zero mass at $U$. Writing
$\pi_i(dB)=\pi(\{i\},dB)$, the stationary forward equation for every $\varphi\in C^1([L,U])^m$ is
\begin{equation}
 \label{eq:main-weak}\sum_i\int_{[L,U]}[\bar b_i(B)\varphi_i'(B)+(Q\varphi(B))_i]\,\pi_i(dB)=0.
\end{equation}
\end{theorem}

\noindent\emph{Proof.} Appendices~\ref{app:markov}, \ref{app:ql-atom} and~\ref{app:contract}--\ref{app:mass}, and Online Appendix~\ref*{app:og}.

FHZ (Propositions~3.1--3.6 and Theorems~3.7--3.8) obtain analogous drift signs
and a unique stationary law in discrete time. They discuss exponential convergence on p.~17.
In continuous time we show that, from every initial state, the probability of being at
$(k,L)$ at a common date $T$ is at least $\epsilon>0$. A related argument in
\citet[Proposition~3.4]{hoefer-2025} uses the household borrowing constraint when
$r<\rho$. Here $r=\rho$, and optimal tax policy generates the common mass at the
government's asset limit. This gives a direct contraction every $T$ units of time.
For the general relation between geometric ergodicity of a sampled chain and exponential
ergodicity in continuous time, see \citet*[Theorem~5.3]{down-meyn-tweedie-1995}.

For the primary surplus $S=\bar z_I(B)-g_I$, stationarity implies $\mathbb E_\pi S=\rho\mathbb E_\pi B$
and $\operatorname{Cov}_\pi(B,S)=\rho\operatorname{Var}_\pi(B)$. In particular, $\operatorname{Var}_\pi(\rho B)<\operatorname{Var}_\pi(S)$.
Annuitization puts debt and the surplus in the same flow units. Appendix~\ref{app:ql-moments} proves the
moment identities and the strict inequality. With two spending states, the probability flows in the two
regimes offset each other at each interior debt level. \citet{source1} and \citet{source2}
use this zero-flux condition to derive stationary wealth densities. In Online
Appendix~\ref*{app:ql-density} we use it to recover the debt densities and the mass at $L$
from the optimal fiscal drifts.

\begingroup
\clubpenalty=10000
\widowpenalty=10000

\section{CRRA Preferences}\label{sec:general-utility-results}

With CRRA preferences, a tax change affects both the primary surplus and the marginal utility that
prices it. We derive the resulting limits on public debt, examine when optimal rates must approach a
bound and characterize long-run consumption risk and interest rates.

Keep the date-zero problem \eqref{eq:time0-primal-problem} and the competitive equilibrium of
Section~\ref{sec:common-equilibrium}. Preferences are
\[
 u(c)=
 \begin{cases}
 c^{1-\sigma}/(1-\sigma),&\sigma\ne1,\\
 \log c,&\sigma=1,
 \end{cases}
 \qquad h(l)=\frac{\gamma_\ell}{p}l^p,\qquad p=1+\chi,\qquad
 \sigma,\gamma_\ell,\chi>0.
\]

\subsection{Existence of an Optimal Ramsey Policy}\label{sec:crra-original}
\label{sec:unrestricted-value}\label{sec:effective-debt}

For inherited debt and spending $(B_0,i_0)$, let $\mathcal V$ be the supremum of welfare $J(\pi)$ in
\eqref{eq:time0-primal-welfare} without common bounds on $B,r,\lambda$. Rates and budget flows are
locally integrable almost surely. Households take prices and taxes as given and face
\eqref{eq:unres-npz}. They may compare any well-defined payoff, including $+\infty$ with integrable
discounted negative part. Market clearing applies only in equilibrium.

Since $l=c+g_i$, put $f_i(c)=u(c)-h(c+g_i)$. Let $\mathcal D$ consist of the initial states $(B_0,i_0)$ for which
\begin{equation}
 J(\pi^0)>-\infty
 \qquad\text{for at least one policy }\pi^0\in\Pi(B_0,i_0).
 \label{eq:unres-domain}
\end{equation}

\begin{proposition}[A finite welfare bound]\label{prop:unres-value}
Let $c_i^{FB}$ solve $(c_i^{FB})^{-\sigma}=\gamma_\ell(c_i^{FB}+g_i)^\chi$. The Ramsey value is finite
precisely on $\mathcal D$. There,
\begin{equation}
 -\infty<J(\pi^0)\le \mathcal V(B_0,i_0)
 \le \mathcal V^{FB}(i_0):=\E_{i_0}\int_0^\infty e^{-\rho t}
 f_{I_t}(c_{I_t}^{FB})\,dt<\infty .
 \label{eq:unres-bound}
\end{equation}
\end{proposition}
\begin{proof}
The derivative $f_i'(c)$ decreases strictly from $+\infty$ to $-\infty$. Its zero maximizes flow
welfare. Since there are finitely many regimes, first-best flow welfare is bounded above. Discounting
gives the finite upper bound in \eqref{eq:unres-bound}, and \eqref{eq:unres-domain} gives the lower
bound. Outside this domain the feasible set is empty or every payoff equals $-\infty$.
\end{proof}

Online Appendix~\ref*{sec:unres-benchmark} gives a finite-welfare example. Attainment requires a separate argument.

The household's marginal utility $\lambda_t=c_t^{-\sigma}$ is the \emph{promise} a continuation must
deliver. For $c=C(\lambda)=\lambda^{-1/\sigma}$, the labor condition in \eqref{eq:household-foc} determines the tax
$T_i(\lambda)$ through
\begin{equation}
 1-T_i(\lambda)=\frac{h'(c+g_i)}{\lambda}
 =\gamma_\ell(c+g_i)^\chi c^\sigma .
 \label{eq:tax-marginal-utility}
\end{equation}
The right side increases from zero to infinity in $c$, so a tax below one determines a unique promise.
Revenue, primary surplus, flow welfare and weighted surplus are
\begin{equation}
 \begin{aligned}
 R_i(\lambda)&=T_i(\lambda)(c+g_i), & S_i(\lambda)&=R_i(\lambda)-g_i,\\
 F_i(\lambda)&=f_i(c), & H_i(\lambda)&=\lambda S_i(\lambda)=c^{1-\sigma}-\gamma_\ell(c+g_i)^p .
 \end{aligned}
 \label{main:promise-primitives}
\end{equation}

Let $q_i=-q_{ii}$ and let $\theta_{ij,t}>0$ be the predictable ratio of the new promise to the old one
at a possible switch $i\to j$. In jump sums $i=I_{t-}$ and $q_{ij}>0$. The saving condition in \eqref{eq:household-foc}
gives zero drift to $e^{-\rho t+\int_0^t r_s\,ds}\lambda_t$. On the natural filtration,
\begin{equation}
 d\lambda_t=(\rho-r_t)\lambda_{t-}\,dt+
 \lambda_{t-}\sum_j(\theta_{ij,t}-1)\,d\widetilde N_{ij}(t).
 \label{eq:unres-euler}
\end{equation}
We consider positive c\`adl\`ag promises with positive left limits and well-defined local integrals.
Write $J_i(\theta)=\sum_j q_{ij}(\theta_{ij}-1)$. Between transitions,
\begin{equation}
 \dot B=rB-S_i(\lambda),\qquad
 \frac{d}{dt}\log\lambda=\rho-r-J_i(\theta).
 \label{eq:sr-spell-flow}
\end{equation}
At a switch to $j$, debt is continuous and $\lambda_t=\theta_{ij,t}\lambda_{t-}$. In effective debt
$X_t=\lambda_tB_t$ the interest terms cancel. Write $H_t=\lambda_t S_t$ for the realized weighted
surplus.

\begin{theorem}[Effective debt and fiscal valuation]\label{thm:effective-debt}
Consider a finite-welfare CRRA equilibrium satisfying the budgets, market clearing,
\eqref{eq:tax-marginal-utility} and \eqref{eq:unres-euler} with the regularity above. Assume global
household optimality under \eqref{eq:unres-npz}. Without uniform bounds on $r,\lambda$ or $B$,
\begin{align}
 dX_t &=(\rho X_{t-}-H_{t-})\,dt+
 X_{t-}\sum_j(\theta_{ij,t}-1)\,d\widetilde N_{ij}(t),\label{eq:x-dynamics}\\
 e^{-\rho t}X_t&\longrightarrow0\quad\text{almost surely and in }L^1,\label{eq:x-transversality}\\
 \lambda_t B_t&=\E_t\int_t^\infty e^{-\rho(s-t)}H_s\,ds .\label{eq:PV}
\end{align}
Consequently, for the household discount factor $m_{t,s}=e^{-\rho(s-t)}\lambda_s/\lambda_t$ and each fixed $t$,
\begin{equation}
 B_t=\E_t\int_t^\infty m_{t,s} S_s\,ds,\qquad
 \lim_{T\to\infty}\E_t[m_{t,T}|B_T|]=0\quad\text{a.s.}
 \label{eq:discounted-debt-valuation}
\end{equation}
\end{theorem}

\begin{proof}[Proof sketch]
Set $A_t=\int_0^t e^{-\rho s}|H_s|\,ds$. Finite welfare gives $A_\infty\in L^1$. By scaling future
consumption and labor, the household can spend part of a positive bond position or borrow against a
larger future allocation when indebted. Optimality therefore gives
\[
 e^{-\rho t}|X_t|\le \E_t[A_\infty]-A_t .
\]
The uniformly integrable martingale $\E_t[A_\infty]$ converges to $A_\infty$ almost surely and in $L^1$.
Since $A_t$ has the same limit, \eqref{eq:x-transversality} follows. The bound also holds at stopping
times, so the discounted budget with cumulative weighted surpluses is a uniformly integrable martingale.
Conditioning its limit gives \eqref{eq:PV}. Appendix~\ref{app:x-proof} proves the bound and
\eqref{eq:discounted-debt-valuation}.
\end{proof}

Without rate bounds, the government can adjust its assets almost instantly while keeping effective debt nearly constant.
Over $\varepsilon$ units of time without a switch, take $r=a/\varepsilon$ for fixed $a$.
With bounded reset ratios and promises in a compact subset of $(0,\infty)$,
\eqref{eq:sr-spell-flow}--\eqref{eq:x-dynamics} give
\[
 (B_{\varepsilon},\lambda_{\varepsilon})
 =(e^a B_0,e^{-a}\lambda_0)+O(\varepsilon),\qquad X_{\varepsilon}=X_0+O(\varepsilon).
\]
The limiting adjustment preserves $B\lambda$. Whether the new position admits a feasible
continuation depends on the other equilibrium conditions.

A promise floor caps consumption and the labor cost of financing spending.
A rate floor limits how fast consumption can fall before the next switch.
These two restrictions bound different sides of the government's balance sheet.

\Needspace{6\baselineskip}
\begin{theorem}[Borrowing and public asset limits]\label{thm:main-ceiling}
Under the equilibrium conditions of Theorem~\ref{thm:effective-debt}, the following bounds hold at all dates almost surely.
\begin{enumerate}[label=\textup{(\roman*)},leftmargin=2em,itemsep=3pt]
\item If $r_t\ge\underline r>-\infty$ and either $0<\sigma\le1$ or $\sigma>1$ with $\underline
r>-\rho/(\sigma-1)$, debt has a finite upper bound common to all such equilibria.
\item If $\lambda_t\ge\underline\lambda>0$, then
$\displaystyle B_t\ge-\frac{\gamma_\ell(\underline\lambda^{-1/\sigma}+g_m)^p}{\rho\underline\lambda}$.
\item If $\lambda_t\in K=[\underline\lambda,\overline\lambda]\subset(0,\infty)$, let $M_H=\max_{i,\,x\in
K}|H_i(x)|$. For every $\sigma>0$,
\begin{equation}
 |X_t|\le M_H/\rho,\qquad |B_t|\le M_B:=M_H/(\rho\underline\lambda).
 \label{eq:compact-main-state}
\end{equation}
\end{enumerate}
\end{theorem}

The borrowing bound follows from the cost of supplying labor before the next switch
(Theorem~\ref{thm:upper}). A promise floor bounds $H$ from below, which limits public assets by
\eqref{eq:PV}. Compact promises bound both sides of debt (Theorem~\ref{thm:lower} and
Proposition~\ref{prop:compact-promise-PV}). Some states in $[-M_B,M_B]\times K$ may still lack a
feasible continuation.

Under \emph{synchronized resets} (SR), the plan fixes the ratios $\theta_{ij}$ at entry into $i$
until the next switch, while the rate can vary. At a switch to $j$, the old ratio determines
$\lambda_T=\theta_{ij}\lambda_{T-}$ before new ratios take effect. In the deterministic economy of
\citet*[Definition~2 and Theorem~1]{jiang-sargent-wang-2025}, an inherited tax rate and
a debt management rule implement the Ramsey plan. Under SR the government commits
at date zero to how marginal utility will change at random transition dates.

We allow the rate interval to include negative values. In the capital tax problem of
\citet[eq.~(12b)]{straub-werning-2020}, the after-tax rate has a zero lower bound.

Consider three examples with free $\lambda_0$. The first has two states,
$\sigma>1$, unrestricted resets and no common bounds on rates or promises. For $B_0\ge0$
the welfare supremum is finite and unattained. For $B_0<0$ it equals first-best welfare
(Online Appendix~\ref*{app:path-unrestricted}).

The next two examples impose SR. With log utility, bounded rates and only a promise
floor, an optimum exists even though every feasible plan with finite welfare has
$\lambda_t\to\infty$ and $c_t,B_t\to0$ almost surely (Online Appendix~\ref*{app:path-frontier}).

The third example retains compact promises and removes rate bounds.
Suppose first-best welfare can be approached and first-best debt differs across regimes.
On every finite horizon, debt along any maximizing sequence converges in mean square
to the first-best debt path, which can jump. Ordinary debt paths are continuous, so the
supremum is unattained. Every such sequence requires rate spikes of both signs on each
finite horizon. Online Appendix~\ref*{app:sr-spikes} proves this result and constructs the example.

Rate bounds give the equicontinuity of debt paths used in the existence proof (Appendix~\ref{app:sr-proof}).
We also restrict household borrowing against future earnings. After any history,
there must be a positive probability, uniform across histories and implementable plans,
that a fixed discounted labor cost can finance only a bounded loan. This condition on
wages and rates leaves the household budget and pathwise solvency test unchanged
(Appendix~\ref{app:sr-conditions}).

\Needspace{8\baselineskip}
Let $\Pi_i(B_0)$ denote the restricted set of implementable policies starting from debt $B_0$ and regime
$i$, with the government free to choose the initial promise.

\begin{theorem}[Existence of an optimal Ramsey policy]\label{thm:sr-attainment}
Under the assumptions in Appendix~\ref{app:sr-conditions}, including SR, $r_t\in[\underline r,\overline
r]$, $\lambda_t\in K$, limited household borrowing capacity \eqref{eq:bc} and the existence of a feasible plan
\eqref{eq:sr-ne}, the government attains a finite maximum using only the observed spending history,
\begin{equation}
 v_i(B_0)=\max_{\pi\in\Pi_i(B_0)}J(\pi).
 \label{eq:sr-main-max}
\end{equation}
\end{theorem}
Appendices~\ref{app:sr-proof} and~\ref{app:nf-spell} give the proof. Section~\ref{sec:common-zero-main}
derives the recursion used to compute the optimum.

For $\sigma>1$, a further tax increase on the declining branch of the Laffer curve reduces revenue and
flow welfare but increases the weighted surplus $H_i$ (Online Appendix~\ref*{app:static-laffer}). Servicing
inherited debt can therefore require taxes on the declining branch.

\Needspace{6\baselineskip}
\begin{corollary}[Optimal taxes above the Laffer peak]\label{cor:laffer-capacity}
In the two-state economy of Online Appendix~\ref*{app:laffer-sr} with $\sigma=2$, $B_0=0.54$ lies in the
interior of the feasible debt set in either regime. Under every Ramsey optimum, the tax rate starts
below the Laffer peak and exceeds the prevailing regime's peak for more than $7.05\%$ of expected
discounted time.
\end{corollary}
\begin{proof}
Theorem~\ref{thm:sr-attainment} guarantees an optimum in this example. Online Appendix~\ref*{app:laffer-sr}
verifies the hypotheses and shows from \eqref{eq:PV} that both conclusions about taxes hold for every
feasible policy, even when the government chooses $\lambda_0$ freely.
\end{proof}

\subsection{Optimal Interest Rates}\label{sec:variations}

When must the optimal interest rate approach a bound? To study how future taxes can offset
the effect of a temporary rate change on effective debt, we assume
\begin{equation}
 H_i'(\lambda)>0\qquad\text{for all }i\text{ and }\lambda\in K.
 \tag{A}\label{eq:monotone}
\end{equation}
It holds automatically for $\sigma\ge1$ since $H_i'(\lambda)=c[\sigma-1+p(1-T_i(\lambda))]/\sigma$. A
variable is \emph{uniformly interior} if it stays at least some fixed $\varepsilon>0$ from both bounds
across dates and spending histories in the interval under consideration, up to sets of zero
$dt\otimes d\Pp$ measure.

Write $Z_i$ for the marginal welfare change per unit of weighted surplus,
\begin{equation}
 Z_i(\lambda)=\frac{F_i'(\lambda)}{H_i'(\lambda)}
 =\frac{-T_i(\lambda)}{\sigma-1+p[1-T_i(\lambda)]},
 \qquad Z_t=Z_{I_t}(\lambda_t).
 \label{eq:main-marginal-ratio}
\end{equation}
Under \eqref{eq:monotone}, $Z_i$ is strictly decreasing on $K$ and vanishes exactly at the first-best
allocation. A common value of $Z$ across regimes corresponds to a common tax rate.

\Needspace{6\baselineskip}
\paragraph{Government optimality conditions.}
Theorem~\ref{thm:sr-attainment} guarantees an optimum but leaves open whether the bounds bind.
Consider an optimal policy based on spending histories and suppose that $r$ and $\lambda$ are
uniformly interior on $[0,T]$. The margin $\varepsilon$ may depend on $T$.

With reset ratios fixed, a temporary change in $r$ alters both debt and the promise
by \eqref{eq:sr-spell-flow}. Under \eqref{eq:monotone}, $H_i'$ is bounded away from zero on $K$.
We can therefore adjust subsequent rates to change the weighted surplus and restore both
variables by $T$ on each spending history. The original plan then resumes. This lets us
differentiate welfare without assuming that the value function is differentiable.

Let $\phi_t$ be the freely chosen part of the variation in $\log\lambda_t$. The costate $P_t$
captures the welfare effect of restoring the path. By \textup{(\ref*{eq:var5})} in Online Appendix~\ref*{app:var4},
\begin{equation}
 \delta J=B_0 P_0\phi_0+
 \E\int_0^T e^{-\rho t}
 \big[\lambda_t F'_{I_t}(\lambda_t)-P_t H'_{I_t}(\lambda_t)\big]\phi_t\,dt .
 \label{eq:main-first-variation}
\end{equation}
An inherited promise requires $\phi_0=0$. Uniform slack permits either sign of a smooth test
supported in $(0,T)$ after any observed event. Optimality requires $\delta J=0$ for each such
test, so $\lambda_t F'_{I_t}(\lambda_t)=P_t H'_{I_t}(\lambda_t)$ almost everywhere.
The costate equation \eqref{eq:var-costate-residual} then gives
\begin{equation}
 P_t=\lambda_t Z_t,\qquad dP_t=(\rho-r_t)P_{t-}\,dt+dM_t ,
 \label{eq:main-costate}
\end{equation}
where $M$ is a local martingale. If the government can choose $\lambda_0$ freely, varying
$\phi_0$ in \eqref{eq:main-first-variation} also gives $B_0\lambda_0 Z_0=0$.

\Needspace{6\baselineskip}
\paragraph{The interior interest rate.}
The household Euler equation \eqref{eq:unres-euler} and \eqref{eq:main-costate} give
$\lambda$ and $P$ the same proportional drift. Between transitions in regime $i$ this implies
\begin{equation}
 \frac{d}{dt}Z_i(\lambda_t)+
 \sum_j q_{ij}\theta_{ij}
 \big[Z_j(\theta_{ij}\lambda_t)-Z_i(\lambda_t)\big]=0 .
 \label{eq:var7}
\end{equation}
The drift in $Z$ between switches offsets the expected jump weighted by the marginal
utility ratio $\theta_{ij}$. Since $Z_i'<0$, substituting \eqref{eq:sr-spell-flow} gives the interior rate
\begin{equation}
 r_t=\rho-J_i(\theta)+
 \frac{\sum_j q_{ij}\theta_{ij}
 \big[Z_j(\theta_{ij}\lambda_t)-Z_i(\lambda_t)\big]}{\lambda_t Z_i'(\lambda_t)} .
 \label{eq:var6}
\end{equation}
Appendix~\ref{app:var5} proves these necessary conditions. When the rate is at a bound, Online
Appendix~\ref*{app:var4} gives a one-sided switching rule if the promise remains uniformly
interior throughout and the rate is uniformly interior during restoration.

\Needspace{9\baselineskip}
Can an optimal policy keep both variables uniformly interior over the entire horizon?
With free choice of $\lambda_0$, a single positive margin for all $T$ requires the first best.

\begin{theorem}[Uniformly interior Ramsey policies]\label{thm:boundary}
Assume the hypotheses of Theorem~\ref{thm:sr-attainment}, \eqref{eq:monotone} and at least two distinct
spending levels. If an optimal policy based on spending histories with free $\lambda_0$ keeps $r$
and $\lambda$ uniformly interior on $[0,\infty)$, it implements the first best. In particular,
\[
 \tau_t=0,\qquad c_t=c_{I_t}^{FB},\qquad B_t=B_0<0,\qquad
 r_t=-\frac{g_{I_t}}{B_0}\quad\text{a.e.}
\]
\end{theorem}
\begin{proof}
Equations \eqref{eq:unres-euler} and \eqref{eq:main-costate} imply that $\Lambda$ and $\Lambda Z$
are $\Pp$-martingales on every finite horizon $[0,T]$ (Appendix~\ref{app:var7}), where
\begin{equation}
 \Lambda_t=\frac{\lambda_t}{\lambda_0}
 \exp\!\left(\int_0^t(r_u-\rho)\,du\right),\qquad
 d\mathbb Q_T=\Lambda_T\,d\Pp\quad\text{on }\mathcal F_T.
 \label{eq:main-densities}
\end{equation}
Under the pricing law $\mathbb Q_T$, $Z$ is therefore a martingale. Let
$d=\inf_{u\ge0}\operatorname*{ess\,inf}Z_u$. Since $Z-d$ is nonnegative, for $\varepsilon>0$ and $0\le
t<t+s\le T$,
\begin{equation}
 \varepsilon\,\mathbb Q_T(Z_{t+s}-d\ge\varepsilon\mid\mathcal F_t)
 \le \E^{\mathbb Q_T}[Z_{t+s}-d\mid\mathcal F_t]=Z_t-d .
 \label{eq:martingale-gap}
\end{equation}
When $Z_t$ is close to $d$, a gap of at least $\varepsilon$ at any fixed lag $s>0$ is unlikely. Yet the
probability of reaching each regime $j$ stays bounded away from zero by irreducibility and the bounds on
$\Lambda_{t+s}/\Lambda_t$. Hence $d\in Z_j(K)$ for every $j$.

\Needspace{3\baselineskip}
The promises $Z_j^{-1}(d)$ imply a common tax rate and bound weighted surpluses from above.
At that tax rate, higher spending raises marginal utility and lowers the primary surplus.
This ordering, debt continuity and \eqref{eq:PV} imply $B_t<0$ at all dates (Appendix~\ref{app:var7}).

With negative debt, Lemma~\ref{prop:var27} gives $Z_t=Z_0$. Free initial choice gives
$B_0\lambda_0 Z_0=0$, so taxes vanish. By \eqref{eq:PV}, debt now depends only on the regime.
Continuity and irreducibility force a common $B_0$, and the budget gives $r_t B_0=-g_{I_t}$.
\end{proof}

\Needspace{7\baselineskip}
\begin{corollary}[When optimal interest rates must approach a bound]\label{cor:rate-boundary}
In the setting of Theorem~\ref{thm:boundary}, suppose the first best is infeasible at $(B_0,i_0)$. Every
optimal policy with a freely chosen $\lambda_0$ and a uniformly interior promise satisfies
\begin{equation}
 \operatorname*{ess\,inf}_{t,\omega}r_t=\underline r
 \quad\text{or}\quad
 \operatorname*{ess\,sup}_{t,\omega}r_t=\overline r .
 \label{eq:rate-boundary-explicit}
\end{equation}
The essential extrema are taken over time and spending histories under $dt\otimes d\Pp$.
\end{corollary}
\begin{proof}
If neither equality held, $r$ would also be uniformly interior. Theorem~\ref{thm:boundary} would then
imply that the first best is feasible, a contradiction.
\end{proof}

Every neighborhood of at least one bound has positive expected occupation time, even
if the rate never reaches it. If Corollary~\ref{cor:rate-boundary} applies to optimal rates $r^M$ on each interval
$[-M,M]$, then $\|r^M\|_{L^\infty}=M\to\infty$.
Section~\ref{sec:initial-promises} relates the initial rate to inherited debt.

\subsection{Stationary Distributions and Long-Run Interest Rates}\label{sec:sr-laws}\label{sec:stationary-properties}
Let $\mathcal S_{\rm stat}$ denote the set of distributions of $(B,\lambda,I)$ generated by stationary
feasible processes. Stationarity refers to the entire process, including the reset ratios in force and
increments of cumulative interest. A policy observed between switches must honor the ratios chosen at
the last entry. Appendix~\ref{app:stationary-occupation} gives the formal definition. A stationary law
is ergodic if every shift-invariant event has probability zero or one. Under such a law,
almost every history has the same time averages for bounded observables. Different
stationary laws may still give different averages.

\begin{theorem}[Existence of stationary distributions]\label{thm:stat-feas}
Under the conditions of Theorem~\ref{thm:sr-attainment}, at least one stationary feasible distribution
exists. From any viable initial state, under any feasible policy, including an optimal Ramsey policy,
the empirical distribution satisfies
\begin{equation}
 \widehat\mu_T=\frac1T\int_0^T\delta_{(B_t,\lambda_t,I_t)}\,dt,
 \qquad
 \operatorname{dist}_w(\widehat\mu_T,\mathcal S_{\rm stat})\longrightarrow0
 \quad\text{almost surely}.
 \label{eq:empirical-main}
\end{equation}
Every weak limit point of $\widehat\mu_T$ belongs to $\mathcal S_{\rm stat}$ almost surely.
\end{theorem}

In Appendix~\ref{app:alternation-core}, two optimal reset rules from the same
initial state yield distinct limiting empirical distributions. A third
optimum alternates the rules on blocks $[n!,(n+1)!)$, applying each new
rule only upon entry into state~3. Almost surely its empirical distribution
has every mixture of the two laws as a limit point and fails to converge.

Here $\operatorname{dist}_w$ is any metric for weak convergence. Theorem~\ref{thm:stat-feas} establishes
feasibility of the limit points without asserting that each is Ramsey optimal.
Appendix~\ref{app:stationary-occupation} gives the proof.

\begin{corollary}[Persistent consumption risk]\label{cor:consumption-risk}
Under the conditions of Theorem~\ref{thm:stat-feas}, suppose expenditure takes at least two distinct
values. Every stationary feasible distribution $\mu$ satisfies
\[
 \operatorname{Var}_\mu(c)>0,\qquad
 \operatorname{Var}_\mu(\lambda)>0.
\]
Along every feasible policy, the time-series variances of consumption and marginal utility both have
strictly positive lower limits almost surely.
\end{corollary}
\begin{proof}
If consumption had zero variance, stationarity and right continuity would make $\lambda$ constant.
Fiscal valuation would then make debt a function of the current spending regime alone. Debt continuity
and irreducibility would force a common debt $b$, so $H_i(\lambda)=\rho\lambda b$ in every regime. Yet
for fixed $\lambda$, $H_i(\lambda)=c^{1-\sigma}-\gamma_\ell(c+g_i)^p$ falls strictly with $g_i$. This
proves both variance inequalities. The two pathwise bounds follow by continuity of both variance
functionals on the compact set of empirical limit points (Appendix~\ref{app:stationary-occupation}).
\end{proof}

Even at the first best in Section~\ref{sec:baseline-results}, debt is constant and taxes vanish while
consumption varies with spending. The next result shows how jumps in marginal utility affect the mean
interest rate.

For a stationary feasible process, write $D_t=\int_0^t r_s\,ds$ and $\bar r_\mu=\E_\mu D_1$, using $\mu$
also for the underlying stationary law. With $i=I_{t-}$, define the jump correction
\begin{equation}
\Psi_t=\psi_i(\theta_t),\qquad \psi_i(\theta)=\sum_{j\ne i}q_{ij}\phi(\theta_{ij}),\qquad \phi(x)=x-1-\log x .
 \label{eq:crra-jump-gap}
\end{equation}
\begin{theorem}[Bounds on the stationary mean interest rate]\label{thm:rates}
In a stationary feasible process with compact promises and bounded rates, the mean rate is
$\bar r_\mu=\rho-\E_\mu\int_0^1\Psi_t\,dt\le\rho$. The inequality is strict exactly when marginal utility
jumps with positive intensity. If the rate and net wage are jointly ergodic, then
\begin{equation}
 \frac{\rho}{1+\chi}<\bar r_\mu=\rho-\E_\mu\!\int_0^1\Psi_t\,dt\le\rho .
 \label{eq:stationary-rate-interval}
\end{equation}
Under the assumptions of Theorem~\ref{thm:sr-attainment}, the same bounds hold for every
stationary feasible law, with a uniform positive gap above the lower endpoint.
\end{theorem}
\begin{proof}
The log Euler equation gives $d\log\lambda_t=(\rho-r_t-\Psi_t)dt+dM_t$ with a
compensated jump martingale $M$. Stationarity makes the expected change in
$\log\lambda$ zero. Since $\phi(x)\ge0$ with equality only at one, taking expectations
gives the identity and the upper bound.

For the lower bound under ergodicity, suppose $p\bar r_\mu\le\rho$. A household can
borrow to raise consumption today and repay almost surely in finite time. Even at
equality, the repayment plans in Proposition~\ref*{prop:rate-floor-general} satisfy
$\int_1^\infty e^{-\rho t}(\Delta l_t^{(n)})^pdt\le n^{1-p}\to0$.
The expected cost of extra work vanishes while the consumption gain stays fixed,
contradicting household optimality.

For the uniform statement let $w_t=1-\tau_t$, $\zeta=p/(p-1)$ and let $\mathcal R_t$
measure the earnings available at a given labor cost as in \eqref{eq:capacity}.
Under \eqref{eq:bc}, $\mathcal R_t$ is finite almost surely
(Lemma~\ref{lem:capacity-verify}). It is a stationary functional of future prices.
Differentiation gives $d\log\mathcal R_t/dt=\zeta(r_t-\rho/p)-w_t^\zeta/\mathcal R_t$
almost everywhere. Bounded rates and $w_t\ge w_{\min}>0$ give a uniform positive
lower bound on $\mathcal R_t$ by integration over the next unit of time. Thus the
derivative is bounded. Truncate $\log\mathcal R$ at levels $\pm n$, take expectations
of its unit increment and pass to the limit by dominated convergence. Stationarity yields
\[
 \bar r_\mu-\frac{\rho}{p}
 =\frac{1}{\zeta}\E_\mu\!\int_0^1\frac{w_t^\zeta}{\mathcal R_t}\,dt
 \ \ge\ \frac{\eta w_{\min}^\zeta}{\zeta M}>0 .
\]
The last inequality uses the common constants in \eqref{eq:bc}.
\end{proof}

\begin{corollary}[The mean interest rate at the first best]
\label{cor:fb-rate-gap}
Suppose the first best is implementable in a two-state economy
with $g_H>g_L$ and $q_{LH},q_{HL}>0$. Let
$z_i=(c_i^{FB})^{-\sigma}$ and let
$\bar r^{FB}=\nu_L r_L^{FB}+\nu_H r_H^{FB}$, where $\nu$ is the
invariant distribution of spending. Then
\[
 \rho-\bar r^{FB}
 =\frac{q_{LH}q_{HL}}{q_{LH}+q_{HL}}
  \frac{(z_H-z_L)^2}{z_Hz_L}>0.
\]
\end{corollary}
\begin{proof}
At the first best, marginal utility equals $z_i$ throughout a spell
in regime $i$, so $\theta_{ij}=z_j/z_i$. Since
$\nu_L q_{LH}=\nu_H q_{HL}=q_{LH}q_{HL}/(q_{LH}+q_{HL})$,
Theorem~\ref{thm:rates} gives the formula by
$\phi(x)+\phi(1/x)=x+1/x-2$ with $x=z_H/z_L$.
The first-best condition
$(c_i^{FB})^{-\sigma}=\gamma_\ell(c_i^{FB}+g_i)^\chi$
implies $c_H^{FB}<c_L^{FB}$ and hence $z_H>z_L$.
\end{proof}

Even with zero taxes and constant public debt, spending shocks
change consumption and drive the mean risk-free rate below $\rho$.
The first factor is the stationary frequency of switches from $L$
to $H$, which equals the frequency of switches from $H$ to $L$.
For fixed transition intensities and $\sigma$, the gap is second
order in the difference in log consumption across regimes.

The bounds in \eqref{eq:stationary-rate-interval} also apply along
optimal paths from any viable start under the conditions of
Theorem~\ref{thm:stat-feas}. Almost surely, every limit point of $D_T/T$ equals the mean rate of a
stationary feasible process (Appendix~\ref{app:rate-limits}).

\endgroup

\begingroup
\renewcommand{\textfraction}{0.08}\renewcommand{\floatpagefraction}{.82}
\section{Numerical analysis under commitment}\label{sec:simulation}

The government chooses $\lambda_0$ after observing initial debt and
spending. We first determine which promises it can honor. We then study
how the initial choice affects debt adjustment when the first best is
feasible and when it is not. Finally, we examine how quickly debt moves
near the first best once the government inherits a promise.

\subsection{Dynamic programming and numerical solution}\label{sec:common-zero-main}\label{sec:sr-embedded-dpp}

For any finite number of regimes, let $\Pi_i(B,\lambda)$ be the set of
implementable continuations. The viable set in state $i$ is
$\mathcal Y_i=\{(B,\lambda):\Pi_i(B,\lambda)\ne\varnothing\}$.

For $(B,\lambda)\in\mathcal Y_i$ write
$V_i(B,\lambda)=\max_{\pi\in\Pi_i(B,\lambda)}J(\pi)$.
At entry the government fixes reset ratios $\theta$ and chooses a rate
path in $[\underline r,\overline r]$ until the next switch $T$.
Conditional on the entry history, this path is deterministic.
It must keep $(B_t,\lambda_t)$ in $[-M_B,M_B]\times K$
under \eqref{eq:sr-spell-flow} for arbitrarily long spells and deliver
$(B_t,\theta_{ij}\lambda_{t-})\in\mathcal Y_j$ at every possible switch
to $j$ with $q_{ij}>0$.

\begin{theorem}[Entry recursion and contraction]\label{thm:sr-embedded-dpp}
Under the hypotheses of Theorem~\ref{thm:sr-attainment}, at every viable entry state,
\begin{equation}
 V_i(B,\lambda)=\max_{\theta,r(\cdot)}
 \E_i\left[\int_0^T e^{-\rho t}F_i(\lambda_t)\,dt+
 e^{-\rho T} V_{I_T}(B_T,\lambda_T)\right],
 \label{eq:sr-embedded-dpp}
\end{equation}
where the maximum is over the first-spell choices just described. The operator $\mathcal T$ on the right
preserves bounded upper semicontinuous functions and satisfies
\[
 \|\mathcal T f-\mathcal T g\|_\infty
 \le\beta\|f-g\|_\infty,\qquad \beta=\max_i\frac{q_i}{q_i+\rho}<1 .
\]
Hence $V$ is the unique fixed point in this class.
\end{theorem}

\begin{proof}
Condition on the first switch and concatenate optimal continuations
(Appendix~\ref{app:nf-spell} and Online Appendices~\ref*{app:entry-laws}--\ref*{app:sr-pasting}). For any fixed
first-spell policy, changing $f$ to $g$ changes welfare by at most
$\E_i[e^{-\rho T}]\|f-g\|_\infty$. Maximization preserves this bound,
and $T\sim\mathrm{Exp}(q_i)$ gives the stated factor.
\end{proof}

At entry, $V_i$ includes the choice of reset ratios. Within a spell,
$W_i(B,\lambda;\theta)$ is the best welfare attainable by adjusting
rates while honoring the chosen ratios. Thus
$V_i(B,\lambda)=\max_\theta W_i(B,\lambda;\theta)$.
Only at date zero can the government also choose the promise.
Compactness and upper semicontinuity give
\begin{equation}\label{eq:sr-free}
 v_i(b)=\max_{\lambda\in\mathcal K_i(b)} V_i(b,\lambda),
 \qquad
 \mathcal K_i(b)=\{\lambda\in K:(b,\lambda)\in\mathcal Y_i\}.
\end{equation}

\paragraph{Calibration.}
Table~\ref{tab:simulation-parameters} compares the two calibrations.
Both economies allow labor subsidies and impose no exogenous debt limits.

In the baseline, we choose transition intensities so that income from
public assets at $B^*=-3$ finances spending at zero taxes in both states.
This gives a common benchmark for debt adjustment after a spending
shock.\footnote{Online Appendix~\ref*{app:baseline-check} verifies the household
borrowing condition \eqref{eq:bc} and shows that Theorems~\ref{thm:sr-attainment}
and~\ref{thm:sr-embedded-dpp} apply at all viable initial states in the baseline.}

\Needspace{5\baselineskip}
For $j\ne i$, the first-best allocation and the required intensities satisfy
\[
 \gamma_\ell(c_i^*)^\sigma(c_i^*+g_i)^\chi=1,\quad
 z_i=(c_i^*)^{-\sigma},\quad r_i^{FB}=-g_i/B^*,\quad
 q_i=q_{ij}=\frac{\rho-r_i^{FB}}{z_j/z_i-1}.
\]
With $A=\rho\Id-Q$ and $R=A^{-1}$, first-best welfare is
$\mathcal V^{FB}=R F(z)$.

\begin{table}[H]
\centering\singlespacing
\captionsetup{position=top,skip=7pt}
\caption{Parameters for the numerical experiments}
\label{tab:simulation-parameters}
\small
\setlength{\tabcolsep}{4pt}
\renewcommand{\arraystretch}{1.32}
\begin{tabular*}{\linewidth}{@{\extracolsep{\fill}}lcc@{}}
\toprule
\textbf{Parameter} & \textbf{Baseline} & \textbf{Alternative} \\
\midrule
Figures & Figure~\ref{fig:reoptimized-invariant-graph}--\ref{fig:baseline-overview},~\ref{fig:local-convergence} & Figure~\ref{fig:sigma3-debt-linear} \\
Discount rate $\rho$ & $0.05$ & $0.05$ \\
Risk aversion $\sigma$ & $1.50$ & $3.00$ \\
Labor disutility weight $\gamma_\ell$ & $0.50$ & $0.55$ \\
Government spending $(g_L,g_H)$ & $(0.14,\,0.35)$ & $(0.020,\,0.384)$ \\
Transition intensities $(q_{LH},q_{HL})$ & $(0.05,\,0.98)$ & $(0.03,\,0.03)$ \\
Interest rate floor $\underline r$ & $-0.05$ & $-0.02$ \\
Promise bounds $\lambda$ & $[1.45^{-1.5},\,0.90^{-1.5}]$ & $[1.45^{-1.5},\,0.90^{-1.5}]$ \\
First best attainable & Yes & No \\
\bottomrule
\end{tabular*}
\par\smallskip
\begin{minipage}{\linewidth}\footnotesize
\emph{Notes.} Both calibrations use an inverse Frisch elasticity of $\chi=0.72$
and an interest rate ceiling of $\overline r=1.50$.
Transition intensities are rounded to two decimal places.
Simulations use unrounded values.
\end{minipage}
\end{table}

\paragraph{Feasibility and rate decisions.}
Write $m=\log\lambda$, $\alpha_i=\rho+q_i(1-\theta)$ and $X=B\lambda$.
Between switches,
\begin{equation}\label{eq:sr-num-flow}
 \dot m=\alpha_i-r,\qquad \dot B=rB-S_i(\lambda),\qquad
 \dot X=\alpha_iX-H_i(\lambda).
\end{equation}
Starting from fiscal present-value bounds, we update the viable sets
for each fixed ratio. The inner calculation constructs feasible policies,
the outer one rules out infeasible states, and the gap remains
unclassified (Online Appendix~\ref*{app:open-bounds}). \citet*{judd-yeltekin-conklin-2003}
use inner and outer approximations for equilibrium payoffs in repeated games. Here we bound
the debt and promise pairs that admit a feasible continuation.

For a step of length $h$, integrating \eqref{eq:sr-embedded-dpp} over
the first switch time with $k_i=\rho+q_i$ gives
\begin{equation}\label{eq:sr-num-bellman}
\begin{aligned}
 W_i(B,\lambda;\theta)
 &=\max_{r(\cdot)}\bigg\{\int_0^h e^{-k_i t}
 \big[F_i(\lambda_t)+q_i V_j(B_t,\theta\lambda_t)\big]\dd t\\
 &\hspace{36mm}{}+e^{-k_i h}W_i(B_h,\lambda_h;\theta)\bigg\}.
\end{aligned}
\end{equation}
A switch delivers $(B_t,\theta\lambda_t)$ and allows a new ratio,
so the continuation is $V_j$. Without a switch the old ratio still
binds. Using $V_i$ in place of $W_i$ at $h$ would let the government
revise a promise merely because a numerical step had elapsed.
Online Appendix~\ref*{sec:baseline-grid} describes the solution in losses
relative to $\mathcal V^{FB}$.

\subsection{Lifetime feasibility and endogenous debt limits}\label{sec:baseline-debt}

Let $\mathcal D_i(\lambda)=\{b:(b,\lambda)\in\mathcal Y_i\}$.
A debt is feasible in both regimes if each admits some initial promise,
which may depend on spending. Requiring feasibility for every inherited
promise gives a smaller set,
\begin{equation}\label{eq:open-brackets}
 \mathcal B^{\mathrm{free}}=
 \bigcap_{i\in\{L,H\}}\ \bigcup_{\lambda\in K}\mathcal D_i(\lambda),
 \qquad
 \mathcal B^{\mathrm{all}}=
 \bigcap_{i\in\{L,H\}}\ \bigcap_{\lambda\in K}\mathcal D_i(\lambda).
\end{equation}
With $B_-\simeq-10.08210$ denoting the public asset limit, we obtain
\[
 [B_-,12.560667]\subseteq\mathcal B^{\mathrm{free}}
 \subseteq[B_-,12.564758],\qquad
 \mathcal B^{\mathrm{all}}\simeq[-4.595288,5.467175].
\]
Only the upper endpoint of $\mathcal B^{\mathrm{free}}$ remains
bracketed. Matching constructions and necessary conditions determine
both endpoints of $\mathcal B^{\mathrm{all}}$
(Online Appendix~\ref*{app:open-bounds}). Debt can leave this interval later.
Continued feasibility then depends on the promise delivered.

For example, $(b,\lambda_0)=(-8,0.73)$ is feasible in $H$ but
infeasible in $L$, where a lower promise restores feasibility.
Near $\overline\lambda$, the delivery restriction
$\theta\le\overline\lambda/\lambda$ pushes the selected ratio in $H$
toward one. This raises $\alpha_H$ and lowers the debt ceiling to
$S_H(\overline\lambda)/\rho\simeq5.467$ at the endpoint
(Figure~\ref{fig:reoptimized-invariant-graph}B).

Panel C shows a different asymmetry at $B_-$. The equations
$\ell_L=\underline\lambda$ and $H(\ell)=B_- A\ell$ give
$\ell_H\simeq0.59227$.
The feasible promises are $\mathcal K_L(B_-)=\{\ell_L\}$ and
$\mathcal K_H(B_-)=[\ell_L,\ell_H]$. Section~\ref{sec:baseline-results}
examines how this extra choice affects debt at the limit.

\begin{figure}[p]\singlespacing
\centering
\makebox[\linewidth][c]{\includegraphics[width=.895\paperwidth,%
  height=.915\textheight,keepaspectratio]{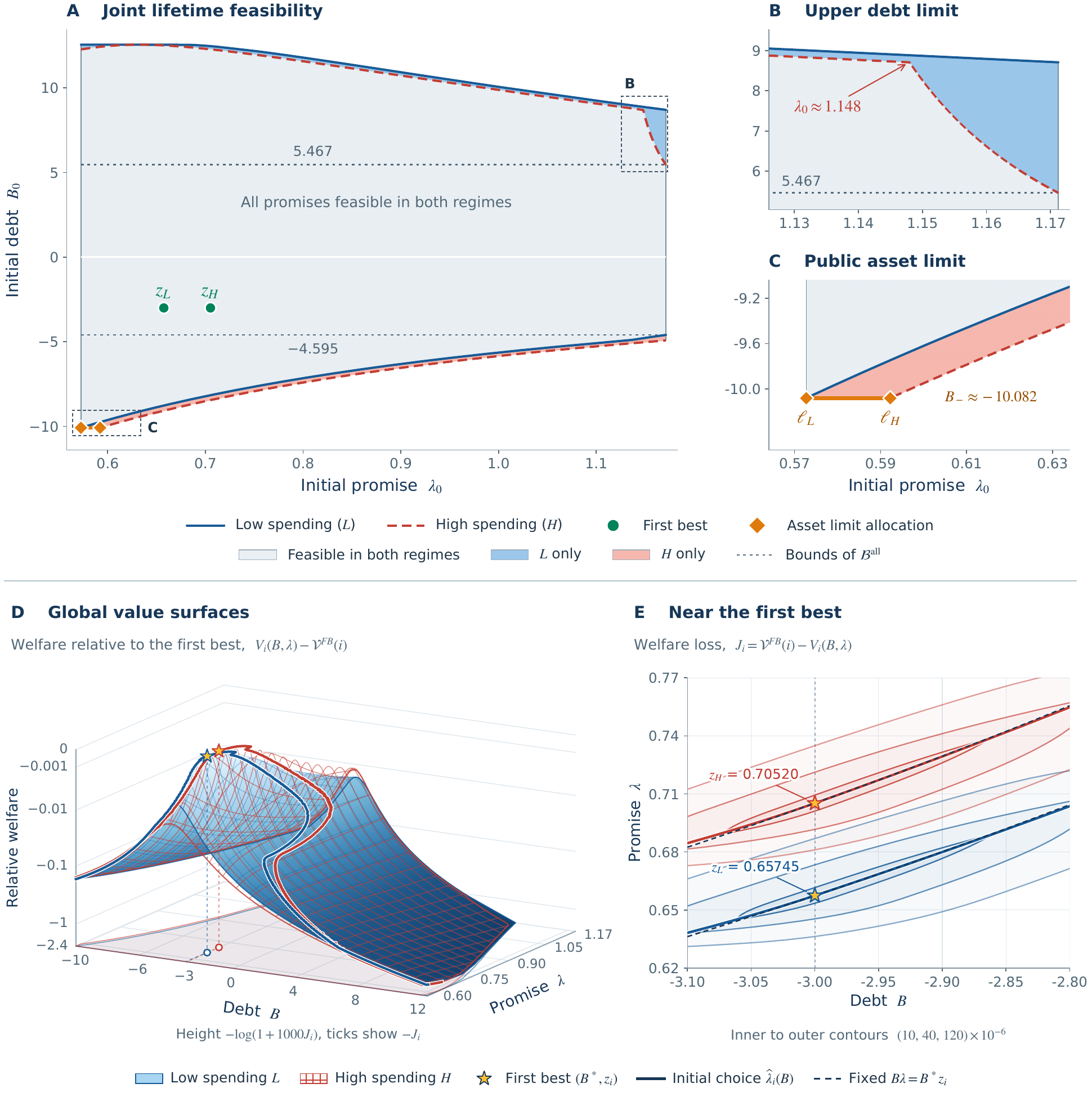}}
\captionsetup{font=small}
\caption{Lifetime feasibility and entry welfare. In A--C, curves bound the
inner sets. Blue or red shading requires exclusion by the other regime's
outer bound. Unresolved gaps are unshaded. In C, orange marks $\mathcal K_H(B_-)$.
In D and E, stars mark the first best.}
\label{fig:reoptimized-invariant-graph}
\end{figure}

Panel D plots entry welfare relative to the first best. The thick curves
trace the optimal initial promise at each debt level. In E, the low-loss
contours follow $B\lambda=B^*z_i$ near the first best, so a government
with fewer assets can limit the welfare loss by raising $\lambda_0$.
Neither $V_L$ nor $V_H$ is jointly concave in $(B,\lambda)$.
In $L$, for example, the loss at the midpoint of $P\simeq(6,0.915431)$
and $Q\simeq(4.717369,1.169574)$ exceeds $0.8355$, while the endpoint
losses are below $0.8192$ and $0.8272$, respectively
(Online Appendix~\ref*{sec:baseline-grid}).

\FloatBarrier
\subsection{Optimal policy at the first best and the public asset limit}\label{sec:baseline-results}

In Section~\ref{sec:common-zero-main} we chose transition intensities to
support a given debt level. Now take the generator $Q$ as given and allow
any finite number of states. Can one debt level support the first best
in every state? Let $z_i$ denote first-best marginal utility. At constant
debt $B^*$ and zero taxes, the Euler equation and government budget imply
\[
 r_i^{FB}=\rho-\frac{(Qz)_i}{z_i},\qquad
 r_i^{FB}B^*+g_i=0 \quad\text{for every }i .
\]
Suppose $z_i\in K$, $r_i^{FB}\in[\underline r,\overline r]$ for every $i$
and $\min_i r_i^{FB}>\rho/p$. If all ratios $-g_i/r_i^{FB}$ coincide,
zero taxes implement the first best at their common value $B_0=B^*$.
The reset ratios $\theta_{ij}=z_j/z_i$ deliver the first-best promise
at each switch, while asset income finances spending throughout each spell.
Lemma~\ref*{lem:exist-household-verify} verifies household optimality.
The invariant law is $\sum_i\nu_i\delta_{(B^*,z_i,i)}$.

In the baseline, the first best is attainable at $B^*=-3$.
The rates are $4.667\%$ in $L$ and $11.667\%$
in $H$. Their stationary mean is $4.9784\%$, about $2.16$ basis points
below $\rho$ (Corollary~\ref{cor:fb-rate-gap}).

With three states and $\sigma=3$, a recalibrated $Q$ also supports $B^*=-3$,
with $r_i^{FB}=g_i/3$ and mean rate $0.04981$ (Online Appendix~\ref*{app:three-state-fb}).

At the asset limit $B_-$ in the two-state baseline, starting in $L$ forces
the government to stay there and deliver $\ell_H$ at the first switch.
In $H$, inheriting $\ell_H$ also forces absorption. With a free initial
choice in $H$, every optimum chooses a lower promise and raises debt
strictly above $B_-$ through the first switch. Any finite return implies
absorption (Online Appendix~\ref*{sec:baseline-absorbing}).

\FloatBarrier
\subsection{Initial promises, interest rates and debt adjustment}\label{sec:initial-promises}

\paragraph{Choosing the initial promise.}
The distinction between a free and an inherited promise also matters
away from the asset limit. Each point in Figure~\ref{fig:initial-promises} solves a separate
date-zero problem \eqref{eq:sr-free}. Denote the selected promise
by $\widehat\lambda$ and initial effective debt by $X_0=b\widehat\lambda$.
As $b$ rises from $-3$ to $-1$ to $1$, the promise in $L$ rises
from $0.657$ to $0.925$ and falls to $0.661$. The same reversal occurs
in $H$ on all three grids. Throughout this range every promise in $K$
is feasible, so changes in the choice set cannot explain the reversal.

\begin{figure}[H]\singlespacing
\centering
\includegraphics[width=.99\linewidth]{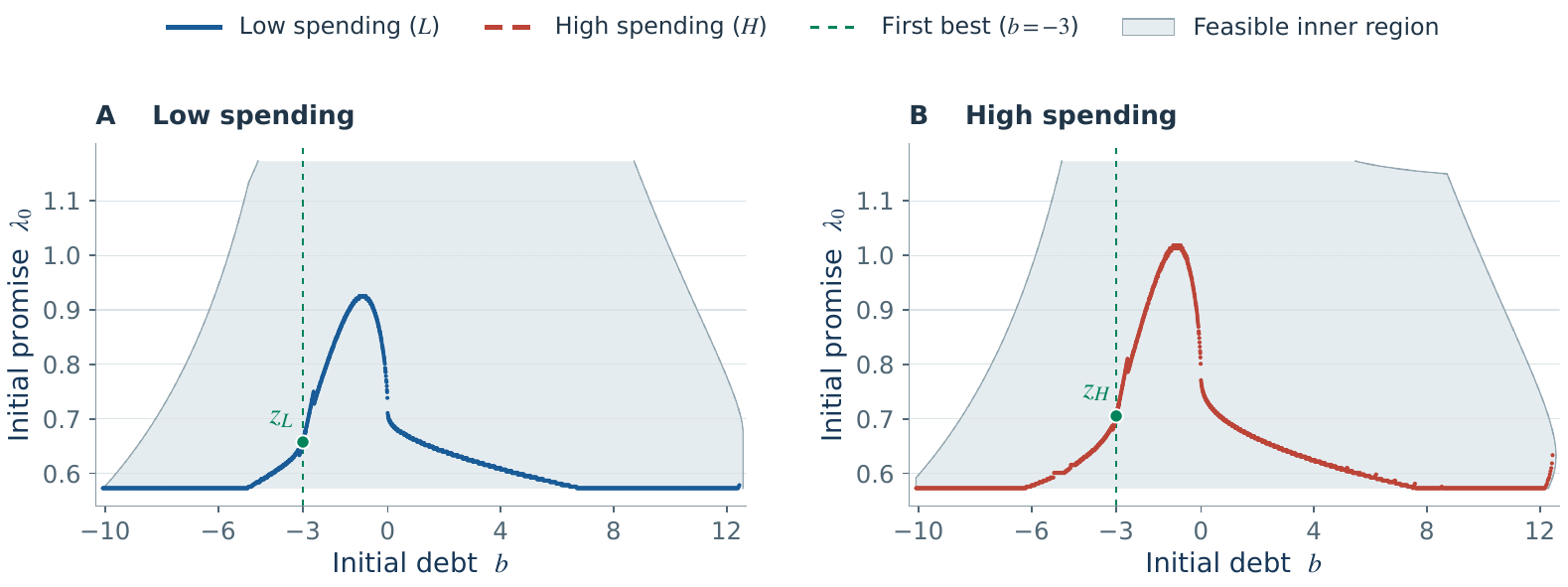}
\caption{Initial promises by spending regime. Shading shows the computed
inner region of lifetime feasibility. The colored points give the selected
promises. Green dots mark the first best in each regime.}
\label{fig:initial-promises}
\end{figure}

A higher promise lowers current consumption and changes the present
value of required weighted surpluses by $b\,\Delta\lambda_0$
in \eqref{eq:PV}. The valuation effect changes sign when the government
moves from holding assets to owing debt.

\paragraph{Interest rates and the direction of adjustment.}
For the selected initial rate $\widehat r$, \eqref{eq:sr-num-flow}
gives
\begin{equation}\label{eq:initial-motions}
 \dot B_{0+}=\widehat r b-S_i(\widehat\lambda).
\end{equation}
A higher rate increases interest income when $b<0$ and debt service
when $b>0$. At fixed $(b,\lambda,\theta)$ the direct rate effects
in $\dot X=\lambda\dot B+B\dot\lambda$ cancel
(Theorem~\ref{thm:effective-debt}).

\begin{figure}[!t]\singlespacing
\centering
\includegraphics[width=.99\linewidth]{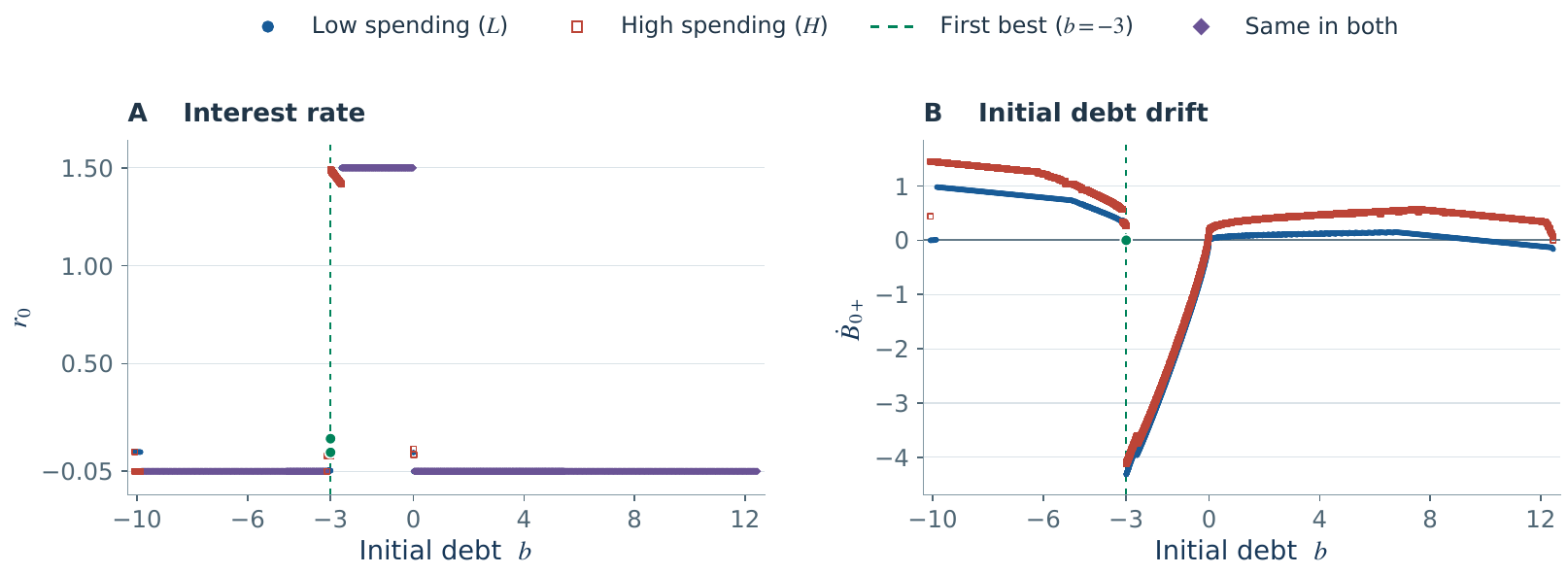}
\caption{Initial interest rates and debt adjustment. Purple diamonds mark
coincident choices in $L$ and $H$. Panel B gives the right derivative of
debt before a spending switch. Each horizontal coordinate is a different
initial debt.}
\label{fig:initial-controls}
\end{figure}

In Figure~\ref{fig:initial-controls}, the government selects the rate
floor at $b=-3.5$ to run down assets and the ceiling at $b=-1$ to
rebuild them. At $b=0$ only the primary balance matters for debt
and the two regimes give opposite drifts. The initial rate can be
interior there. For $b\ne B^*$, Theorem~\ref{thm:boundary} rules out
uniform slack in both rates and promises over the entire horizon.
If promises stay uniformly interior, rates must approach a bound
(Corollary~\ref{cor:rate-boundary}).

\FloatBarrier
\paragraph{Debt and effective debt.}
To compare debt with effective debt, follow the fine-grid policies in
Figure~\ref{fig:initial-controls} from $b=-2.5$ and $b=6$ until the first switch. At $b=-2.5$ the government
briefly earns the maximum rate of $1.5$ on its assets. In $L$ it
leaves the ceiling after just $0.082$ time units. Assets have already
grown by $13.1\%$, yet falling marginal utility leaves $X$ almost
unchanged, from $-1.864$ to $-1.870$.

At $b=6$, choosing $\widehat\lambda<z_i$ lowers $X_0$ relative to
the zero-tax benchmark $6z_i$. Temporary labor subsidies generate
primary deficits larger than the interest saving at the rate floor.
Both $B$ and $X$ initially rise. By $t=2$, $B$ falls in both states
while rising marginal utility keeps $X$ growing. A return to $B^*$
need not be monotone.

\paragraph{The value of choosing the promise.}
For $d=b-B^*$ close to zero, the optimal initial promise offsets the
first-order effect of $d$ on effective debt, so
$b\widehat\lambda-B^*z_i=O(|d|^{3/2})$.
The welfare loss is of order $|d|^3$. With the stationary
constant-debt promise $L_i(b)$ inherited, the loss is of order $d^2$
even when debt can subsequently adjust. With this inherited
promise, Proposition~\ref{prop:baseline-slow} also rules out a
uniform exponential rate of decay in mean square for the optimal
debt gap as $b$ varies near $B^*$.

\FloatBarrier
\Needspace{18\baselineskip}
\subsection{Debt dynamics with a freely chosen initial promise}\label{sec:baseline-paths}

Figure~\ref{fig:baseline-overview} traces debt when the government chooses
$\lambda_0$ once, before observing future spending shocks. Of the $44$
paths starting away from $B^*$, $33$ are closer to it at $t=1$ and $42$
at $t=10$.

For these simulations we use a separate grid. At each initial state we
compare the grid policy with feasible constant-debt policies and continuous
adjustment rules (Online Appendices~\ref*{app:path-grid}--\ref*{app:bridge}).
The grid policy has the lowest estimated loss in $20$ of the $24$ initial
states. In both regimes the government implements the first best at $b=-3$
and selects a continuous adjustment rule at $b=-2.5$.

\paragraph{The first time unit.}
The first ten time units occupy just $1\%$ of each panel.
Panels C and G start one unit on either side of $B^*$, at $-4$ and $-2$.
By $t=1$ the mean absolute debt gap has shrunk by $35.1\%$ and $55.7\%$,
respectively. Over the next nine time units mean debt changes by less
than $0.02$ in either case. The initial rate acts on the whole asset
position, but its direct effects cancel in $\dot X$. Over the first
unit of time the mean absolute gap $|X_t-z_{I_t}B^*|$ shrinks by
only $7.4\%$ and $4.0\%$. In panel K all four paths from $6$ initially
rise before turning down.

\begin{figure}[p]\singlespacing
\centering
\makebox[\linewidth][c]{\includegraphics[width=.895\paperwidth,%
  height=.915\textheight,keepaspectratio]{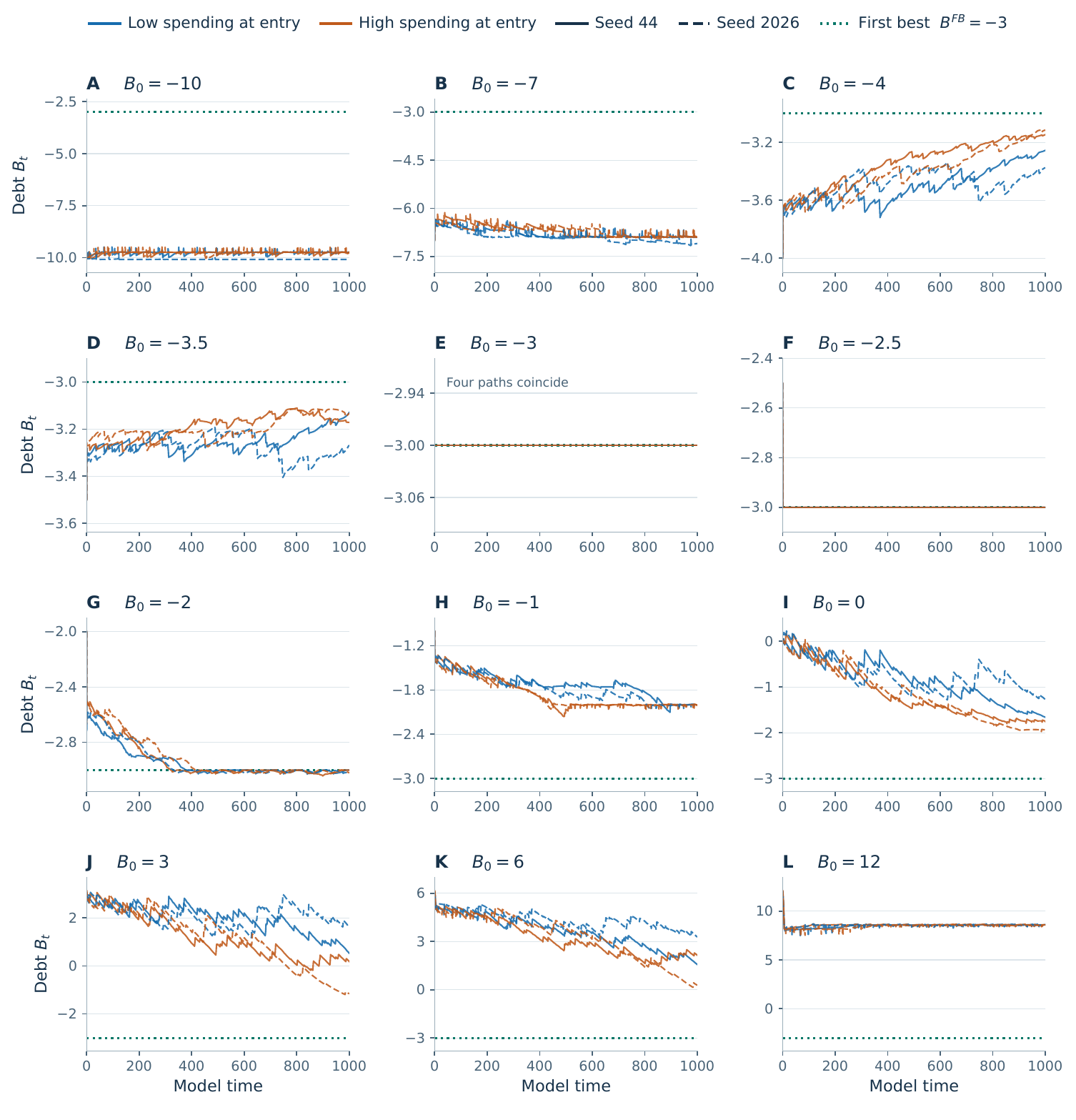}}
\captionsetup{font=small}
\caption{Debt paths with freely chosen $\lambda_0$. The dotted line marks
$B^*=-3$. For each initial spending state, the paths share the same
shock histories across initial debt levels. The horizontal axis is linear and
shows the first $1{,}000$ time units. Vertical scales differ across panels.}
\label{fig:baseline-overview}
\end{figure}

\Needspace{6\baselineskip}
\paragraph{How far does the initial movement carry debt?}
In panel F, the continuous rule selected at $b=-2.5$ has
$a=0.68$ (Online Appendix~\ref*{app:bridge}). The initial rates are
$1.391$ in $L$ and $1.398$ in $H$, both below the ceiling of $1.5$
selected by the fine-grid calculation in Section~\ref{sec:initial-promises}.
Under this rule all paths in panel F reach $B^*$ by $t=0.15$.

In panel B, mean debt rises from $-7$ to $-6.460$ by $t=1$, then falls to
$-6.950$ at the end of the displayed window ($t=1000$) and $-7.239$
at the end of the simulation ($t=2000$). The early reduction in the
debt gap has fully reversed by then.

These paths illustrate how the initial adjustment can differ from
subsequent movements. In both Figures~\ref{fig:baseline-overview}
and~\ref{fig:sigma3-debt-linear}, the computed policies still fail the
outer stability test after four corrections (Online Appendix~\ref*{app:path-grid}).
The longer paths therefore warrant caution when interpreting apparent
steady states.

\FloatBarrier
\paragraph{When the first best is infeasible.}
Figure~\ref{fig:sigma3-debt-linear} uses the alternative calibration in
Table~\ref{tab:simulation-parameters}. At the first best, \eqref{eq:PV}
makes debt a function of the spending state alone. Since risk-free debt
cannot jump at a switch, both states must support the same debt level.
Yet $-g_i/r_i^{FB}$ equals $-0.447$ in $L$ and $-7.045$ in $H$.

\begingroup
\setlength{\intextsep}{8pt}
\begin{figure}[H]\singlespacing
\centering
\includegraphics[width=1\linewidth]{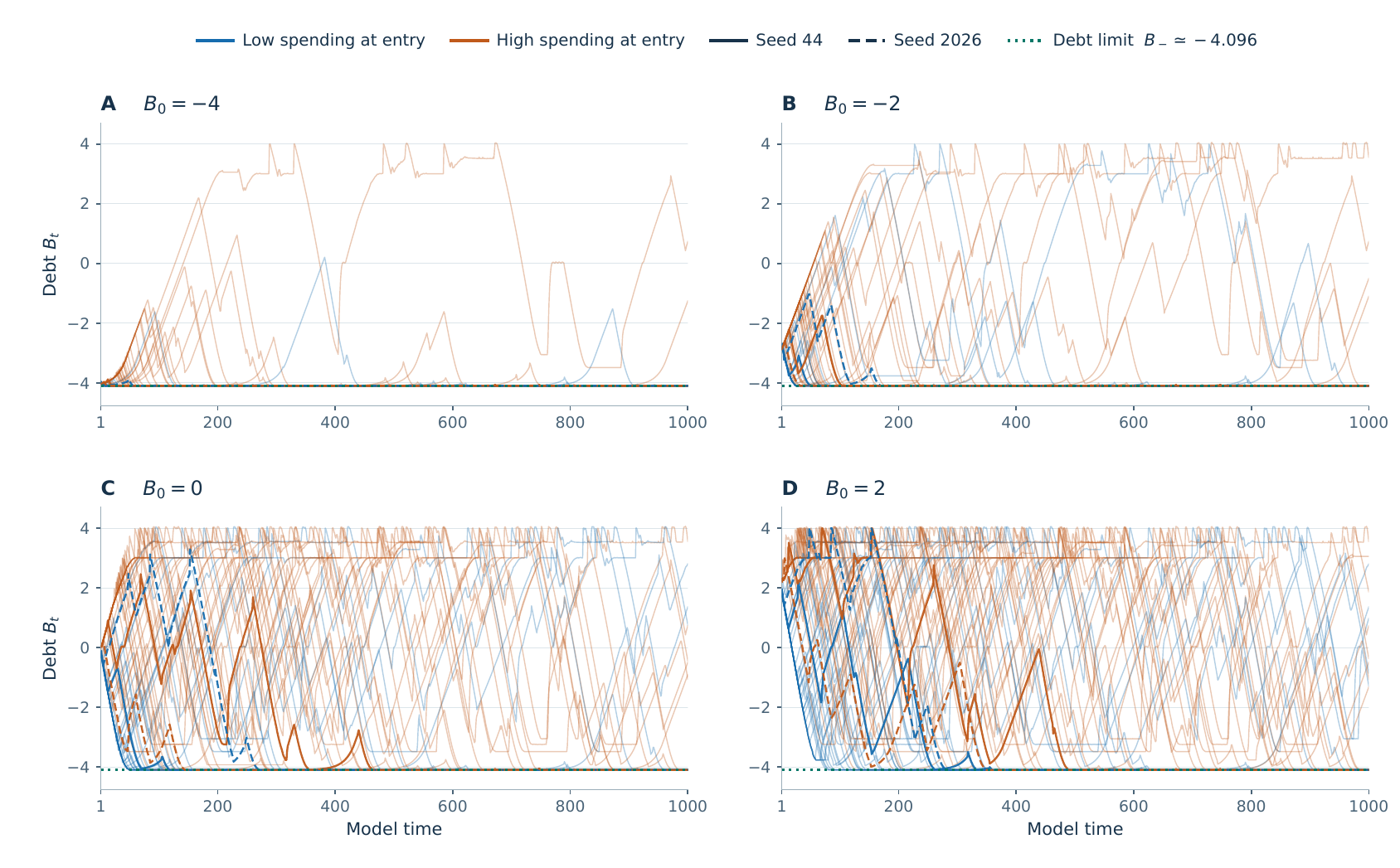}
\caption{Debt dynamics when the first best is infeasible.
The government chooses $\lambda_0$ freely. Paths are sampled at
dates $1,\ldots,1000$. Darker lines use the seeds in
Figure~\ref{fig:baseline-overview}.
The dotted line marks the debt floor $B_-\simeq-4.096$.}
\label{fig:sigma3-debt-linear}
\end{figure}
\endgroup

Consider $B_0=-2$. At every integer date from 751 to 1000, all four paths in
Figure~\ref{fig:baseline-overview}G lie within $0.05$ of $-3$, while the four highlighted
paths in Figure~\ref{fig:sigma3-debt-linear}B lie within $0.05$ of $B_-$.
Pooling all paths in each panel of Figure~\ref{fig:sigma3-debt-linear}, we find that
$79.2\%$, $60.2\%$, $28.8\%$ and $13.1\%$ of observations in panels A--D lie
within $0.01$ of $B_-$ at dates $1$--$250$. At dates $751$--$1000$, these shares
rise to $95.9\%$, $89.9\%$, $79.3\%$ and $70.1\%$, respectively.

\paragraph{Stationarity at the asset limit.}
With the inherited boundary promises, debt stays at $B_-$ while consumption
switches between $1.204$ in $L$ and $1.077$ in $H$.
Labor tax rates are $-11.09\%$ and $9.87\%$.
The stationary law assigns equal mass to both states
(Online Appendix~\ref*{app:path-grid}). Theorem~\ref{thm:stat-feas} ensures that
empirical limits of feasible policies are stationary. The growing concentration
near $B_-$ does not establish convergence to this particular law.

\FloatBarrier
\Needspace{11\baselineskip}
\subsection{Slow debt adjustment near the first best}\label{sec:baseline-local}

The government in Section~\ref{sec:baseline-paths} can choose its initial
promise. How fast does debt adjust once the promise is inherited?
We return to the baseline and start just below and just above $B^*=-3$,
at $b=-3.05$ and $-2.95$, to study adjustment from both sides.

A common marginal value $\xi$ implies a common tax rate and a reference
debt $\beta_i(\xi)$ in each state. We choose $\xi$ so that $\beta_i(\xi)=b$
in the initial state and start with the associated promise $\ell_i(\xi)$.
This tax-smoothing promise differs from the constant-debt promise $L_i(b)$
in Section~\ref{sec:initial-promises} (Online Appendix~\ref*{app:local-computation}).
Figure~\ref{fig:local-convergence} in Appendix~\ref{app:local-figure} follows
both paths under the same spending history for $12$ million time units.

\paragraph{Net adjustment over a spending cycle.}
At a switch, debt is continuous and the government delivers the
promised marginal utility at the agreed reset ratio. For a given
small nonzero $\xi$, the reference debt in $H$ lies closer to
$B^*$ than in $L$. Debt can therefore move toward $B^*$ in $H$
and back in $L$ even when $\xi$ changes little.

Net adjustment is small over a complete spending cycle. Comparing
successive entries into $H$ from $b=-3.05$, the mean reduction in the
debt gap is $6.09\times10^{-5}$ in $H$. The reversal in $L$ leaves
just $2.47\times10^{-9}$ per cycle (Figure~\ref{fig:local-convergence}b).

\paragraph{Time to halve the debt gap.}
We observe $|B_t-B^*|$ at the end of the initial rate adjustment in each
spell. Within each state we measure the time between first crossings
of successive thresholds and take the median across spending histories. For $b=-3.05$,
the medians in $L$ are $0.660$, $1.327$, $2.626$ and $5.267$ million
time units as the threshold halves from $0.016$ to $0.001$.
Each halving takes about twice as long as the previous one.
Across both states and both sides of $B^*$, the ratios of successive
medians range from $1.975$ to $2.017$ (Online Appendix~\ref*{app:local-computation},
Table~\ref*{tab:local-halvings}). Exponential decay would give constant
halving times. This local experiment does not establish an asymptotic
rate for the Ramsey optimum.

\paragraph{Rates, marginal utility and effective debt.}
In Figure~\ref{fig:local-convergence}(c), rates continue to switch between
neighborhoods of $4.67\%$ and $11.67\%$. Visits to the bounds at the start
of a spell shorten as the gap narrows. In panel (d), marginal utility
approaches $z_i$ from opposite sides within each state.

Even at the first best, changes in marginal utility move $X_t=\lambda_t B_t$
at switches. Panel (e) subtracts $z_{I_t}B^*$ to reveal the slower adjustment.
Within each state the two gaps are proportional to first order. From
$-2.95$ both shrink by $4.94\%$ between the first and last $L$ observations
in the shaded window. Thus the large difference in adjustment speeds
in Section~\ref{sec:baseline-paths} largely disappears near the first best.

\Needspace{8\baselineskip}
\paragraph{Martingale convergence and the debt limit.}
If optimal rates and promises are uniformly interior on $[0,T]$, the interior
condition \eqref{eq:var7} makes $Z$ a bounded martingale under the pricing law
$\mathbb Q_T$ in \eqref{eq:main-densities}.
If this holds for every $T$ and the pricing laws extend to a common
$\mathbb Q$, then $Z_t$ converges $\mathbb Q$-almost surely. The switch
intensities $q_i\theta_{ij,t}$ under $\mathbb Q_T$ and $q_i$ under $\Pp$
can differ, so $Z$ can drift under $\Pp$ (Appendix~\ref{app:physical-limit}).
The next result holds under $\Pp$ even when constraints bind.
Write $\tau_t=T_{I_t}(\lambda_t)$.

\Needspace{5\baselineskip}
\begin{proposition}[Equivalent conditions for convergence to the first best]\label{prop:physical-limit}
Under the baseline calibration, the following events agree $\Pp$-almost surely for every feasible policy.
\begin{equation}\label{eq:physical-limit}
 \{Z_t\text{ converges}\}=\{Z_t\to0\}=\{\tau_t\to0\}=\{B_t\to B^*\},
 \qquad B^*=-3 .
\end{equation}
On these events $\lambda_t-z_{I_t}\to0$.
\end{proposition}
\begin{proof}[Proof sketch]
If $Z_t$ converges, fiscal valuation gives a limiting debt for each state.
Both states recur and debt is continuous at switches, so these limits coincide.
Only $Z=0$ permits a common limit. Conversely, $B_t\to B^*$ forces
$\lambda_t$ to track $z_{I_t}$ by the effective debt equation
(Appendix~\ref{app:physical-limit}).
\end{proof}

\FloatBarrier
\endgroup

\section{Conclusion}\label{sec:conclusion}

At a constant interest rate, a government that saves enough to cover peak
spending may need distortionary labor subsidies to return excess income to
households in other states. At the baseline first best, interest income rises
one for one with spending. A fixed stock of assets then finances every state
without taxes or subsidies. Households still bear the resource cost of
public spending through changes in consumption and work.

How much wealth a government can use depends on its promises.
At the asset limit, an inherited promise can force the government to retain
all its assets when spending rises. A government choosing its initial promise
in the same circumstances draws them down. Near the first best, that choice
reduces the welfare loss from quadratic to cubic in the debt gap relative
to inheriting a promise supporting constant debt.

With quasi-linear preferences and the stated transition condition, the effects
of initial debt vanish in finite time almost surely. With risk aversion, debt can adjust
rapidly under a free initial choice. Small gaps persist in local simulations
with inherited promises.
In the baseline, debt approaches its first-best level if and only if labor
taxes vanish. Which initial positions lead there under optimal policy?
When the first best is infeasible, can fiscal history select among different
long-run distributions of debt?

\clearpage
\begingroup
\small\singlespacing
\setlength{\bibsep}{8pt plus 1pt minus 1pt}

\endgroup
\clearpage

\appendix
\setstretch{1.08}
\phantomsection
\pdfbookmark[1]{Appendices}{core-appendices}
\begin{center}
{\Large\bfseries Appendices}
\end{center}
\noindent
Appendices~\ref{app:flow}--\ref{app:mix} connect optimal feedback to
stationarity in the quasi-linear model. Appendices~\ref{app:general-record}--\ref{app:longrun}
give the CRRA proofs. Appendix~\ref{app:local} studies welfare and convergence
near the first best and includes the local simulations in Figure~\ref{fig:local-convergence}.
References beginning with O lead to the online appendix.

\section{Boundary feedback and the debt flow}\label{app:flow}

\subsection{One-sided derivatives and optimal feedback}\label{app:traces}
Define the one-sided derivatives
\begin{equation}
p_i^L=V_{i,+}'(L),\qquad p_i^U=V_{i,-}'(U),
\label{eq:ql-detail-3.2.11}
\end{equation}
where the upper endpoint derivative can take extended-real values.

\begin{proposition}[One-sided derivatives and optimal revenue]\label{res:traces}
The following hold without $(Q_U)$.
\begin{enumerate}[label=\arabic*.]
\item All $p_i^L$ are finite; $p_i^U$ is finite for $i<m$; and $p_m^U=-\infty$.
\item The interior feedback extends continuously to the closed domain by
\begin{equation}
\bar z_i(L)=(\Gamma')^{-1}(p_i^L),\quad
\bar z_i(U)=(\Gamma')^{-1}(p_i^U)\ (i<m),\quad
\bar z_m(U)=\overline Z.
\label{eq:ql-detail-3.2.12}
\end{equation}
\item For $\bar b_i(B)=\rho B+g_i-\bar z_i(B)$, $\bar b_i(L)\ge0$, $\bar b_i(U)\le0$, and $\bar
b_m(U)=0$. The feedback generates a unique closed-domain absolutely continuous debt flow, attains $V$,
and satisfies the closed-domain ordering and stability estimates in \eqref{eq:legacy-K.10}.
\item The one-sided envelope identities for the actual feedback are
\begin{equation}
V_{i,+}'(L)=\Gamma'(\bar z_i(L)),\qquad
V_{i,-}'(U)=\Gamma'(\bar z_i(U))\quad(i<m).
\label{eq:ql-detail-3.2.13}
\end{equation}
At the maximal-expenditure upper corner the extended limit is $V_{m,-}'(U)=\Gamma'(\overline Z-)=-\infty$.
\end{enumerate}
The finite lower trace also satisfies the constrained Hamiltonian inequality
\begin{equation}
(\rho L+g_i)p+\mathsf K^c(p)
\ge(\rho L+g_i)p_i^L+\mathsf K^c(p_i^L),\qquad p\ge p_i^L.
\label{eq:ql-detail-3.2.14}
\end{equation}
The corresponding upper inequality holds for $p\le p_i^U$ in nonmaximal regimes. At the maximal upper
corner the Bellman identity is
\begin{equation}
\rho V_m(U)=\Gamma(\overline Z)-g_m+(QV(U))_m.
\label{eq:ql-detail-3.2.15}
\end{equation}
\end{proposition}

The envelope identities describe the continuous representative of the optimal fiscal feedback. Boundary
occupation and dynamic Euler compensation are treated in Section~\ref{sec:ql-stopped-shadow}.

Online Appendix~\ref*{app:of} proves the trace limits and verifies the
Bellman identity at the singular corner. The flow construction below
connects these endpoint conditions to optimality and the Markov property.
\subsection{Unique Feasible Debt Flow on the Closed Domain}\label{app:order}

\begin{proof}
The interior feedback is increasing in debt and has a continuous extension; hence for $L\le x<y\le U$,
\begin{equation}
\bar b_i(y)-\bar b_i(x)
=\rho(y-x)-[\bar z_i(y)-\bar z_i(x)]\le\rho(y-x).
\label{eq:legacy-K.9}
\end{equation}
Extend $\bar b_i$ constantly outside $[L,U]$ at its endpoint values. The extension is continuous,
bounded and satisfies the same one-sided Lipschitz estimate. Standard Euler polygonal approximations are
uniformly bounded and equicontinuous on finite intervals. Arzel\`a--Ascoli and uniform continuity of the
drift produce an absolutely continuous solution of the integral equation, and boundedness permits global
extension.

The inward conditions \textup{(\ref*{eq:legacy-K.4})}, \textup{(\ref*{eq:legacy-K.6})} and $\bar b_m(U)=0$ preserve $[L,U]$.
Indeed, applying the absolutely continuous positive-part chain rule to $(L-B_t)^+$ and $(B_t-U)^+$ shows
both are nonincreasing when positive and vanish initially. For two solutions, \eqref{eq:legacy-K.9}
gives \(\frac d{dt}|B_t^y-B_t^x|^2\le2\rho|B_t^y-B_t^x|^2,\) so Gr\"onwall yields
\begin{equation}
|B_t^y-B_t^x|\le e^{\rho t}|y-x|.
\label{eq:legacy-K.10}
\end{equation}
This proves uniqueness and continuous dependence. Initial debt ordering is preserved by uniqueness at a meeting point.

On a realized finite-state chain path, concatenate the corresponding deterministic flows at successive
expenditure jumps, preserving debt continuously. Finite jump activity and continuous flow dependence
give a progressively measurable, nonanticipative global debt path. The revenue $\bar z_{I_t}(B_t)$ is
bounded, and the original government budget holds.
\end{proof}

\subsection{One-Sided Envelope and Closed-Domain Markov Dynamics}\label{app:markov}

\begin{proof}
Online Appendix~\ref*{app:of} identifies the one-sided derivatives. Applying the feedback
limits in Online Appendix~\ref*{app:inward} to the optimal policy verified in Online Appendix~\ref*{app:optflow}
gives \eqref{eq:ql-detail-3.2.13}. At the maximal upper corner,
$\bar z_m(U)=\overline Z$ and $\Gamma'(\overline Z-)=-\infty$.
The feedback $\bar z_i$ is strictly increasing on the closed domain: for $x<y$, select $x<x_1<x_2<y$ in
the interior and use $\bar z_i(x)\le z_i(x_1)<z_i(x_2)\le\bar z_i(y)$. The recovered tax rate increases,
while labor and private consumption decrease with debt at fixed expenditure.

The global flow is a measurable functional of current debt, current regime and future Markov-chain
increments. At stopping times, the chain's strong Markov property and flow uniqueness identify the
continuation law with the law restarted from the current state. The joint process is a c\`adl\`ag strong
Markov family. The estimate \eqref{eq:legacy-K.10}, uniform continuity of test functions on $\mathcal
K$, and dominated convergence give the Feller property. The speed bound and the uniform $O(t)$
probability of a jump also imply $\|P_tf-f\|_\infty\to0$ as $t\downarrow0$ for every continuous $f$.

These arguments also identify the optimal law under intensity-preserving enlargements. The conditional
projection in Online Appendix~\ref*{app:ql-select} preserves feasibility and improves welfare strictly unless
the control already equals its projection almost everywhere. Uniqueness on the canonical chain therefore
identifies the entire joint law. The same conclusion holds for randomized revenue choices by taking
their barycenters first. For converging initial debts and a common chain, \eqref{eq:legacy-K.10} gives
uniform convergence of debt on each finite horizon. Uniform continuity of the feedback then gives
convergence of revenues there, and their common bound gives convergence in discounted $L^2$ on the
infinite horizon.
\end{proof}

\section{Drift signs and boundary hitting}\label{app:hit}
\subsection{Interior drift signs and departure from the lower limit}\label{app:ql-sign}
For $L<B<U$, Lemma~\ref*{res:weak-euler} gives $(Qp)_i=0$ at a zero of $b_i$. Elsewhere $p_i'\le-m_V<0$ and $b_ip_i'=-(Qp)_i$. Thus
\[
 \operatorname{sgn} b_i(B)=\operatorname{sgn}(Qp(B))_i.
\]
Since $\nu Qp=0$ and $\nu_i>0$, both signs occur unless $Qp=0$. In the latter case irreducibility makes
$p$ constant across regimes and all drifts vanish. But then $p_i=\Gamma'(\rho B+g_i)$ differs across
regimes. This proves the interior claim of Theorem~\ref{th:ql-hitting}.

At the lower limit the same argument gives a sign restriction in each tangential regime.
\begin{proof}
Fix a regime with $\bar b_i(L)=0$. Suppose $(Qp^L)_i>0$. Continuity gives $c,\varepsilon>0$ such that
$(Qp(B))_i\ge c$ for $L<B<L+\varepsilon$. By Lemma~\ref*{res:weak-euler}, a zero of $b_i$ would imply $(Qp)_i=0$, so $b_i$
does not vanish on this neighborhood. The classical Euler equation and strong concavity give
$p_i'\le-m_V<0$. Thus $b_i=-(Qp)_i/p_i'>0$. Since $b_i(L)=0$, the one-sided Lipschitz estimate implies
$0<b_i(B)\le\rho(B-L)$. Therefore
\begin{equation}
-p_i'(B)=\frac{(Qp(B))_i}{b_i(B)}
\ge\frac c{\rho(B-L)}.
\label{eq:legacy-O.5}
\end{equation}
Integrating from $L+\delta$ to $L+\varepsilon_0$, with $0<\delta<\varepsilon_0<\varepsilon$, yields
\(p_i(L+\delta)-p_i(L+\varepsilon_0) \ge\frac c\rho\log\frac{\varepsilon_0}{\delta}.\) The left side has
a finite limit as $\delta\downarrow0$ by Online Appendix~\ref*{app:lowtrace}, while the right side diverges. Hence
\begin{equation}
\bar b_i(L)=0\quad\Longrightarrow\quad(Qp^L)_i\le0.
\label{eq:legacy-O.6}
\end{equation}
\end{proof}

If all lower drifts vanished, $p_i^L=\Gamma'(\rho L+g_i)$ would have a unique minimum in regime $m$,
giving $(Qp^L)_m>0$. This contradicts \eqref{eq:legacy-O.6}. Hence some regime has strictly inward drift
at $L$.

\subsection{Martingale convergence and spending risk}\label{app:ql-risk}

Fix any interior initial state $x=(i,B)$. Write $\tau_D=\inf\{t\ge0:B_t=D\}$ for $D=L,U$
and $\tau_\partial=\tau_L\wedge\tau_U$. We first show that
\begin{equation}
 \mathbb P_x(\tau_\partial<\infty)>0 .
 \label{eq:ql-either-hit}
\end{equation}
This step requires only irreducibility. Suppose instead that $\tau_\partial=\infty$ almost surely.
Stop at time $n$ or upon leaving $(L+\delta_n,U-\delta_n)$, whichever comes first, with
$\delta_n\downarrow0$ and $\delta_1<\min\{B-L,U-B\}$. By continuity the stopping times increase
to infinity almost surely. Proposition~\ref*{res:jump-euler} makes each stopped price a bounded
martingale. Thus, with $q_0=\lim_{z\to-\infty}\Gamma'(z)=1/(1+\chi)$,
\begin{equation}
 M_t=q_0-P_t\ge q_0-\Gamma'(\rho L+g_1)>0
 \label{eq:ql-gap-positive}
\end{equation}
is a nonnegative local martingale and hence a supermartingale. By the supermartingale
convergence theorem $M_t\to M_\infty<\infty$ almost surely. The strict uniform gap in
\eqref{eq:ql-gap-positive} gives $P_\infty=q_0-M_\infty<q_0$. Since the same inverse marginal
return applies in every regime, the feedback revenue $Z_t=(\Gamma')^{-1}(P_t)$ converges almost
surely to $(\Gamma')^{-1}(P_\infty)$.

\emph{The implied forecast.}
Bounded debt eliminates the terminal term in the discounted budget. For
$Y_t=\int_0^\infty e^{-\rho s}G_{t+s}\,ds$ and $A_t=Z_t/\rho-B_t$, we obtain
\begin{equation}
 B_t=\int_0^\infty e^{-\rho s}(Z_{t+s}-G_{t+s})\,ds,\qquad
 Y_t-A_t=\int_0^\infty e^{-\rho s}(Z_{t+s}-Z_t)\,ds .
 \label{eq:ql-pv-forecast}
\end{equation}
The second integral tends to zero almost surely by dominated convergence, since revenue
takes values in $[z_-,\overline Z]$. The same bound gives convergence in $L^2$.

\emph{The irreducible forecast error.}
Let $h=(\rho\Id-Q)^{-1}g$ and $c_i=\sum_{j\ne i}q_{ij}(h_j-h_i)^2$. Applying the jump
formula to $e^{-\rho s}h_{I_s}$ and letting the horizon tend to infinity gives
\begin{equation}
 Y_0=h_{I_0}+
 \sum_{i\ne j}\int_0^\infty e^{-\rho s}(h_j-h_i)\,d\widetilde N_{ij}(s).
 \label{eq:ql-risk-representation}
\end{equation}
The terminal value vanishes and the discounted integrands are square-integrable against
the jump intensities. Distinct transition counts never jump together. The martingale
isometry therefore yields
\begin{equation}
 v_i:=\operatorname{Var}_i(Y_0)
 =\mathbb E_i\int_0^\infty e^{-2\rho s} c_{I_s}\,ds
 =[(2\rho\Id-Q)^{-1}c]_i .
 \label{eq:ql-risk-resolvent}
\end{equation}
If $h$ were constant, $g=(\rho\Id-Q)h$ would be constant. Hence some edge of the irreducible
chain joins distinct values of $h$, so $c\ge0$ and $c\ne0$. Every entry of $e^{sQ}$ is positive
for $s>0$, giving $v_*=\min_i v_i>0$. The Markov property and the
$\mathcal F_t^I$-measurability of $A_t$ imply
\begin{equation}
 \mathbb E_x[(Y_t-A_t)^2]
 \ge\mathbb E_x[\operatorname{Var}(Y_t\mid\mathcal F_t^I)]
 =\mathbb E_x[v_{I_t}]\ge v_*>0 .
 \label{eq:ql-risk-floor}
\end{equation}
This contradicts $L^2$ convergence in \eqref{eq:ql-pv-forecast} and proves
\eqref{eq:ql-either-hit}. We establish almost-sure hitting in Appendix~\ref{app:hit-results}.

\subsection{Why debt cannot reach the upper limit}\label{app:ql-upper}

In regime $m$, Proposition~\ref{res:traces} gives $p_m(U-)=-\infty$. Suppose the debt flow in $m$
approaches $U$ at a finite time $T$ and restart on its final interior segment.
For $t_n\uparrow T$ with $t_n<T$, let $S$ be the first jump time. By optional sampling
$q_0-P_{S\wedge t_n}$ is a nonnegative martingale in $n$ and has a finite limit almost surely.
On $\{S>T\}$, an event of probability $e^{-a_mT}>0$, it would diverge.
Online Appendix~\ref*{app:hold} gives the localization.

Now fix $i<m$ with $q_{im}>0$. The other upper traces are finite, so
$(Qp(B))_i\to-\infty$ as $B\uparrow U$. Appendix~\ref{app:ql-sign} implies $b_i(B)<0$ near $U$.
In fact $\bar b_i(U)<0$. Suppose $\bar b_i(U)=0$ and write $\phi_i(s,B)$ for debt while $i$
persists. By \eqref{eq:legacy-K.10}, for any fixed $t>0$ and $B$ sufficiently close to $U$,
\[
 0<U-B\le U-\phi_i(s,B)\le e^{\rho t}(U-B),\qquad 0\le s\le t .
\]
Stop $q_0-P$ at the first jump or at $t$. For each such $B$, debt remains in a compact
interior interval up to this stopping time. Retaining just the jumps to $m$ in its expectation gives
\begin{equation}
 q_0-p_i(B)\ \ge\
 \int_0^t e^{-a_i s}q_{im}\,[q_0-p_m(\phi_i(s,B))]\,ds .
 \label{eq:ql-upper-switch}
\end{equation}
As $B\uparrow U$ the left side has a finite limit and the right side diverges, a contradiction.
Irreducibility ensures at least one direct predecessor of $m$. Thus each endpoint has an
inward regime and neither is permanently absorbing.

Under $(Q_U)$ the strict inward drift holds for every $i<m$. A finite first hit from below
would have a final interior segment in a single regime, since jumps are locally finite and
debt is continuous. The preceding arguments exclude every possible regime, even when the
putative hit is at a switch or follows a visit to $L$. Hence
\begin{equation}
 \mathbb P_{i,B}(\tau_U<\infty)=0\quad(B<U),\qquad
 \mathbb P_x(\tau_L<\infty)=\mathbb P_x(\tau_\partial<\infty)>0
 \quad(x\text{ interior}).
 \label{eq:ql-detail-3.2.19}
\end{equation}

\subsection{From positive probability to a uniform hitting bound}\label{app:hit-results}

\begin{theorem}[Lower-boundary hitting and uniform tails]\label{res:hit-tail}
For an irreducible chain there exist $T_{\rm hit}<\infty$ and $\epsilon_{\rm hit}\in(0,1)$, independent
of the initial state, such that
\begin{equation}
\inf_{x\in\mathcal K}\mathbb P_x(\tau_L\le T_{\rm hit})\ge\epsilon_{\rm hit},
\qquad
\sup_{x\in\mathcal K}\mathbb P_x(\tau_L>nT_{\rm hit})
\le(1-\epsilon_{\rm hit})^n,\quad n\ge0.
\label{eq:ql-detail-3.2.23}
\end{equation}
Consequently,
\begin{equation}
\mathbb P_x(\tau_L<\infty)=1,\qquad
\sup_{x\in\mathcal K}\mathbb E_x\tau_L
\le\frac{T_{\rm hit}}{\epsilon_{\rm hit}}<\infty.
\label{eq:ql-detail-3.2.24}
\end{equation}
Uniform exponential moments exist for $0<\lambda<-\log(1-\epsilon_{\rm hit})/T_{\rm hit}$.
\end{theorem}

\begin{proof}
Suppose each interior state has a positive probability of hitting $L$ in finite time.
Under $(Q_U)$ this follows from
\eqref{eq:ql-detail-3.2.19}. We prove the same fact for the remaining chains below.

\emph{Reference paths from the upper limit.}
Choose a regime $j$ with $\bar b_j(U)<0$ and a time $s>0$ so small that
$s\max_{i,B}|\bar b_i(B)|<U-L$. From any $(i,U)$, the event $I_s=j$ has positive
probability. Almost surely on this event the last spell in $j$ has positive duration,
so $L<B_s<U$. Conditioning at $s$ gives $\mathbb P_{i,U}(\tau_L<\infty)>0$.
This argument also covers $(m,U)$ without evaluating its shadow price.

For each $i$ choose $T_i<\infty$ with $r_i=\mathbb P_{i,U}(\tau_L\le T_i)>0$.
Put $T_{\rm hit}=\max_i T_i$ and $\epsilon_{\rm hit}=\min\{1/2,\min_i r_i\}$.
On the same spending path, debt from $(i,B)$ never exceeds debt from $(i,U)$
by Proposition~\ref{th:ql-order}. When the latter first hits $L$, both debts must
equal $L$. This proves the uniform one-block bound. Conditional on survival to
$nT_{\rm hit}$, the Markov property in Appendix~\ref{app:markov} bounds the probability
of surviving the next block by $1-\epsilon_{\rm hit}$. Iteration gives
\eqref{eq:ql-detail-3.2.23}. Summing the tail gives \eqref{eq:ql-detail-3.2.24},
and the exponential moment is bounded by
$e^{\lambda T_{\rm hit}}\sum_{n\ge0}[(1-\epsilon_{\rm hit})e^{\lambda T_{\rm hit}}]^n$.

\emph{Extension to an arbitrary irreducible chain.}
For $i<m$ with $\bar b_i(U)=0$, Appendix~\ref{app:ql-upper} gives $q_{im}=0$. Moreover,
\[
 d_i:=\sum_{j\ne i,\,j<m}q_{ij}(p_j^U-p_i^U)=\lim_{B\uparrow U}(Qp(B))_i\ge0.
\]
Indeed, if $d_i<0$, then $b_i<0$ near $U$ and \eqref{eq:legacy-K.9} implies
$-b_i(B)\le\rho(U-B)$. The Euler equation gives
$-p_i'(B)\ge |d_i|/[2\rho(U-B)]$, contradicting finiteness of $p_i^U$ upon integration.

From any initial state other than $(m,U)$, set $M_t=q_0-p_{I_t}(B_t)$ before
$\tau_L$ and $M_t=0$ thereafter. The singular state $(m,U)$ cannot occur before $\tau_L$.
A spell in $m$ cannot reach $U$ by Online Appendix~\ref*{app:hold}. A jump into $m$ at $U$
has zero intensity in tangential regimes, and the strictly inward regimes spend zero
time at $U$. The compensator of such jumps therefore vanishes.

Let $S$ denote the first jump. For any starting state $y$ with finite price and $B>L$,
\begin{equation}
 \mathbb E_y[M_{t\wedge S}]\le M_0 .
 \label{eq:ql-first-super}
\end{equation}
To see this, write $y=(i,B)$ and $n_i=q_0-p_i$. For $t$ before the no-switch path
$\phi_i$ hits $L$, the left side is
\[
 e^{-a_i t}n_i(\phi_i(t,B))+
 \int_0^t e^{-a_i s}\sum_{j:q_{ij}>0}q_{ij} n_j(\phi_i(s,B))\,ds .
\]
Its derivative is zero in the interior by the Euler equation and equals $-e^{-a_i t}d_i\le0$
during a spell at $U$. At a first contact with $U$ the finite traces give continuity.
For an inward start at $U$, integrate from a positive time and pass to zero using
$n_i(U-)<\infty$ and monotone convergence of the nonnegative integral. At $L$ the
no-switch term drops to zero and the integral stops. This proves \eqref{eq:ql-first-super}.
Iterating at successive jumps bounds $\mathbb E_y[M_{t\wedge S_n}]$ by $M_0$ for the
$n$th jump $S_n$. Nonexplosion and Fatou's lemma give $\mathbb E_yM_t\le M_0$.
Restarting at any deterministic time before the lower hit shows that $M$ is a nonnegative
supermartingale. If $\tau_L=\infty$ almost surely from an interior state, supermartingale convergence
again forces revenue to converge, since the uniform gap in \eqref{eq:ql-gap-positive}
and the inverse revenue rule extend to all finite upper traces. Equations~\eqref{eq:ql-pv-forecast}--\eqref{eq:ql-risk-floor}
give the same contradiction. This establishes the required positive probability.
\end{proof}

\subsection{Local speed near the lower limit}\label{app:ql-speed}

We now quantify how long it takes to cover the last $x$ units of debt during a single
spending spell. This local estimate will be used to identify a common state at a fixed date.

\begin{corollary}[Local speed of adjustment]\label{res:hit-speed}
Under irreducibility, there exist a regime $k$ and $\eta_L>0$ such that
\begin{equation}
\bar b_k(L)=0,\qquad (Qp^L)_k<0,\qquad
b_k(L+x)\sim-\sqrt{2\eta_Lx}\quad(x\downarrow0).
\label{eq:ql-detail-3.2.22}
\end{equation}
Starting sufficiently close to $L$ in regime $k$, optimal debt reaches $L$ in finite time with positive
probability on a prescribed holding event.
\end{corollary}

\begin{proof}[Proof of Corollary~\ref{res:hit-speed}]
By Proposition~\ref{res:traces}, $p_i^L=\Gamma'(\bar z_i(L))$ is finite and $\bar b_i(L)\ge0$ in every regime.

First, \(p^L\) cannot be a constant vector. If all components equal \(c\), all lower-end revenue traces
equal the same \(z(c)\). Since \(g_i\) differ and \(\rho L+g_i-z(c)\geq0\), some regime \(j\) has
strictly positive lower-end drift. Its drift stays positive in a nearby interior interval. The
first-jump equation and strong concavity then give

\begin{equation}
(Qp)_j(B)=-b_j(B)p_j'(B)\geq m_Vb_j(B).
\label{eq:legacy-N.32}
\end{equation}

Letting \(B\downarrow L\), the left side tends to \((Qp^L)_j=0\), while the right side has a strictly
positive limit: a contradiction. This step differentiates only in the nonzero-drift region and assumes
no second-order lower-boundary regularity.

Let \(A=\{i:p_i^L=\max_jp_j^L\}\). This is a nonempty proper subset. Irreducibility ensures that some
\(k\in A\) and \(j\notin A\) satisfy \(q_{kj}>0\). All other admissible edges have nonpositive
shadow-price differences, so

\begin{equation}
d_L:=(Qp^L)_k<0.
\label{eq:legacy-N.33}
\end{equation}

If \(\bar b_k(L)>0\), \eqref{eq:legacy-N.32} would also hold for \(k\), contradicting
\eqref{eq:legacy-N.33}. Hence \(\bar b_k(L)=0\) and

\begin{equation}
z_k^L=\rho L+g_k<\overline Z.
\label{eq:legacy-N.34}
\end{equation}

Sufficiently near the lower boundary, \((Qp)_k<0\). Zero-drift points must satisfy \((Qp)_k=0\), so
\(b_k\) cannot vanish there. Since \(p_k'<0\), the identity \(b_kp_k'=-(Qp)_k>0\) forces \(b_k<0\).

Now \(b_k,p_k,z_k\) are \(C^1\) on this open neighborhood. Differentiating the interior Euler relation gives

\begin{equation}
b_kb_k'=\rho b_k+\frac{(Qp)_k}{\Gamma''(z_k)}
\longrightarrow\eta_L:=\frac{d_L}{\Gamma''(\rho L+g_k)}>0.
\label{eq:legacy-N.35}
\end{equation}

The denominator is finite and strictly negative since $\rho L+g_k\le\rho L+g_m<\overline Z$. Using
\(b_k(L+)=0\) and integrating \((b_k^2)'\) yields

\begin{equation}
\frac{b_k(L+x)^2}{x}\longrightarrow2\eta_L,
\qquad b_k(L+x)\sim-\sqrt{2\eta_Lx}.
\label{eq:legacy-N.36}
\end{equation}

Thus, while the chain remains in regime \(k\), the deterministic hitting time of \(L\) from sufficiently small \(x>0\) is

\begin{equation}
T_L(x)=\int_L^{L+x}\frac{du}{-b_k(u)}<\infty.
\label{eq:legacy-N.37}
\end{equation}

The probability of no jump before this hit is $e^{-a_kT_L(x)}>0$.
\end{proof}

\subsection{Accessibility and a common state at a fixed time}\label{app:ql-atom}

For the stationary law we need a common state at a predetermined date. A first hit
of $L$ at a random time alone does not identify such a state.

\emph{Access to an interior interval.}
From any initial state, every target $\{j\}\times D$ with $D$ a nonempty open interval in $(L,U)$ can be
reached with positive probability at some deterministic date. To see this, first construct a piecewise
constant regime path allowing arbitrary switches. At a boundary choose an inward regime from Appendix~\ref{app:hit}
and hold it long enough to enter the interior. From an interior point, cover the compact segment to a
point of $D$ by neighborhoods on which a chosen drift has the desired sign and magnitude bounded away
from zero. Such neighborhoods exist by Appendix~\ref{app:ql-sign}. A finite partition subordinate to
this cover yields finitely many holding intervals that traverse the segment. Finish with a short spell
in $j$ ending strictly inside $D$.

To implement this path, let $M=\max_{i,B}|\bar b_i(B)|$. For any two regime paths, the one-sided drift estimate gives
\begin{equation}
 \sup_{s\le t}|B_s-\widetilde B_s|
 \le e^{\rho t}\left(|B_0-\widetilde B_0|+
 2M\int_0^t\mathbf1_{\{I_s\ne\widetilde I_s\}}\,ds\right).
 \label{eq:ql-path-stability}
\end{equation}
Indeed the derivative of the absolute gap is bounded by $\rho$ times the gap plus $2M$ whenever the
regimes differ, and by $\rho$ times the gap otherwise. Replace each switch, including any initial
change, by a finite admissible chain path in a short time window. By \eqref{eq:ql-path-stability}, small
disjoint windows keep the terminal debt in $D$. The ordered jump windows and absence of other jumps have
positive probability by Online Appendix~\ref*{app:ql-impl}. The construction allows a positive final duration in
the target.

\emph{A common state.}
Choose a closed interval $J$ with nonempty interior inside the neighborhood from Corollary~\ref{res:hit-speed}. Holding
$k$ from any debt in $J$ reaches $L$ within a common finite time $s_*$ by \eqref{eq:legacy-N.37}. The
flow then stays there while $k$ persists. For each $i$ choose $t_i>0$ with
\[
 h_i=P_{t_i}((i,U),\{k\}\times\operatorname{int}J)>0.
\]
Set $T=\max_i t_i+s_*$ and $\epsilon=\min\{1/2,\min_i h_i e^{-a_k(T-t_i)}\}$. Require no further jump
from $t_i$ to $T$. On this event the trajectory started at $U$ ends at $L$. By order preservation in
Appendix~\ref{app:order}, the same chain path takes every initial debt in regime $i$ to $L$ by $T$. Hence
\begin{equation}
 P_T(x,\cdot)\ge\epsilon\delta_{(k,L)}(\cdot)
 \quad\text{for every }x\in\mathcal K .
 \label{eq:ql-atom}
\end{equation}
The bound \eqref{eq:ql-atom} supplies the contraction used in Appendix~\ref{app:contract}.

\section{Boundary compensation and the stationary law}\label{app:mix}

\subsection{Compensation at the asset limit}\label{app:comp}
\begin{proposition}[Boundary Compensation and Integrability]\label{res:boundary-price}
Suppose $(Q_U)$ and $B_0<U$. Along the actual closed-domain optimal feedback, set $P_t=p_{I_t}(B_t)$,
taking the finite right trace $p_i^L$ at $B=L$. Then:
\begin{enumerate}[label=\arabic*.]
\item Before the first boundary hit, $P$ is the local martingale of Proposition~\ref*{res:jump-euler}.
\item The process $q_0-P_{t\wedge\tau_L}$ is a nonnegative martingale on each finite horizon.
\item For a lower-boundary tangential regime $\bar b_i(L)=0$, $(Qp^L)_i\le0$. Define
$\kappa_i=-(Qp^L)_i$ on these regimes and $\kappa_i=0$ elsewhere. Then
\begin{equation}
P_t=P_0+\sum_{i\ne j}\int_0^t[p_j(B_s)-p_i(B_s)]d\widetilde N_{ij}(s)
-\int_0^t\mathbf1_{\{B_s=L\}}\kappa_{I_{s-}}ds.
\label{eq:ql-detail-3.2.21}
\end{equation}
\item On each deterministic finite horizon, $P$ has deterministic bounds, and the compensated jump
integral in \eqref{eq:ql-detail-3.2.21} is square-integrable. Thus $P$ is a true supermartingale:
$\mathbb E[P_t\mid\mathcal F_s]\le P_s$ for all finite $0\le s\le t$.
\end{enumerate}
\end{proposition}

By Appendix~\ref{app:ql-upper}, $P$ is finite at every finite date for $B_0<U$. The sign of the
compensator follows from \eqref{eq:legacy-O.6}. We next bound the price on each finite horizon and
identify its drift during boundary spells.
\begin{proof}[Finite-horizon bounds]
Define the common upper drift envelope \(f(B)=\max_i\bar b_i(B),\quad L\le B\le U.\) It is continuous.
Taking a regime $k$ that maximizes the drift at $y>x$ and using the one-sided Lipschitz inequality gives
\begin{equation}
f(y)-f(x)\le\bar b_k(y)-\bar b_k(x)\le\rho(y-x).
\label{eq:legacy-O.7}
\end{equation}
Because $f(L)\ge0$ and $f(U)=0$, the deterministic ODE
\begin{equation}
\dot\beta_t=f(\beta_t),\qquad \beta_0=B_0<U
\label{eq:legacy-O.8}
\end{equation}
has a unique global solution in $[L,U]$ by the same construction as in Appendix~\ref{app:order}.

Under $(Q_U)$, Appendix~\ref{app:ql-upper} gives $\bar b_i(U)<0$ for all $i<m$. Set $d=\min_{i<m}[-\bar b_i(U)]>0$. In
a sufficiently short left neighborhood of $U$, all nonmaximal drifts are at most $-3d/4$, while $\bar
b_m\ge-d/4$. Thus $f=\bar b_m$ on that neighborhood. The holding lemma in Online Appendix~\ref*{app:hold} excludes a finite
hit of $U$ by $\beta$. For each finite $T$, define
\begin{equation}
\delta_T=U-\max_{0\le s\le T}\beta_s>0.
\label{eq:legacy-O.9}
\end{equation}
The actual debt satisfies $\dot B_t=\bar b_{I_t}(B_t)\le f(B_t)$. Apply the positive-part chain rule to
$(B_t-\beta_t)^+$ and \eqref{eq:legacy-O.7}; Gr\"onwall gives $B_t\le\beta_t$. Therefore
\begin{equation}
L\le B_t\le\beta_t\le U-\delta_T,
\qquad0\le t\le T.
\label{eq:legacy-O.10}
\end{equation}
Finite lower traces and interior continuity imply
\begin{equation}
C_T:=\max_i\sup_{B\in[L,U-\delta_T]}|p_i(B)|<\infty.
\label{eq:legacy-O.11}
\end{equation}
Thus $|P_t|\le C_T$, jump amplitudes are at most $2C_T$, and $|(Qp(B_t))_i|\le2a_{\max}C_T$ uniformly
over all expenditure paths on $[0,T]$.
\end{proof}

\begin{proof}[The chain rule during boundary spells]
Fix a finite horizon $T$ and work in the deterministic debt strip \eqref{eq:legacy-O.10}. On every
no-jump holding interval with $B_t>L$, Lemma~\ref*{res:weak-euler} gives
\begin{equation}
\frac d{dt}p_i(B_t)=-(Qp(B_t))_i.
\label{eq:legacy-O.12}
\end{equation}
The right side is uniformly bounded by \eqref{eq:legacy-O.11}, allowing integration up to a
lower-boundary hit and a limit using the finite right trace. A fixed-mode path with $\bar b_i(L)=0$
remains at $L$ after a hit by uniqueness, so $p_i(B_t)$ is constant on that sojourn. If $\bar b_i(L)>0$,
the flow moves immediately inward from $L$ and the set of times spent at $L$ has zero Lebesgue measure.
Accordingly, along any holding interval the continuous evolution is given by the integral of
$-\mathbf1_{\{B_s>L\}}(Qp(B_s))_i$.

At an $i\to j$ jump, the shadow-price jump is $p_j(B_s)-p_i(B_s)$. Summing holding intervals and jumps yields
\begin{equation}
\begin{aligned}
P_t-P_0={}&-\int_0^t\mathbf1_{\{B_s>L\}}(Qp(B_s))_{I_{s-}}ds\\
&+\sum_{i\ne j}\int_0^t[p_j(B_s)-p_i(B_s)]dN_{ij}(s).
\end{aligned}
\end{equation}
Replacing $dN_{ij}$ by compensated counts, the compensating drift equals $\int_0^t(Qp(B_s))_{I_{s-}}ds$.
This cancels the interior integral and gives
\begin{equation}
P_t=P_0+M_t+\int_0^t\mathbf1_{\{B_s=L\}}(Qp^L)_{I_{s-}}ds,
\label{eq:legacy-O.13}
\end{equation}
with
\begin{equation}
M_t=\sum_{i\ne j}\int_0^t[p_j(B_s)-p_i(B_s)]d\widetilde N_{ij}(s).
\label{eq:legacy-O.14}
\end{equation}
The integrands are predictable: debt is continuous and adapted, the $p_i$ have continuous finite traces
on the relevant strip, and the transition intensity is indexed by $I_{s-}$.

Define
\begin{equation}
\kappa_i=\begin{cases}
-(Qp^L)_i,&\bar b_i(L)=0,\\
0,&\bar b_i(L)>0,
\end{cases}
\qquad
A_t=\int_0^t\mathbf1_{\{B_s=L\}}\kappa_{I_{s-}}ds.
\label{eq:legacy-O.15}
\end{equation}
Equation~\eqref{eq:legacy-O.6} gives $\kappa_i\ge0$ in tangential regimes; strictly inward regimes have
zero lower-boundary occupation time. Thus \eqref{eq:legacy-O.13} reads $P_t=P_0+M_t-A_t$, with $A$
continuous, predictable, nondecreasing and $0\le A_t\le t\max_i\kappa_i$. This proves
\eqref{eq:ql-detail-3.2.21}.
\end{proof}

\begin{proof}[Integrability]
For a fixed deterministic $T$, the preceding finite-horizon bound gives
\begin{equation}
\begin{aligned}
\mathbb E\sum_{i\ne j}\int_0^T
|p_j(B_s)-p_i(B_s)|^2\mathbf1_{\{I_{s-}=i\}}q_{ij}ds
&\le4C_T^2\mathbb E\int_0^T a_{I_{s-}}ds\\
&\le4C_T^2a_{\max}T<\infty.
\end{aligned}
\label{eq:legacy-O.16}
\end{equation}
Therefore $M$ is a square-integrable true martingale on $[0,T]$. The compensator $A_T$ is bounded and
$P$ is integrable. For $0\le s\le t\le T$,
\begin{equation}
\mathbb E[P_t\mid\mathcal F_s]
=P_s-\mathbb E[A_t-A_s\mid\mathcal F_s]\le P_s.
\label{eq:legacy-O.17}
\end{equation}
Since $T$ is arbitrary, $P$ is a true supermartingale at every finite time.

The continuous compensator vanishes up to and including $\tau_L$. The finite-horizon bounds therefore
make $P_{t\wedge\tau_L}$ a true martingale on every finite horizon. The upper gradient bound implies
$q_0-P_{t\wedge\tau_L}\ge0$. These conclusions include $B_0=L$ and require $B_0<U$. The bounds depend on
the horizon and give no assertion of uniform integrability at infinity.
\end{proof}

\subsection{Contraction at a fixed date}\label{app:contract}

Use $\|\mu-\eta\|_{\rm TV}=\sup_{|f|\le1}|\mu f-\eta f|$. The bound in \eqref{eq:ql-atom} gives a
probability kernel $R$ such that
\[
 P_T(x,\cdot)=\epsilon\delta_{(k,L)}+(1-\epsilon)R(x,\cdot).
\]
Consequently $\|\mu P_T-\eta P_T\|_{\rm TV}\le(1-\epsilon)\|\mu-\eta\|_{\rm TV}$ for all probabilities
$\mu,\eta$. Completeness in total variation gives a unique fixed point $\pi$. The semigroup property
makes $\pi P_s$ a fixed point of $P_T$ for every $s\ge0$, so $\pi$ is invariant in continuous time. For
$n=\lfloor t/T\rfloor$,
\begin{equation}
 \sup_x\|P_t(x,\cdot)-\pi\|_{\rm TV}
 \le 2(1-\epsilon)^n\le \frac{2}{1-\epsilon}e^{-\alpha t},
 \qquad \alpha=-\frac{\log(1-\epsilon)}{T}.
 \label{eq:ql-tv}
\end{equation}
The probability $\pi$ assigns at least $\epsilon$ to $(k,L)$. Every nonempty open interior set has
positive expected discounted occupation from each state by Appendix~\ref{app:ql-atom}. Integrating
against $\pi$ gives full interior support.

\subsection{Positive Harris recurrence and time averages}\label{app:harris}

For a Borel set $A$ with $\pi(A)>0$, choose $t_0$ so large that $P_t(x,A)\ge\pi(A)/2$ for every $x$ and
$t\ge t_0$. In a block of length $t_0+1$, the occupation of $A$ in the last unit of time is bounded by
one and has conditional expectation at least $\pi(A)/2$ given the initial state. It therefore exceeds
$\pi(A)/4$ with probability at least $\pi(A)/4$. The Markov property applied to successive blocks bounds
the probability of $n$ consecutive failures by $(1-\pi(A)/4)^n$. Thus the total occupation is infinite
almost surely from every initial state. This proves Harris recurrence with respect to $\pi$, and the
invariant probability gives positive recurrence.

For any bounded Borel $f$, let $g=f-\pi f$. Conditioning at $s\le t$ and using \eqref{eq:ql-tv} gives
$|\mathbb E_x[g(X_s)g(X_t)]|\le C\|g\|_\infty^2 e^{-\alpha(t-s)}$, where $X_t=(I_t,B_t)$. Integration
over the square $[0,t]^2$ bounds the second moment of $\int_0^t g(X_u)\,du$ by a constant times $t$.
Chebyshev's inequality and Borel--Cantelli at $t=n^2$, followed by boundedness on the intervening
intervals, give
\[
 \frac1t\int_0^t f(X_s)\,ds\longrightarrow\pi f
 \quad\mathbb P_x\text{-a.s. for every }x.
\]

\subsection{Mass at the debt limits}\label{app:mass}

Under $(Q_U)$, Appendix~\ref{app:ql-upper} gives strictly inward drift at
$U$ in every regime except $m$. A path from below cannot hit $U$.
Starting at $(m,U)$, debt stays at $U$ precisely until the first switch.
Thus, for $t>0$, stationarity implies
$\pi(B=U)=e^{-a_m t}\pi(\{(m,U)\})\le e^{-a_m t}\pi(B=U)$, whence
\begin{equation}
\pi(B=U)=0\qquad\text{under }(Q_U).
\label{eq:legacy-T.9}
\end{equation}

Stationarity and \eqref{eq:ql-atom} give $\pi(\{(k,L)\})\ge\epsilon>0$.

\subsection{Stationary budget moments and debt smoothing}\label{app:ql-moments}

Write $S=\bar z_I(B)-g_I$ for the primary surplus. The budget gives $\dot B=\rho B-S$. Integrating
forward and using bounded debt gives
\[
 \rho B_t=\int_0^\infty \rho e^{-\rho u}S_{t+u}\,du .
\]
Under $\pi$, taking the test functions $B$ and $B^2/2$ in \eqref{eq:main-weak} yields
\[
 \mathbb E_\pi S=\rho\mathbb E_\pi B,\qquad
 \operatorname{Cov}_\pi(B,S)=\rho\operatorname{Var}_\pi(B).
\]
Hence
\[
 \operatorname{Var}_\pi(S)-\operatorname{Var}_\pi(\rho B)
 =\mathbb E_\pi[(S-\rho B)^2]=\mathbb E_\pi[\bar b_I(B)^2]>0.
\]
Strictness follows from the interior drift signs and full interior support. When $\mathbb E_\pi B\ne0$,
the same comparison holds for standard deviations divided by absolute means. Appendix~\ref{app:harris} identifies
these moments with time averages from every initial state.

\section{Fiscal valuation and endogenous debt limits}\label{app:general-record}
\subsection{Rate bounds and effective debt}\label{sec:model}
Use the tax and surplus functions in \eqref{eq:tax-marginal-utility}--\eqref{main:promise-primitives}
and the compensated Euler equation \eqref{eq:unres-euler}. The unrestricted problem imposes no common
rate bound. For the bounded-rate SR problem we take
\begin{equation}
 r_t\in R=[\underline r,\overline r],\qquad \underline r<0<\rho<\overline r .
 \label{eq:ratebounds}
\end{equation}
As in the incomplete-market economy of \citet{source3}, the government issues only risk-free
debt. The household still faces the pathwise no-Ponzi condition \eqref{eq:unres-npz}.

Between transitions the growth rate of the promise is $\kappa=\rho-r-J_i(\theta)$ by
\eqref{eq:sr-spell-flow}. Positivity of the reset ratios implies $\kappa\le\rho-\underline r+q_i$. Rate
bounds alone give no uniform lower bound on $\kappa$ through this equation. Under CP and SR,
Lemma~\ref{lem:automatic-jr} bounds every active ratio by $R_K=\overline\lambda/\underline\lambda$, so
$\kappa\ge\rho-\overline r-q_i(R_K-1)$.

Since $B$ is continuous, the product rule for $X=\lambda B$ gives \eqref{eq:x-dynamics}. In particular,
\begin{equation}
 \dot X=(\rho-J_i(\theta))X-H_i(\lambda)
 \quad\text{between jumps},\qquad
 X_T=\theta_{ij,T}X_{T-}\quad(i\to j).
 \label{eq:forward}
\end{equation}
The rate cancels from the drift of $X$ and continues to affect $B$ and $\lambda$ separately. These
identities require no common bound on either state.

\subsection{Endogenous debt bounds}
\label{sec:debt-bounds}
Appendix~\ref{app:general-supplement} proves the results in this subsection.

\paragraph{Household variations and the fiscal inequality}

For the upper-bound result, assume only a finite lower bound on the interest rate, $r_t\ge\underline r$,
possibly negative. The proof uses household global optimality, the pathwise no-Ponzi condition, finite
welfare and the Euler equation. The lower-bound and present-value results below state their own rate
assumptions.

\begin{lemma}[Natural surplus ceiling and one-sided promise speed]
For CRRA, $S_i(c)=c-\gamma_\ell(c+g_i)^{1+\chi}c^\sigma$ has a finite common upper bound $\overline
S=\max_i\sup_{c>0}S_i(c)$. Put $\overline q=\max_i\sum_{j\ne i}q_{ij}$ and $k_r=\rho-\min\{\underline
r,0\}+\overline q$. On any no-transition interval starting at $t$,
\begin{equation}
 \kappa\le k_r,\qquad \lambda_{t+s}\le\lambda_te^{k_rs},\qquad c_{t+s}\ge c_te^{-k_rs/\sigma}.
 \label{eq:cons-lower}
\end{equation}
\end{lemma}

The surplus ceiling alone is insufficient for an ordinary present-value bound because the short rate may
be nonpositive. Instead of assuming a weighted fiscal present-value identity, we derive the one-sided
inequality needed for positive debt directly from the original household comparison problem.

\Needspace{3.2\baselineskip}
\begin{lemma}[Finite welfare implies weighted-surplus integrability]
\label{lem:finite-welfare}
In the CRRA model, let $m=1+\chi>1$. If a resource-feasible plan has finite expected discounted welfare, then
\begin{equation}
 \E\int_0^\infty e^{-\rho s}\big(c_s^{1-\sigma}+l_s^m\big)\dd s<\infty,
 \qquad
 \E\int_0^\infty e^{-\rho s}|H_{I_s}(\lambda_s)|\dd s<\infty.
 \label{eq:H-integrable}
\end{equation}
For $\sigma=1$, interpret $c_s^{1-\sigma}=1$.
\end{lemma}

\begin{lemma}[One-sided fiscal present-value inequality from household optimality]
\label{lem:PVI}
Suppose a complete CRRA equilibrium plan has finite expected discounted welfare and the household is
globally optimal in the original comparison class with pathwise risk-free-discounted NPZ. Assume the
original budget equations are well defined (in particular $r$ is locally integrable), and the strictly
positive promise has c\`adl\`ag paths as in \eqref{eq:unres-euler}. Then at every deterministic time
$t$, almost surely on $\{B_t>0\}$,
\begin{equation}
 {\lambda_t B_t\le \E_t\int_0^\infty e^{-\rho s}H_{I_{t+s}}(\lambda_{t+s})\dd s.}
 \label{eq:PVI}
\end{equation}
No uniform interest-rate bound, additional weighted TVC, or true-martingale assumption is required for
this lemma. It makes no assertion for $B_t\le0$.
\end{lemma}

\paragraph{From household comparisons to fiscal valuation.}
The upper debt estimate below uses only the positive-debt comparison. The reverse comparison in
Lemma~\ref{lem:PVI-lower} will allow us to control the absolute value of discounted effective debt.
Appendix~\ref{app:x-proof} combines both comparisons with Lemma~\ref{lem:finite-welfare} and the Euler
equation to prove \eqref{eq:PV} at every debt level.

\paragraph{Endogenous upper debt bound}

\begin{theorem}[Endogenous upper bound without an additional TVC or debt corridor]
\label{thm:upper}
Consider any complete implementable CRRA plan with finite expected discounted welfare, retaining
household global optimality in the original NPZ comparison class, the Euler equation and government
commitment. Assume only a finite lower bound on the interest rate, $r_t\ge\underline r$ (the sufficient
conditions below allow $\underline r<0$). If $0<\sigma\le1$, or if $\sigma>1$ and $\underline
r>-\rho/(\sigma-1)$, there exists a positive finite deterministic constant $B_{\max}^{\rm endo}$
depending only on primitives and the finite lower bound on the interest rate, such that
\begin{equation}
 {\Pp\left(\sup_{t\ge0}B_t\le B_{\max}^{\rm endo}\right)=1.}
 \label{eq:global-upper}
\end{equation}
No upper rate bound, additional weighted TVC, true pricing-martingale assumption, exogenous debt bound
or promise bound is needed. The result applies in particular to any existing finite-welfare Ramsey
optimum in this class.
\end{theorem}

The rate ceiling and a promise floor are unnecessary for this estimate. These sufficient conditions need
not be sharp. A nonempty finite-welfare implementable class yields finite Ramsey value, not attainment.

\paragraph{Conditional lower debt bound}

In this subsection only, we investigate an additional sufficient condition on the promise process. No
debt corridor is imposed. The promise bound is assumed along a complete implementable plan, rather than
deduced from the Ramsey first-order conditions or imposed on the unrestricted date-zero problem. We
first establish a reverse version of Lemma~\ref{lem:PVI}, using the same household comparison class and
without any additional TVC.

\begin{lemma}[Reverse fiscal present-value inequality for negative debt]
\label{lem:PVI-lower}
Under the hypotheses of Lemma~\ref{lem:PVI}, at every deterministic time $t$, almost surely on $\{B_t<0\}$,
\begin{equation}
 {\lambda_t B_t\ge \E_t\int_0^\infty e^{-\rho s}H_{I_{t+s}}(\lambda_{t+s})\dd s.}
 \label{eq:PVI-lower}
\end{equation}
No uniform promise or rate bound, additional weighted TVC, or true pricing-martingale assumption is
needed for this inequality.
\end{lemma}

\begin{theorem}[Endogenous debt floor given a positive promise floor]
\label{thm:lower}
Consider a complete finite-welfare implementable CRRA plan satisfying the original household global
optimality and NPZ requirements and the budget and promise regularity of Lemma~\ref{lem:PVI}. Suppose
there is a deterministic constant $\underline\lambda>0$ such that
$\Pp(\lambda_t\ge\underline\lambda\text{ for all }t\ge0)=1$. Let $g_{\max}=\max_i g_i$. Then
\begin{equation}
 {B_{\min}^{\rm endo}:=-\frac{\gamma_\ell(\underline\lambda^{-1/\sigma}+g_{\max})^{1+\chi}}{\rho\underline\lambda}>-\infty,
 \qquad \Pp\left(\inf_{t\ge0}B_t\ge B_{\min}^{\rm endo}\right)=1.}
 \label{eq:global-lower}
\end{equation}
In particular, this conclusion holds under \eqref{eq:ratebounds} and a strictly positive two-sided
promise bound. In fact, a promise ceiling and uniform rate bounds are unnecessary for this lower
estimate. No debt corridor, extra weighted TVC, or true pricing martingale is assumed.
\end{theorem}

\paragraph{Debt bounds under compact promises}

\begin{proposition}[Fiscal valuation and debt bounds under compact promises]
\label{prop:compact-promise-PV}
Suppose the original complete implementable CRRA plan satisfies \eqref{eq:ratebounds} and, for
deterministic constants $0<\underline\lambda\le\overline\lambda<\infty$,
\begin{equation}
 \Pp(\underline\lambda\le\lambda_t\le\overline\lambda\text{ for all }t\ge0)=1.
 \label{eq:compact-promise}
\end{equation}
Then the full weighted fiscal present-value identity \eqref{eq:PV} holds at every deterministic time,
including when $B_t=0$, without assuming a weighted TVC or a true pricing martingale. With
\(M_+:=\max_{i\in\mathcal I,\,\lambda\in[\underline\lambda,\overline\lambda]}\max\{H_i(\lambda),0\},\)
we have
\begin{equation}
 {\Pp\left(B_{\min}^{\rm endo}\le B_t\le\frac{M_+}{\rho\underline\lambda}\text{ for all }t\ge0\right)=1.}
 \label{eq:compact-debt-from-promise}
\end{equation}
The finite-lower-bound restriction on the interest rate for $\sigma>1$ in Theorem~\ref{thm:upper} is not
needed in this conditional compact-promise result.
\end{proposition}

The estimate in Theorem~\ref{thm:lower} uses a deterministic positive floor on marginal utility.
Pointwise positivity alone does not yield this estimate. The floor is not established for the
unrestricted date-zero problem, and deriving it from an imposed debt corridor cannot establish an
independent asset bound.

\subsection{Proofs of the Fiscal Bounds}
\label{app:general-supplement}

\begin{proof}[Surplus and promise bounds]
The surplus is continuous, tends to zero as $c\downarrow0$, and tends to minus infinity as $c\to\infty$.
Positivity of $\theta_{ij}$ gives $J_i\ge-\overline q$, hence the bound on $\kappa$. Integrate the
no-transition promise equation and apply the inverse marginal utility.
\end{proof}

\begin{proof}[Integrability of the weighted surplus]
Additive utility constants can be ignored. For $0<\sigma<1$, the consumption term grows as
$c^{1-\sigma}$, while $h(l)=\gamma_\ell l^m/m$ and $l=c+g_i\ge c$. Thus for some finite $C_1$, uniformly
in $i$, \(u(c)-h(c+g_i)\le C_1-\frac{\gamma_\ell}{2m}(c+g_i)^m.\) The same inequality holds for
$\sigma=1$ because $\log c$ grows more slowly than $c^m$. Finite welfare implies discounted
integrability of $l^m$; in the first case $c^{1-\sigma}\le 1+l^m$, and in the logarithmic case the
corresponding term is constant. For $\sigma>1$, utility up to a constant is
$-c^{1-\sigma}/(\sigma-1)-\gamma_\ell l^m/m$, so finiteness directly implies integrability of both
nonnegative cost terms. Since $H_i=c^{1-\sigma}-\gamma_\ell l^m$, the second assertion follows. In
particular, the corresponding conditional tail integrals are finite almost surely at every fixed
deterministic time.
\end{proof}

\begin{proof}[Joint proof of Lemmas~\ref{lem:PVI} and~\ref{lem:PVI-lower}]
Fix a deterministic $t$, a sign $s\in\{-1,1\}$ and an integer $n\ge1$.
Work on $E_n^s=\{0<s B_t\le n\}\in\mathcal F_t$. Keep the original
plan before $t$ and off this event. For $v\ge t$ put
$D_{t,v}=\exp(-\int_t^v r_w\dd w)$. At the given prices, define
\begin{equation}
 a_{t,v}^{\Delta}=\frac{|B_t|}{\Delta}\min\{1,D_{t,v}^{-1}\}
 \ind_{\{t\le v<t+\Delta\}},\qquad \Delta>0 .
 \label{eq:extra-consumption}
\end{equation}
For $0<\varepsilon\le1/2$ set $k=1-s\varepsilon$ and choose
\begin{equation}
 \widehat c_v=k c_v+\varepsilon a_{t,v}^{\Delta},\qquad
 \widehat l_v=k l_v,\qquad \widehat b_t=B_t .
 \label{eq:household-variation}
\end{equation}
The household scales down its future allocation when it holds assets
and scales up when it owes debt. Either choice releases resources for
extra consumption. Indeed, the individual budget gives
\begin{equation}
 D_{t,v}\widehat b_v=kD_{t,v}B_v+
 \varepsilon\left[|B_t|-\int_t^v D_{t,w}a_{t,w}^{\Delta}\dd w\right].
 \label{eq:variation-budget}
\end{equation}
The bracket is nonnegative because the discounted extra consumption
rate is at most $|B_t|/\Delta$ for a period of length $\Delta$.
Thus the original pathwise no-Ponzi condition is preserved.
The household faces no finite-date borrowing limit or labor ceiling.

Write $m=1+\chi$. Since $1/2\le k\le3/2$ and $a_{t,v}^{\Delta}\le n/\Delta$,
the comparison has finite welfare by Lemma~\ref{lem:finite-welfare}.
For log utility the negative part increases by at most $\log 2$ and
the positive part is bounded by a constant times $1+c_v^m$.
For power utility the corresponding bounds follow by scaling
$c_v^{1-\sigma}$ and adding a constant. Labor costs rise by at most
the factor $(3/2)^m$. The household can restrict this comparison to
any event in $\mathcal F_t$ contained in $E_n^s$. Optimality therefore gives
\begin{equation}
 \E_t\int_t^\infty e^{-\rho(v-t)} Q_v^\varepsilon\dd v\le0,
 \qquad Q_v^\varepsilon=
 \frac{u(\widehat c_v)-h(\widehat l_v)-u(c_v)+h(l_v)}{\varepsilon}.
 \label{eq:variation-opt}
\end{equation}
The equilibrium labor condition gives $H_v=c_vu'(c_v)-l_vh'(l_v)$.
Hence $Q_v^\varepsilon\to -sH_v+\lambda_v a_{t,v}^{\Delta}$
pointwise. For $s=1$ the labor reduction helps, and integrating
$u'$ from $(1-\varepsilon)c_v$ to $c_v$ gives the lower bound
$-2^\sigma c_v^{1-\sigma}$. For $s=-1$ consumption rises, so the lower
bound is $-\gamma_\ell(3/2)^{m-1}l_v^m$. Both bounds are integrable with
discounting. Conditional Fatou applied to \eqref{eq:variation-opt} yields
\begin{equation}
 \E_t\int_t^{t+\Delta}e^{-\rho(v-t)}\lambda_v a_{t,v}^{\Delta}\dd v
 \le s\,\E_t\int_t^\infty e^{-\rho(v-t)}H_v\dd v .
 \label{eq:variation-finite}
\end{equation}
By local rate integrability and right continuity of $\lambda$, the
nonnegative integral on the left converges pathwise to $|B_t|\lambda_t$
before taking conditional expectations. Another application of conditional
Fatou along $\Delta\downarrow0$ and a countable union over $n$ give
\eqref{eq:PVI} for $s=1$ and \eqref{eq:PVI-lower} for $s=-1$.
\end{proof}

\begin{proof}[Proof of Theorem~\ref{thm:upper}]
Fix a deterministic time $t$. It suffices to bound $B_t$ on $\{B_t>0\}$, where Lemma~\ref{lem:PVI}
applies; nonpositive debt is already below any positive ceiling. Write $m=1+\chi$ and $d=\rho+\overline
q+mk_r/\sigma>0$. Given the current regime, the event of no expenditure transition in the next $s$ units
of time has probability at least $e^{-\overline q s}$. On this event \eqref{eq:cons-lower} holds. By
nonnegativity and Tonelli's theorem,
\begin{equation}
 \E_t\int_0^\infty e^{-\rho s}c_{t+s}^{m}\dd s
 \ge c_t^{m}\int_0^\infty e^{-(\rho+\overline q+mk_r/\sigma)s}\dd s
 =\frac{c_t^m}{d}.
 \label{eq:cost-lower}
\end{equation}
The weighted surplus is $H_i=c^{1-\sigma}-\gamma_\ell(c+g_i)^m$.

\textit{Case 1: $0<\sigma\le1$.} Choose $M>0$ such that $c^{1-\sigma}-(\gamma_\ell/2)c^m\le M$ for all
$c>0$; for $\sigma=1$ one can take $M=1$. Since $g_i>0$, $H_i\le M-(\gamma_\ell/2)c^m$. Combining
\eqref{eq:PVI} and \eqref{eq:cost-lower},
\begin{equation}
 B_t\le \frac M\rho c_t^\sigma-\frac{\gamma_\ell}{2d}c_t^{\sigma+m}.
 \label{eq:uppercase1}
\end{equation}
The right side is bounded above globally. For example, with $A=M/\rho$ and $C_0=\gamma_\ell/(2d)$ its
maximum is attained at $c^m=\sigma A/[(\sigma+m)C_0]$ and equals $\frac{m}{\sigma+m}A[\sigma
A/((\sigma+m)C_0)]^{\sigma/m}$.

\textit{Case 2: $\sigma>1$.} Let $a=(\sigma-1)/\sigma\in(0,1)$. The Euler pricing density
$\exp(\int_t^{t+s}(r_v-\rho)\dd v)\lambda_{t+s}/\lambda_t$ is a positive local martingale as a function
of $s$ and hence a supermartingale. Thus $\E_t\lambda_{t+s}\le\lambda_t e^{(\rho-\underline r)s}$.
Conditional Jensen implies
\begin{equation}
 \E_t[c_{t+s}^{1-\sigma}]=\E_t[\lambda_{t+s}^a]\le\lambda_t^a e^{a(\rho-\underline r)s}.
\end{equation}
The integral of the right side after discounting is finite if $\delta=\rho-a(\rho-\underline r)>0$,
equivalently $\underline r>-\rho/(\sigma-1)$. In that case \eqref{eq:PVI} and \eqref{eq:cost-lower}
imply
\begin{equation}
 \lambda_tB_t\le\frac{\lambda_t^a}{\delta}-\frac{\gamma_\ell}{d}c_t^m,
 \qquad {B_t\le\frac{c_t}{\delta}-\frac{\gamma_\ell}{d}c_t^{\sigma+m}.}
 \label{eq:uppercase2}
\end{equation}
The right side has a finite maximum, namely $\frac{n-1}{n\delta}[d/(n\gamma_\ell\delta)]^{1/(n-1)}$ with
$n=\sigma+m$. All constants are independent of the current debt, promise, initial condition, and any
subsequently imposed debt corridor. Take the corresponding positive maximum as $B_{\max}^{\rm endo}$.
The bound holds also for $B_t\le0$, so it holds almost surely at every deterministic time. Intersecting
the full-probability sets for nonnegative rational times and using local absolute continuity of $B$
proves \eqref{eq:global-upper}.
\end{proof}

\begin{proof}[Proof of Theorem~\ref{thm:lower}]
The uniform positive promise floor implies $c_t=\lambda_t^{-1/\sigma}\le\overline
c:=\underline\lambda^{-1/\sigma}$ and $l_t\le\overline c+g_{\max}$. Thus, with
$M_-:=\gamma_\ell(\overline c+g_{\max})^{1+\chi}$,
\(H_{I_t}(\lambda_t)=c_t^{1-\sigma}-\gamma_\ell(c_t+g_{I_t})^{1+\chi}\ge-M_-.\) For every deterministic
$t$, on $\{B_t<0\}$ Lemma~\ref{lem:PVI-lower} yields \(\lambda_t B_t\ge\E_t\int_0^\infty e^{-\rho
s}H_{I_{t+s}}(\lambda_{t+s})\dd s\ge-\frac{M_-}{\rho}.\) Divide by $\lambda_t\ge\underline\lambda$ to
obtain $B_t\ge-M_-/(\rho\underline\lambda)$. Nonnegative debt already satisfies the estimate. Intersect
the full-probability sets for all nonnegative rational times and use local absolute continuity of $B$ to
conclude \eqref{eq:global-lower}.
\end{proof}

\begin{proof}[Proof of Proposition~\ref{prop:compact-promise-PV}]
On the interval in \eqref{eq:compact-promise}, consumption stays in a compact subset of $(0,\infty)$ and
labor is bounded. Welfare is therefore finite. The equilibrium conditions give the Euler equation with
bounded jump ratios, so Theorem~\ref{thm:effective-debt} gives \eqref{eq:PV} even at $B_t=0$. Since
$H_i\le M_+$, the identity implies $\lambda_t B_t\le M_+/\rho$. Dividing by
$\lambda_t\ge\underline\lambda>0$ gives the upper bound, and Theorem~\ref{thm:lower} gives the lower
bound. Intersecting the probability-one events at rational dates and using debt continuity proves
\eqref{eq:compact-debt-from-promise} simultaneously at all dates.
\end{proof}

\subsection{Proof of Theorem~\ref{thm:effective-debt}}\label{app:x-proof}

\begin{proof}
Write $\widetilde X_t=e^{-\rho t}X_t$, let $\mathcal T_f$ be the almost surely finite stopping times and
put $M_t^X=\widetilde X_t+\int_0^t e^{-\rho s}H_s\,ds$.
\emph{Dynamics and local martingale.}
Since $B$ is continuous and locally of finite variation, $[B,\lambda]=0$. The product rule gives
\[
 dX_t=\lambda_{t-}(r_tB_t-S_i(\lambda_{t-}))\,dt+B_t\,d\lambda_t .
\]
Substituting \eqref{eq:unres-euler} proves \eqref{eq:x-dynamics}. Discounting removes the term $\rho X_{t-}$, leaving
\[
 dM_t^X=e^{-\rho t}X_{t-}
       \sum_{j\ne i}(\theta_{ij,t}-1)\,d\widetilde N_{ij}(t).
\]
The predictable, locally bounded process $e^{-\rho t}B_t$ multiplies the local martingale part of
$\lambda$. Hence $M^X$ is a local martingale.

\emph{A common bound for both signs of debt.}
By Lemma~\ref{lem:finite-welfare},
\[
 A_t^H:=\int_0^t e^{-\rho s}|H_s|\,ds,\qquad Z:=A_\infty^H\in L^1 .
\]
Take the c\`adl\`ag version of the closed martingale $K_t=\E_t Z$ on the usual filtration. At a fixed
deterministic date $t$, Lemma~\ref{lem:PVI} bounds $X_t$ from above when $B_t>0$.
Lemma~\ref{lem:PVI-lower} bounds $-X_t$ from above by the conditional present value of $-H$ when
$B_t<0$. On $\{B_t=0\}$, $X_t=0$. Thus in all three cases
\begin{equation}
 |\widetilde X_t|\leq\E_t\!\left[\int_t^\infty e^{-\rho s}|H_s|\,ds\right]
         =K_t-A_t^H .
 \label{eq:x-tail-domination}
\end{equation}
Intersect the full-probability events for all nonnegative rational dates. Right continuity of
$\widetilde X$, $K$ and $A^H$ gives the inequality simultaneously at every date, hence at every
$\tau\in\mathcal T_f$.

\emph{Class D and transversality.}
Optional sampling for the closed martingale $K$ gives $K_\tau=\E[Z\mid\mathcal F_\tau]$. Conditional
expectations of the single integrable variable $Z$ form a uniformly integrable family. Since
$|\widetilde X_\tau|\leq K_\tau$, the family $\{\widetilde X_\tau:\tau\in\mathcal T_f\}$ is uniformly
integrable. Thus $\widetilde X$ is of class D. The variable $Z$ is $\mathcal F_\infty$-measurable, so
$K_t\to Z$ almost surely and in $L^1$. Also, $A_t^H\uparrow Z$ almost surely and $\E[Z-A_t^H]\to0$ by
monotone convergence. Equation~\eqref{eq:x-tail-domination} proves \eqref{eq:x-transversality}. In fact,
\[
 \sup_{\tau\in\mathcal T_f,\,\tau\ge T}\E|\widetilde X_\tau|
 \leq \E[Z-A_T^H]\longrightarrow0
 \qquad (T\to\infty).
\]

\emph{The closed martingale and fiscal valuation.}
For every $\tau\in\mathcal T_f$, \eqref{eq:x-tail-domination} gives
\[
 |M_\tau^X|\leq |\widetilde X_\tau|+A_\tau^H\leq K_\tau .
\]
Thus $M^X$ is a local martingale of class D. In the martingale identity for a localizing sequence,
uniform integrability permits passage to the limit in $L^1$ at each pair of fixed dates. Hence $M^X$ is
a uniformly integrable martingale. By \eqref{eq:x-transversality} and the integrable bound $Z$ on the
absolute cumulative surplus,
\[
 M_t^X\longrightarrow M_\infty^X:=\int_0^\infty e^{-\rho s}H_s\,ds
 \quad\text{almost surely and in }L^1 .
\]
Conditioning this limit gives
\[
 M_t^X=\E_t\int_0^\infty e^{-\rho s}H_s\,ds .
\]
 Subtract the accumulated surplus and multiply by $e^{\rho t}$ to obtain \eqref{eq:PV}. In particular,
 the conditional value of future surpluses vanishes whenever current debt is zero.

For $\tau,\nu\in\mathcal T_f$ with $\tau\leq\nu$, optional sampling yields the discounted continuation identity
\begin{equation}
 \widetilde X_\tau=\E\!\left[
 \int_\tau^\nu e^{-\rho s}H_s\,ds+\widetilde X_\nu
 \,\middle|\,\mathcal F_\tau\right].
 \label{eq:x-stopping}
\end{equation}
The formula also holds for $\nu=\infty$ with $\widetilde X_\infty=0$, by the closed representation. All
terms in this discounted formula are integrable even when the stopping times are unbounded.
For fixed $t<T$, the finite-horizon identity follows by dividing \eqref{eq:x-stopping} by $e^{-\rho
t}\lambda_t$ with $\tau=t$ and $\nu=T$. Moreover,
\[
 \E_t[m_{t,T}|B_T|]\le \lambda_t^{-1}\E_t\int_T^\infty e^{-\rho(s-t)}|H_s|\,ds\longrightarrow0
 \quad\text{a.s.}
\]
This proves \eqref{eq:discounted-debt-valuation}.
\end{proof}

\section{Synchronized resets and dynamic programming at regime entries}
\label{app:sr-attainment}

\subsection{Conditions for strict attainment}\label{app:sr-conditions}
We assume that the spending chain is irreducible and has at least two regimes. We now specify the policy
class for Theorem~\ref{thm:sr-attainment}. The unrestricted problem \eqref{eq:time0-primal-problem}
remains the natural-filtration benchmark; the additional rate interval \eqref{eq:ratebounds}, CP, SR and
the filtration convention below are imposed ex ante, not deduced from its optimality conditions. Write
$\mathbb H=(\mathcal H_t)_{t\ge0}$ for a usual filtration on a probability space carrying $I$ with
$I_0=i_0$. The weak-filtration condition (WF) is that, for every function $f$ on the finite regime
space, \(M_t^f:=f(I_t)-f(I_0)-\int_0^t Qf(I_{s-})\,ds\) is an $\mathbb H$-martingale. Controls are
$\mathbb H$-predictable and the reset plan selected at $T_k$ is $\mathcal H_{T_k}$-measurable. Thus
$\mathbb H$ may contain auxiliary randomness, but the expenditure chain retains its prescribed
conditional generator relative to the full policy history; in particular, the enlargement does not
reveal future regime innovations. For a date-zero plan at a given initial state, $\lambda_0$ and the
initial reset plan are deterministic. At an observation date of a stationary process the initial state
and inherited menu may be random. The current menu then remains locked until the next transition. The
natural-filtration formulation (NF) is the special case in which the canonical completed filtration is
$\mathbb H=\mathbb F^I$. The quasi-linear derandomization result is not invoked for CRRA preferences, so
WF and NF must be kept distinct.

\paragraph{Compact promises (CP).}
Fix before optimization a deterministic compact interval
$K=[\underline\lambda,\overline\lambda]\subset(0,\infty)$, and impose
\begin{equation}
 \Pp(\lambda_t\in K\text{ for every }t\ge0)=1.\tag{CP}\label{eq:sr-cp}
\end{equation}
The restriction applies only to equilibrium promises. Household deviations retain their original budget
and solvency requirements. Denote $R_K=\overline\lambda/\underline\lambda$, $q_{\max}=\max_i\sum_{j\ne
i}q_{ij}$, $p=1+\chi$, and $\zeta=p/(p-1)$.

\paragraph{Synchronized reset (SR).}
Let $T_0=0$ and $T_{k+1}=\inf\{t>T_k:I_t\ne I_{T_k}\}$, with $i_k=I_{T_k}$ on $\{T_k<\infty\}$. At each
finite $T_k$ the government selects a positive, $\mathcal H_{T_k}$-measurable vector
$\boldsymbol\Theta_k=(\Theta_{i_kj,k})_{j:q_{i_kj}>0}$, and uses
\begin{equation}
 \theta_{i_kj,t}=\Theta_{i_kj,k},\qquad T_k<t\le T_{k+1},\quad q_{i_kj}>0.\tag{SR}\label{eq:sr-restriction}
\end{equation}
At a transition $i\to j$, the old plan determines $\lambda_{T_{k+1}}=\Theta_{ij,k}\lambda_{T_{k+1}-}$;
only after that reset is the next plan chosen. The entire contingent rule is chosen at date zero. The
choice at a realized transition is execution of that rule, not government reoptimization. For path-space
compactness only, write $A_t=\boldsymbol\Theta_k$ on $[T_k,T_{k+1})$, embedding each plan into the fixed
vector of positive-intensity directed edges with inactive coordinates set to one. This adapted
c\`adl\`ag process records which menu is currently active; it is a bookkeeping path coordinate, not an
additional state in the regime-entry Bellman formulation below. The actual predictable reset control is
$A_{t-}$, with the initial choice specified separately. If there is no outgoing edge, the vector is the
placeholder vector. The continuous interest-rate control may still vary at arbitrary frequencies subject
to the rate bounds in \eqref{eq:ratebounds}.

SR fixes the multiplier at entry. The destination level still depends on the promise immediately before
a jump. The rule allows history dependence, an arbitrarily short holding time and any measurable
interest-rate path within the rate interval.

\paragraph{Candidate policies.}
Fix the primitives and the intervals $K,R$. Let $\mathcal C$ consist of complete strict processes on any
WF space, from any initial state, that satisfy CP, SR, the rate bounds, both budgets, market clearing,
the resource constraint, the labor condition and \eqref{eq:unres-euler}. Require a finite deterministic
bound on $|B|$ over the entire horizon, which may depend on the process. Include processes with random
initial states and inherited menus. Membership involves neither the household's terminal condition nor
household or government optimality. Every implementable SR plan satisfying CP and the rate bounds
belongs to this class by Theorem~\ref{thm:main-ceiling}(iii).

\paragraph{Household verification condition (HVC).}
The household verification and attainment results use the following explicit comparison convention. A
household deviation $(\widehat c,\widehat l,\widehat b)$ is price-taking and adapted to the same
filtration $\mathbb H$, starts from the same inherited wealth as the reference plan, and satisfies the
original household budget, strict positivity of consumption, nonnegative labor, the required
finite-horizon integrability, and the original pathwise NPZ condition. It need not satisfy aggregate
resource feasibility, market clearing, or the equilibrium promise bound. There is no finite-date
borrowing constraint and no aggregate promise restriction on an individual deviation: CP applies only to
the equilibrium reference promise. A welfare-relevant comparison has a well-defined expected discounted
payoff and an integrable negative part of flow utility, equivalently \(\mathbb E\int_0^\infty e^{-\rho
t} [h(\widehat l_t)-u(\widehat c_t)]^+\,dt<\infty;\) a positive infinite payoff is allowed when testing
optimality, while a comparison with payoff $-\infty$ cannot improve a bounded reference payoff. The
comparison class is closed under adapted event pasting, convex mixtures, and bounded short-interval
consumption adjustments that preserve strict positivity and the household budget. These are assumptions
on the household comparison class, not extra government controls or solvency restrictions. The CRRA
verification in Online Appendix~\ref*{app:hvc} and Lemma~\ref{lem:capacity-verify} uses HVC without imposing
the quasi-linear tail assumption \textup{(\ref*{eq:ql-detail-3.2})}.

\paragraph{Limited household borrowing capacity.}
Put $D_t=\int_0^t r_s\,ds$ and $w_t=1-\tau_t$. Under CP, the labor condition implies
$0<w_{\min}\le w_t\le w_{\max}<\infty$. Define
\begin{equation}
 \mathcal R_t=\int_0^\infty
 e^{-\zeta(D_{t+u}-D_t-\rho u/p)}w_{t+u}^{\zeta}\,du,
 \qquad \zeta=\frac{p}{p-1}.
 \label{eq:capacity}
\end{equation}
For extra labor $v\ge0$, H\"older's inequality bounds the present value of earnings by
\[
 \int_0^\infty e^{-(D_{t+u}-D_t)}w_{t+u}v_{t+u}\,du
 \le \mathcal R_t^{1/\zeta}
 \left(\int_0^\infty e^{-\rho u}v_{t+u}^p\,du\right)^{1/p}.
\]
This pathwise bound allows the household to adjust work as it observes shocks.
The household need not know $\mathcal R_t$ at date $t$.

Assume there exist $M<\infty$ and $\eta>0$ such that on every household-implementable
process in $\mathcal C$, including continuations with an inherited menu, for every
deterministic $t\ge0$,
\begin{equation}
 \Pp(\mathcal R_t\le M\mid\mathcal H_t)\ge\eta
 \quad\text{almost surely}.\tag{BC}\label{eq:bc}
\end{equation}
The constants are common across initial states, histories and implementable plans.
Here implementability means household optimality against HVC and the original
pathwise solvency condition. We impose \eqref{eq:bc} as a property of this family
before optimizing. It leaves the comparison set unchanged. If extra earnings must repay a loan
of size $a>0$ almost surely, the preceding inequality gives
\[
 \E\!\left[\int_0^\infty e^{-\rho u}v_{t+u}^p\,du\,\middle|\,\mathcal H_t\right]
 \ge \eta M^{1-p}a^p .
\]
Thus a fixed budget for expected discounted effort limits the size of a loan
even when spot rates can be negative.

\paragraph{The restricted date-zero primal problem and nonemptiness.}
Let $M_F=\max_{i,\,x\in K}|F_i(x)|$. Let $\Pi_{i_0}^{\mathrm{WF}}(b_0)$ consist of complete strict
policies $\pi=(\lambda_0,r,\{\boldsymbol\Theta_k\}_{k\ge0})$ in the WF formulation just described, with
$B_0=b_0$, satisfying CP, SR, the rate bounds, strict compensated Euler dynamics, the government and
household budgets, labor FOC and market clearing, the original household pathwise NPZ and global
optimality against the HVC comparison class, and the CRRA integrability convention above. Taxes,
consumption, and labor are recovered using \eqref{main:promise-primitives}; debt and promises satisfy
the strict dynamics above.
For $a\in\{\mathrm{NF},\mathrm{WF}\}$, write the two problems as
\begin{equation}
 v_i^a(b)=\sup_{\pi\in\Pi_i^a(b)} J(\pi),\qquad
 J(\pi)=\E_i\int_0^\infty e^{-\rho t}F_{I_t}(\lambda_t^\pi)\,dt .
 \label{eq:sr-primal}
\end{equation}
For Theorem~\ref{thm:sr-attainment} the formal nonemptiness condition is
\begin{equation}
 \Pi_{i_0}^{\mathrm{WF}}(b_0)\ne\varnothing.\tag{NE}\label{eq:sr-ne}
\end{equation}
Let $\Pi_{i_0}^{\mathrm{NF}}(b_0)$ and
$v_{i_0}^{\mathrm{NF}}(b_0)$ denote the separate
natural-filtration counterpart, in which both government policies and
household deviations are adapted to the canonical completed filtration
$\mathbb F^I$. Admissible WF spaces include the natural filtration itself. On a larger space the
comparison set may contain additional household deviations. The verification theorem below handles each
formulation on its own filtration. The direct compactness argument first yields WF attainment.
Appendix~\ref{app:nf-spell} uses regime-entry choices to recover the same maximum on NF without changing
the synchronized timing restriction.

In the notation of Section~\ref{sec:crra-original}, $\Pi_i(b)=\Pi_i^{\mathrm{NF}}(b)$. More precisely,
the preceding conditions imply that there is a strict NF policy $\pi^*$ with
\begin{equation}
 J(\pi^*)=v_{i_0}(B_0)=v_{i_0}^{\mathrm{NF}}(B_0)=v_{i_0}^{\mathrm{WF}}(B_0)
 \le\mathcal V(B_0,i_0).
 \label{eq:sr-attained}
\end{equation}
The values on the left are finite. The comparison with the unrestricted problem follows by implementing
the policy on the natural filtration. Online Appendix~\ref*{app:fc-proof} gives primitive sufficient conditions
for \eqref{eq:sr-ne} and \eqref{eq:bc}.

\paragraph{A sufficient test using reset ratios.}
The following test applies to all bounded candidates and is useful for verifying
\eqref{eq:bc} directly from the primitives. The general existence result only uses
\eqref{eq:bc} on implementable plans.
For $\pi\in\mathcal C$, let $A^i$ denote the active coordinates of the menu in regime $i$. On the space
of positive multipliers for the edges out of $i$, define
\[
 m_i^\pi(E)=\E^\pi\int_0^\infty \rho e^{-\rho t}
 \ind_{\{I_{t-}=i,\,A^i_{t-}\in E\}}\,dt,
 \qquad
 \mathcal A_i=\overline{\bigcup_{\pi\in\mathcal C}\operatorname{supp}m_i^\pi}.
\]
The density $\rho e^{-\rho t}$ gives positive weight to every time interval. Thus the support records
menus used with positive occupation in every neighborhood. Set $d_i=0$ if $\mathcal A_i$ is empty. For
the irreducible chain let $\nu Q=0$ and $\sum_i\nu_i=1$.
With $\phi(x)=x-1-\log x$ and $\zeta=p/(p-1)$, the jump-risk condition is
\begin{equation}
 d_i=\sup_{\theta\in\mathcal A_i}\sum_{j\ne i}q_{ij}\phi(\theta_{ij}),
 \qquad \bar d=\sum_i\nu_i d_i<\frac{\rho}{\zeta}.
 \tag{JR}\label{eq:sr-jr}
\end{equation}
The supremum is taken separately in each regime before averaging with $\nu$. It suffices to establish
the inequality using supersets of these menus. We keep the sets fixed across initial states, weak
limits, policy splices and variations.

\begin{lemma}[Bounds for all candidate menus]\label{lem:automatic-jr}
Under CP and SR, every active multiplier lies in $[R_K^{-1},R_K]$ almost surely on every spell. For any
$\pi\in\mathcal C$, the correction in \eqref{eq:crra-jump-gap} satisfies $\Psi_t\le d_{I_{t-}}$ almost
everywhere and $d_i\le q_i\phi(R_K)$. Moreover every such candidate satisfies \eqref{eq:PV} and the
bound \eqref{eq:compact-main-state} before household verification.
\end{lemma}
\begin{proof}
On an active edge $i\to j$, a jump delivering $\theta_{ij,t}\lambda_{t-}\notin K$ has probability zero.
Compensation of its predictable indicator implies $\theta_{ij,t}\lambda_{t-}\in K$ for $dt\otimes
d\Pp$-almost every active date. The ratio bound follows from CP and extends to each whole spell since
its menu is fixed and the spell has positive duration. The menu of each candidate lies in $\mathcal A_i$
almost everywhere because $m_i^\pi$ gives full mass to its support. Convexity and
$\phi(x)-\phi(1/x)=x-x^{-1}-2\log x\ge0$ for $x\ge1$ give the stated bound on $d_i$.

The product rule gives \eqref{eq:x-dynamics} using only the local equations. On any finite horizon the
discounted jump integral is a true martingale since $X$, the ratios and the intensities are bounded.
Integrate from $t$ to $T$ and take conditional expectations. For a candidate with $|B_s|\le b_\pi$ for
all $s$, the absolute conditional terminal term is at most $e^{-\rho(T-t)}\overline\lambda b_\pi$.
Letting $T\to\infty$ gives \eqref{eq:PV}, hence the common bounds in \eqref{eq:compact-main-state}.
Right continuity extends them from rational dates to all dates. Thus the choice of a candidate-specific
debt bound introduces no exogenous debt limit.
\end{proof}

\subsection{Household borrowing capacity and verification}\label{app:var-hvc}\label{app:sr-jr-proof}

\begin{lemma}[Household verification and weak limits]\label{lem:capacity-verify}
A candidate in $\mathcal C$ satisfying the conditional inequality in \eqref{eq:bc}
for some positive constants $M,\eta$ is solvent and globally optimal for the
household under HVC. In particular $\mathcal R_t$ is finite at all dates almost surely.
If a sequence of such joint laws with common constants converges weakly to a candidate,
the limit satisfies the same inequality on its usual joint filtration.
\end{lemma}
\begin{proof}
\emph{Solvency.} The event $A=\{\mathcal R_0<\infty\}$ equals
$\{\mathcal R_n<\infty\}$ at every integer $n$, since deleting a finite initial
interval preserves convergence. It belongs to $\mathcal H_\infty$. Thus
$\Pp(A\mid\mathcal H_n)\ge\eta$ converges to $\ind_A$, so $\Pp(A)=1$.
Bounded rates and the positive wage floor imply that the integral in
\eqref{eq:capacity} at date zero over $[t,t+1]$ is at least a constant times
$e^{-\zeta(D_t-\rho t/p)}$. Its tail vanishes, so $D_t-\rho t/p\to\infty$.
Bounded reference debt gives $e^{-D_t}B_t\to0$.

\emph{Household deviations.} For any HVC comparison let
$f_s=w_s\widehat l_s-\widehat c_s$ and $L_s=[h(\widehat l_s)-u(\widehat c_s)]^+$.
Then $\E\int_0^\infty e^{-\rho s}L_s\,ds<\infty$ and
$(f_s^+)^p\le C(1+L_s)$ by \textup{(\ref*{eq:exist-cashflow-bound})}. Integrating the
comparison budget from $T$ and using its pathwise solvency gives
\[
 \widehat b_T^-\le \int_0^\infty e^{-(D_{T+u}-D_T)} f_{T+u}^+du
 \le C\mathcal R_T^{1/\zeta}
 \left[\int_0^\infty e^{-\rho u}(1+L_{T+u})\,du\right]^{1/p}.
\]
Here $x^-=\max\{-x,0\}$. Multiply by $\ind_{\{\mathcal R_T\le M\}}$ and take
expectations. The left side is at least $\eta\E\widehat b_T^-$ by measurability at
$T$. Jensen's inequality gives
\begin{equation}
 e^{-\rho T}\E\widehat b_T^-
 \le C'\left[e^{-\rho T}+e^{-\rho T/\zeta}
 \left(\E\int_T^\infty e^{-\rho s}L_s\,ds\right)^{1/p}\right]\longrightarrow0 .
 \label{eq:sr-deviation-tail}
\end{equation}
The finite-horizon argument following \textup{(\ref*{eq:exist-cashflow-bound})} gives
$\E\int_0^T|f_s|ds+\E\sup_{s\le T}|\widehat b_s|<\infty$.
Lemma~\ref*{lem:dpp-finite-support} bounds the expected utility gain through $T$
by $\E[e^{-\rho T}\lambda_T(B_T-\widehat b_T)]$, at most
$\overline\lambda e^{-\rho T}(M_B+\E\widehat b_T^-)$.
The integrable negative part permits passage to infinity even for a comparison
with potentially infinite positive payoff. This proves optimality.

\emph{Closure.} For positive integers $m$, let $\mathcal R_t^{(m)}$ truncate the
integral at elapsed time $m$. On the joint paths $(B,\lambda,I,A,D)$ with cumulative
rates anchored at zero this functional is continuous at candidate paths under local
$J_1$ convergence. Indeed $D$ converges uniformly on compact intervals, wages converge
at almost every date and the integrands are uniformly bounded on each finite interval.
For any bounded nonnegative continuous cylinder test $G$ of the history through $t$,
\[
 \E\big[G\ind_{\{\mathcal R_t^{(m)}\le M\}}\big]\ge\eta\E G .
\]
The left side is upper semicontinuous in law at the limit by the closed threshold
and the absence of fixed-date jumps. The right side is continuous there.
Let $m$ increase to infinity, then extend from cylinder tests to the raw history by
a monotone class argument. For the right-continuous filtration take dates decreasing
to $t$. The truncated integral is continuous in its starting date, so the closed
threshold and reverse Fatou preserve the inequality for each $m$. Completion has no
effect. The same proof gives \eqref{eq:bc} at any almost surely finite stopping
time by approximation from above with discrete stopping times.
\end{proof}

\paragraph{Continuations and finite changes.}\label{app:capacity-paste}
At a finite stopping time $S$, the conditional law of the shifted future inherits
\eqref{eq:bc} on its own filtration. Apply the stopping-time inequality at $S+u$
against a nonnegative test of the shifted history through $u$ and condition on
$\mathcal H_S$. Countably many rational dates, truncation lengths and generating
tests suffice by the preceding argument. The WF identities restart by optional
sampling. Lemma~\ref{lem:capacity-verify} therefore verifies the conditional law
for almost every history, including the menu then in force.

A bounded prefix ending at the next transition can be followed by any measurable
selection of implementable continuations. Indeed, from any date before that
transition its conditional probability of occurring in the next unit is at least
$1-e^{-q_{\min}}$, where $q_{\min}=\min_i q_i>0$. At the transition the selected
tail has probability at least $\eta$ of capacity at most $M$. Splitting
\eqref{eq:capacity} there bounds current capacity on this event by
$C_h(1+M)$ with $h=1$, where
$C_h=(1+h w_{\max}^\zeta)e^{\zeta h(\rho/p+\max_{r\in R}|r|)}$.
After the splice the selected law supplies the original inequality.
Thus Lemma~\ref{lem:capacity-verify} applies with possibly weaker constants.
Once verified, the splice belongs to the implementable family and hence satisfies
the common bounds by assumption.

The same reasoning applies to a bounded variation on the original spending histories
that restores the original prices after a deterministic window or by the $k$th
transition plus a fixed time, for fixed $k$. Choose $h$ larger than the restoration
length. From every date $t$ the conditional probability of restoration by $t+h$
is bounded below by a positive constant, using the lower intensity $q_{\min}$
and at most $k$ remaining transitions. On this event use \eqref{eq:bc} for the
original process at $t+h$, then split the integral at $t+h$. This verifies the
variation without assuming its implementability in advance.

\begin{theorem}[A sufficient test for limited borrowing capacity]\label{thm:jr-verification}
Suppose the spending chain is irreducible and assume \eqref{eq:sr-jr} and HVC. Every candidate in
$\mathcal C$ satisfies \eqref{eq:bc} with common constants, satisfies pathwise NPZ and is globally optimal for the household on its own filtration.
With $D_t=\int_0^t r_s\,ds$ and $r_e=\rho-\bar d$,
\begin{equation}
 \liminf_{T\to\infty}D_T/T\ge r_e>\rho/p\quad\text{almost surely}.
 \label{eq:sr-average-rate}
\end{equation}
For any $\rho/p<r_*<r_e$ there is a finite constant $C$ common to all candidates and all almost surely
finite stopping times $S$ such that
\begin{equation}
 \Pp\!\left(D_{S+t}-D_S\ge r_*t-C\ \text{for all }t\ge0
           \,\middle|\,\mathcal H_S\right)\ge\tfrac12\quad\text{almost surely}.
 \label{eq:sr-repayment-event}
\end{equation}
\end{theorem}

\begin{proof}[Proof of Theorem~\ref{thm:jr-verification}]
\emph{A bound after any history.}
Write $\mathbf 1$ for the vector of ones. Since $\nu(d-\bar d\mathbf 1)=0$, the finite irreducible chain
admits a solution $k$ to $Qk=d-\bar d\mathbf 1$. Normalize $\nu k=0$. The log Euler identity
\textup{(\ref*{eq:log-euler-jensen})} and the compensated equation for $k(I)$ give, with $i=I_{u-}$ in the
stochastic integral,
\[
 \begin{aligned}
 M_t&=\int_0^t\sum_{j\ne i}\xi_{ij,u}\,d\widetilde N_{ij}(u),
 &\xi_{ij,u}&=\log\theta_{ij,u}+k_j-k_i,\\
 D_t-D_s&\ge r_e(t-s)-C_0+M_t-M_s,
 &C_0&=\log R_K+\max_i k_i-\min_i k_i .
 \end{aligned}
\]
Indeed $\int_s^t\Psi_u\,du\le\int_s^t d_{I_{u-}}\,du$ by Lemma~\ref{lem:automatic-jr}. The latter
integral equals $\bar d(t-s)+k(I_t)-k(I_s)$ minus the martingale increment of $k(I)$. The bound holds
simultaneously for $0\le s\le t$ almost surely. The jumps of $M$ have size at most $C_0$ and $\langle
M\rangle_t\le q_{\max}C_0^2t$. The martingale strong law gives $M_t/t\to0$ almost surely. This proves
\eqref{eq:sr-average-rate}. Bounded reference debt now gives $e^{-D_t}B_t\to0$ almost surely.

At time $s$ put $i=I_{s-}$. For $\delta=r_e-r_*>0$ choose $\eta>0$ so small that
\[
 \sum_{j\ne i}q_{ij}\big(e^{-\eta\xi_{ij,s}}-1+\eta\xi_{ij,s}\big)
 \le \tfrac12 q_{\max}\eta^2 C_0^2 e^{\eta C_0}\le\eta\delta .
\]
The compensated jump formula makes $\exp(-\eta M_t-\eta\delta t)$ a nonnegative local supermartingale,
hence a supermartingale. Conditional on $\mathcal H_S$, its ratio to its value at $S$ starts at one. The
conditional maximal inequality on finite horizons, followed by an increasing limit, bounds the
probability of ever exceeding two by $1/2$. On the complementary event $M_{S+t}-M_S\ge-\delta t-(\log
2)/\eta$ for all $t\ge0$. This proves \eqref{eq:sr-repayment-event} with $C=C_0+(\log 2)/\eta$.

On the event in \eqref{eq:sr-repayment-event},
\[
 \mathcal R_S\le
 \frac{w_{\max}^\zeta e^{\zeta C}}{\zeta(r_*-\rho/p)} .
\]
This proves \eqref{eq:bc} with the displayed constant and probability $1/2$.
Lemma~\ref{lem:capacity-verify} now gives solvency and household optimality.
\end{proof}

\subsection{Strict primal attainment by joint path compactness}\label{app:sr-proof}
\begin{proof}[Proof of the WF part of Theorem~\ref{thm:sr-attainment}]
\emph{Step 1: maximizing sequence and uniform bounds.} Under NE, $|J(\pi)|\le M_F/\rho$ implies finite
value and the existence of a maximizing sequence $\pi^n$. Proposition~\ref{prop:compact-promise-PV}
applies to each member because it is already fully household-implementable. Its conditional fiscal
identity gives
\begin{equation}
\lambda_t^n B_t^n=\E_t^n\int_t^\infty e^{-\rho(s-t)}H_{I_s^n}(\lambda_s^n)\dd s,
 \qquad |B_t^n|\le M_B:=M_H/(\rho\underline\lambda).
\end{equation}
The bound holds simultaneously for all times by continuity of debt. It is an endogenous consequence of
household optimality, not an exogenous debt corridor. All active plans belong to the common compact
multiplier box by Lemma~\ref{lem:automatic-jr}.

\emph{Step 2: joint tightness.} Include the right-continuous committed plan $A^n$ and cumulative rate
$Y_t^n=\int_0^t r_s^n\dd s$ in the joint path \(Z^n=(B^n,\lambda^n,I^n,A^n,Y^n).\) On each finite
horizon $B^n$ and $Y^n$ are uniformly Lipschitz by the bounds and the budget; $\lambda^n$ has uniformly
bounded between-jump derivative; $A^n$ is constant except at chain jumps. All coordinates have compact
containment on finite horizons. For any bounded stopping time $\xi_n$ and $h>0$, compensation yields
\(\Pp^n(N^n_{\xi_n+h}-N^n_{\xi_n}\ge1)\le q_{\max}h,\) where $N^n$ counts all actual transitions. On the
complementary event the full vector increment is bounded by $Ch$, with a uniform constant. The joint
Aldous criterion implies tightness in the vector Skorokhod $J_1$ topology, not merely separate
coordinate tightness. Also $\operatorname{TV}_{[0,T]}(A^n)\le D_A N_T^n$, with $D_A$ the diameter of the
multiplier box, so the expected variation is at most $D_A q_{\max}T$; this follows from SR rather than a
separate BV restriction.

On the Polish space of infinite-horizon c\`adl\`ag paths with local $J_1$ topology, local tightness
gives a weakly converging subsequence. The chain marginal in the limit is the same CTMC law (projection
from joint $J_1$ is continuous), so it has finitely many transitions on compact intervals and no
fixed-time jumps. Skorokhod representation realizes convergence almost surely on a common probability
space. On every positive integer horizon the joint restrictions converge in $J_1$: the limit has no
fixed-time jumps in any coordinate, as can also be seen from the uniform between-jump bounds and the
joint time-change argument in Step 3. Equivalently, one can work on each path first on larger continuity
horizons of the vector limit. Extract the deterministic initial promises and plans in their compact
sets; their limiting values remain deterministic. The debt and promise bounds and initial debt and
regime are preserved.

\emph{Step 3: closedness of the synchronized plans and strict dynamics.} On a finite continuity horizon
of the limit, joint $J_1$ convergence is given by common increasing time changes converging uniformly to
the identity. Since the regime coordinate takes finitely many separated values, the transformed regime
paths agree exactly for sufficiently large $n$. Thus the jump times and directions of the chain match,
and $T_k^n\to T_k^*$ for each finite matched jump. In every interval between matched jumps the
transformed plan $A^n$ is constant. Uniform convergence after the time change and right continuity give
\(A_t^*=\boldsymbol\Theta_k^*,\quad T_k^*\le t<T_{k+1}^*,\quad
\boldsymbol\Theta_k^n\to\boldsymbol\Theta_k^*.\) This also shows $A^*$ cannot jump elsewhere. The
uniform between-jump Lipschitz estimate implies the same continuity away from regime jumps for
$\lambda^*$. Left and right values at matched jumps converge by uniform convergence of the time-changed
vectors, so for each $i\to j$ transition,
\(\lambda_{T_{k+1}^*}^*=\Theta_{ij,k}^*\lambda_{T_{k+1}^*-}^*,\quad B_{T_{k+1}^*}^*=B_{T_{k+1}^*-}^*.\)
In particular the old committed plan, rather than the new plan at the jump, governs the destination.

The uniform Lipschitz bounds on $Y^n$ and $B^n$ imply continuity of their limits and uniform convergence
on compact intervals. The inequalities $\underline r(t-s)\le Y_t^n-Y_s^n\le\overline r(t-s)$ pass to the
limit; hence $Y_t^*=\int_0^t r_s^*\dd s$ with derivative in the rate interval in \eqref{eq:ratebounds}
almost everywhere. On any closed interval $[s,t]$ strictly within a holding spell,
\(\log\lambda_t^n-\log\lambda_s^n =[\rho-J_i(\boldsymbol\Theta_k^n)](t-s)-(Y_t^n-Y_s^n).\) Here for
large $n$ the interval lies inside the corresponding spell. Pass to the limit and extend to the spell
endpoints by right continuity and left limits. This recovers
$\dot\lambda^*=(\rho-r^*-J_i(\boldsymbol\Theta_k^*))\lambda^*$ almost everywhere between transitions.
The budget is recovered using the integral factor, not by multiplying two merely weakly convergent
controls: \(B_t^n=e^{Y_t^n}\left[b_0-\int_0^t e^{-Y_s^n}S_{I_s^n}(\lambda_s^n)\dd s\right].\)
Lebesgue-almost-everywhere path convergence and the bounded continuous surplus on $K$ pass this equation
to the limit, giving $\dot B_t^*=r_t^*B_t^*-S_{I_t^*}(\lambda_t^*)$ almost everywhere. Thus all path
dynamics are recovered strictly.

\emph{Step 4: preservation of information and compensators.} Let $\mathcal H^*$ be the usual
augmentation of the right-continuous natural filtration of $Z^*$. For each function $f$ on the finite
regime set, the process \(M_t^{n,f}=f(I_t^n)-f(I_0^n)-\int_0^t Qf(I_v^n)\dd v\) is a martingale in the
original full filtration and therefore in the raw joint-history filtration. For deterministic $s\le t$,
test its increments against bounded continuous functions of finitely many evaluations of $Z^n$ up to
$s$. The joint limit has no jumps at deterministic times almost surely by Step 3 and the chain marginal.
Hence weak convergence passes the bounded martingale tests to the limit; the bounded generator integral
converges by almost-everywhere path convergence. A monotone-class argument extends the tests to all
bounded raw-history measurable functions. For $s_m\downarrow s$, the martingale identities at $s_m$ and
right continuity (with boundedness on finite intervals) give the identities in the right-continuous
filtration; completion preserves them. Thus $I^*$ solves the finite-state $Q$ martingale problem in
$\mathcal H^*$, and the compensated counts have exactly their prescribed intensities. This proves
nonanticipativity in the WF sense. It does not show $\mathcal H^*=\mathbb F^{I^*}$: the joint path
includes the committed-plan coordinate $A^*$ (and the policy coordinates more generally), which may
retain auxiliary randomness not measurable from the regime history alone. The limit is therefore
admissible for the WF problem, but this step does not establish NF implementability.

The plan $A^*$ is adapted and c\`adl\`ag, so its evaluations at $T_k^*$ are measurable at those stopping
times and $A^*_{t-}$ is predictable. The derivative of $Y^*$ has a predictable version: take limits of
continuous adapted backward difference quotients $n(Y_t^*-Y_{(t-1/n)^+}^*)$ for $t>0$ where the limit
exists in the rate interval, and use any fixed admissible rate elsewhere. This recovers $Y^*$ by
absolute continuity. Together with the matched jumps and between-jump equations, the compensators give
the exact compensated Euler equation. Setting $c^*=C(\lambda^*)$, $l^*=c^*+g_{I^*}$,
$\tau^*=T_{I^*}(\lambda^*)$ and household wealth $b^*=B^*$ recovers labor FOC, market clearing and the
household budget. This proves strict dynamic feasibility.

\emph{Step 5. Infinite-horizon implementability.} Steps 2--4 give a complete WF candidate with SR, CP,
the rate bounds, the local equations and a deterministic debt bound. Each member of the maximizing
sequence is implementable and hence satisfies \eqref{eq:bc} with the same constants.
Lemma~\ref{lem:capacity-verify} passes the inequality to the limiting joint law and
verifies household solvency and optimality there. Thus the limit belongs to
$\Pi_{i_0}^{\mathrm{WF}}(b_0)$.

\emph{Step 6: welfare convergence.} On any finite continuity horizon, path convergence almost everywhere
and boundedness of $F$ give convergence of expected discounted welfare by dominated convergence in the
Skorokhod representation. The absolute discounted tail is at most $M_Fe^{-\rho T}/\rho$, uniformly in
$n$ and for the limit. Sending $T\to\infty$ gives $J(\pi^*)=\lim_nJ(\pi^n)=v_{i_0}^{\mathrm{WF}}(b_0)$.
This proves the strict primal maximum directly from convergence of the joint paths.
\end{proof}

\subsection{Deterministic choices within a spell and natural-filtration attainment}\label{app:nf-spell}
We complete the proof of Theorem~\ref{thm:sr-attainment}. Online Appendices~\ref*{app:entry-laws}--\ref*{app:sr-pasting} establish a measurable
continuation selector and justify concatenation at the first switch.
Write $\mathfrak M_i=[R_K^{-1},R_K]^{\mathcal E_i}$ with
$\mathcal E_i=\{j\ne i:q_{ij}>0\}$. The sole exogenous innovation is the
expenditure chain, and the multiplier menu is fixed until its next jump.

\paragraph{Deterministic actions at entry.}
Fix $z=(B,\lambda,i)$ in the viable regime-entry set. An action consists of $\vartheta\in\mathfrak M_i$
and a continuous cumulative-rate path $y$ starting at zero, with
\[
 \underline r(t-s)\le y(t)-y(s)\le\overline r(t-s),\qquad 0\le s<t.
\]
The no-transition paths and possible successors are
\begin{align*}
 \Lambda_z(t)&=\lambda\exp\{[\rho-J_i(\vartheta)]t-y(t)\},\\
 b_z(t)&=e^{y(t)}\left[B-\int_0^t e^{-y(s)}S_i(\Lambda_z(s))\,ds\right],\\
 z_j(t)&=(b_z(t),\vartheta_{ij}\Lambda_z(t),j),\qquad q_{ij}>0.
\end{align*}
Denote by $\mathfrak A(z)$ the actions keeping $(b_z,\Lambda_z)$ in $[-M_B,M_B]\times K$ and every
$z_j(t)$ in the corresponding entry domain at every $t\ge0$. The action space before these restrictions
is compact by Arzel\`a--Ascoli in the topology of uniform convergence on compact intervals. For any
fixed $t$ the displayed maps are continuous in state and action. Closedness of the entry domains from
Lemma~\ref*{lem:sr-entry-selector} therefore gives a compact graph.

\paragraph{The path conditional on survival.}
For any admissible WF spell with first transition $T$, let $Y(t)=\int_0^t r_s\,ds$ and record the
current menu. For each $t$, consider the conditional distribution of $(\vartheta,Y|_{[0,t]})$ given
$T>t$. These laws are consistent under restriction. Indeed, for $s<t$,
\[
 \Pp(T>t\mid\mathcal H_s)=
 \mathbf1_{\{T>s\}}e^{-q_i(t-s)} .
\]
Applying this equality to events determined by the menu and the prefix through $s$ proves consistency.
Extension on the integer horizons gives a probability $\alpha_z$ on entire no-transition actions, with
the prescribed prefixes at every time by the same calculation. No independence of the realized rate
process after a transition is required.

For a bounded Borel test of the pre-transition action prefix and the transition time, the compensator of
the first $i\to j$ count gives
\begin{align*}
 &\E[\mathbf1_{\{I_T=j\}}h(T,\vartheta,Y|_{[0,T]})]\\
 &\qquad=\int_0^\infty q_{ij}e^{-q_it}
 \int h(t,\vartheta,y|_{[0,t]})\,\alpha_z(d\vartheta,dy)\,dt .
\end{align*}
One first uses bounded continuous tests of the stopped continuous path, which are predictable before the
jump, and then a monotone class. The old menu is used at the jump. Survival at rational times and
continuity give the box constraints $\alpha_z$-almost surely. Terminal viability and the last integral
imply viability of $z_j(t)$ for almost every $t$ on almost every path for each active edge. By
continuity and closedness this extends to all times, so $\alpha_z(\mathfrak A(z))=1$.

\paragraph{Maximization and implementation.}
For a bounded upper semicontinuous entry function $v$, a deterministic action has payoff
\[
 \mathcal B_v(z;\vartheta,y)
 =\int_0^\infty e^{-(\rho+q_i)t}
 \left[F_i(\Lambda_z(t))+\sum_{j\ne i}q_{ij}v(z_j(t))\right]dt ,
\]
where only active edges enter. For the running payoff, conditioning on survival at $t$ and using Fubini
gives the first term averaged over $\alpha_z$. The compensator calculation gives the second. Thus a WF
spell yields the $\alpha_z$-average of $\mathcal B_v$. Conversely, any deterministic action in
$\mathfrak A(z)$ is a feasible first spell by the continuation selector and pasting lemma. Hence the
Bellman operator is the maximum of $\mathcal B_v$ over $\mathfrak A(z)$. Boundedness and reverse Fatou
give upper semicontinuity on the compact graph. Maximization preserves upper semicontinuity, and the
maximizing correspondence has Borel graph and nonempty compact sections. The Borel selection theorem for
compact sections gives a measurable maximizer.

Apply the selector to $v=V$ at every entry. For a free initial marginal utility choose a maximizer over
the compact viable initial slice, using upper semicontinuity. The elapsed-time derivative of $y$ can be
taken as the limit superior of backward difference quotients along steps $1/n$, with an admissible
convention at zero. It is jointly Borel, agrees with the derivative almost everywhere and defines a
predictable rate on each interval $(T_k,T_{k+1}]$ from its entry data. The selected old menu applies
through $T_{k+1}$. The chain has finitely many jumps on each finite horizon. Concatenation therefore
defines a strict policy using only the observed chain. To verify household optimality,
first use this selector for $n$ transitions, then attach a measurable feasible WF
continuation from the delivered state. The finite-splice argument in
Appendix~\ref{app:capacity-paste} verifies the plan by backward induction, so it
satisfies \eqref{eq:bc} with the common constants. Its joint law converges to the
law of the infinite selection because the $n$th transition time tends to infinity
almost surely and the paths agree strictly before that transition. Lemma~\ref{lem:capacity-verify}
verifies the limit. Its joint filtration is the spending filtration since the policy
is a function of that history and the joint path includes spending.
Iterating the maximizing identity through $n$ entries leaves a tail of absolute expectation at most
$\|V\|_\infty\beta^n$, which vanishes. The resulting NF policy attains the WF value. Every NF plan is
itself admissible on the choice $\mathbb H=\mathbb F^I$ in WF. This proves equality of the restricted
values and completes \eqref{eq:sr-attained}.

The selector uses the entry state and elapsed time. At an ordinary date, reproducing its prescribed rate
path may require this information in addition to the current state and the locked menu.

\section{Government optimality conditions}\label{app:var}

Consider a strict optimum on the natural spending filtration under the assumptions of
Theorem~\ref{thm:sr-attainment} and \eqref{eq:monotone}. We use the definition of uniform
interiority in Section~\ref{sec:variations}. For a right-continuous promise, a uniform bound in
$dt\otimes d\Pp$ on the infinite horizon extends to all dates almost surely by right continuity.

Write $w_i(\lambda)=1-T_i(\lambda)$ for the after-tax wage. Since $dc/d\lambda=-c/(\sigma\lambda)$,
differentiating \eqref{main:promise-primitives} with respect to $\lambda$ gives
\[
 F_i'=\frac c\sigma(w_i-1),\qquad H_i'=\frac c\sigma(\sigma-1+p w_i),\qquad
 Z_i'=\frac{(\sigma-1+p)w_i'}{(\sigma-1+p w_i)^2}<0 ,
\]
where the last equality follows from \eqref{eq:main-marginal-ratio} and $w_i'<0$ by
\eqref{eq:tax-marginal-utility}. For $0<\sigma<1$, \eqref{eq:monotone} is equivalent to
$\max_{i,\lambda\in K}T_i(\lambda)<(\sigma+\chi)/(1+\chi)$.

\subsection{The interior rate equation and the initial promise}\label{app:var5}

\Needspace{4.6\baselineskip}
\begin{lemma}[An interior interest rate and free initial choice]\label{prop:var25}
Suppose $r$ and $\lambda$ are uniformly interior throughout a finite window. Then
\eqref{eq:main-costate} holds in the interior of the window, and \eqref{eq:var7} and
\eqref{eq:var6} hold almost everywhere between transitions. If the window starts at date zero
and the initial promise is free, then $B_0\lambda_0 Z_{i_0}(\lambda_0)=0$.
In particular, $B_0\ne0$ implies $\tau_0=0$ under these conditions.
\end{lemma}

\begin{proof}
Use elapsed time on $[0,T]$. Online Appendices~\ref*{app:var3}--\ref*{app:var4} construct the
restoring perturbation and give \eqref{eq:main-first-variation}. For the restoration kernel $k$
and costate $P$ defined there, put $\mathcal A_t=H'_{I_t}(\lambda_t)$ and
$\mathcal G_t=\lambda_t F'_{I_t}(\lambda_t)$. Then
\begin{equation}
 U_t=\mathcal G_t-\mathcal A_t P_t,\qquad
 dP_t=\big[(\rho-r_t)P_{t-}-k_t U_t\big]dt+dM_t ,
 \label{eq:var-costate-residual}
\end{equation}
where $M$ is a local martingale. For $0\le s<T$, take $\phi_t=\ind_E f(t)$ with
$E\in\mathcal F_s$ and $f$ smooth with compact support in $(s,T)$. Either sign is feasible.
These tests generate the predictable test class, so \eqref{eq:main-first-variation} gives
$U=0$ almost everywhere. Since $\mathcal A>0$, right continuity gives $P=\lambda Z$ on
$[0,T)$, and the kernel term in \eqref{eq:var-costate-residual} vanishes. This proves
\eqref{eq:main-costate}.

Fix $i=I_{t-}$ and write $\ell=\lambda_{t-}$ and $Z=Z_i(\ell)$. At a switch to $j$, the
costate jumps from $\ell Z$ to $\theta_{ij}\ell Z_j(\theta_{ij}\ell)$. Adding the compensator
of these jumps to the derivative between switches gives
\begin{equation}
 \dot\lambda_t Z+\ell\frac{d}{dt}Z_i(\lambda_t)
 +\ell\sum_j q_{ij}\big[\theta_{ij} Z_j(\theta_{ij}\ell)-Z\big]
 =(\rho-r_t)\ell Z .
 \label{eq:var-costate-drift}
\end{equation}
Substituting $\dot\lambda_t=\ell[\rho-r_t-J_i(\theta)]$ cancels the common drift and gives
\eqref{eq:var7} after division by $\ell$. Applying the chain rule and using $Z_i'<0$ gives
\eqref{eq:var6}. Finally, free initial choice permits either sign of $\phi_0$.
With $U=0$, \eqref{eq:main-first-variation} then yields $B_0P_0=0$. For $B_0\ne0$,
\eqref{eq:main-marginal-ratio} implies $\tau_0=0$.
\end{proof}

\subsection{The menu integral and debt of one sign}\label{app:var6}

The menu is chosen before the length of the spell is known. Its first-order condition averages over
possible transition times.

\Needspace{4.6\baselineskip}
\begin{lemma}[A synchronized menu]\label{prop:var27}
Assume \eqref{eq:monotone} and uniform slack in both variables at all dates across almost all histories.
For almost every entry history in regime $i$ and every active destination $j$, let $(B_t,\lambda_t)$
describe the no-transition path at elapsed time $t$. Then
\begin{equation}
 \int_0^\infty e^{-(\rho+q_i)t} B_t\lambda_t
 [Z_j(\theta_{ij}\lambda_t)-Z_i(\lambda_t)]\,dt=0 .
 \label{eq:var9}
\end{equation}
If debt keeps one strict sign, $\lambda$ is constant within the spell and each active reset preserves $Z$.
\end{lemma}

\begin{proof}[Proof of Lemma~\ref{prop:var27}]
Fix an entry into $i$ and measure time from that entry. Let $\tau$ be the next transition time and $J$
its destination. Conditional on the entry history, change the menu for this spell alone from $\theta$ to
$\theta+\varepsilon v$ for a bounded vector $v$ on active edges. Write $d=\sum_jq_{ij}v_j$.
Lemma~\ref{lem:automatic-jr} bounds the original ratios away from zero.

\emph{Feasibility before and after the jump.}
Start from $x=h=0$. On $[0,\tau)$ choose $h=\alpha x$ for a constant $\alpha>0$. The change $\varepsilon
d$ in the compensator gives the exact equations
\[
 \dot x=rx-D_t(\alpha x)-\varepsilon d(B+x),\qquad
 \widetilde r=r-\varepsilon d-\alpha\dot x .
\]
Choose $\alpha m>\overline r+2$ with $m$ from Online Appendix~\ref*{app:var3}. For small $|\varepsilon|$ the
coefficient of $x$ is at most $-1$ while $h$ is small, and the forcing $-\varepsilon dB$ is uniformly
$O(|\varepsilon|)$. Scalar comparison and a first-exit argument yield $|x|+|h|+|\dot x|\le
C|\varepsilon|$ independently of the spell length. At a jump to $j$, put $\beta=1+\varepsilon
v_j/\theta_{ij}$. Continuity of each debt path implies
\[
 h_\tau=h_{\tau-}+\log\beta,\qquad
 x_\tau=\beta(B_\tau+x_{\tau-})-B_\tau .
\]
Both deviations are uniformly $O(|\varepsilon|)$. Starting at $S=\tau$ in the entry clock, use the
post-jump construction of Online Appendix~\ref*{app:var3} with these two initial deviations and a fixed
restoration length. Future menus follow the original history. Uniform slack therefore permits both signs
of $\varepsilon$ and the two paths coincide from $\tau+T$ onward.

\emph{The welfare derivative.}
Write $y=\partial_\varepsilon x|_0$, $\eta=\partial_\varepsilon h|_0$ and $P_t=\lambda_t
Z_{I_t}(\lambda_t)$. The preceding estimates bound $y$ and $\eta$ uniformly, so discounting permits
differentiation under conditional expectation. The derivative $y$ starts at zero, has only one possible
jump, and satisfies
\[
 \dot y_t=r_ty_t-\mathcal A_t\eta_t-d B_t\ind_{\{t<\tau\}},\qquad
 \Delta y_\tau=B_\tau v_J/\theta_{iJ}.
\]
By Appendix~\ref{app:var5} and Online Appendix~\ref*{app:var4}, $\mathcal G=\mathcal A P$ and $dP=(\rho-r)P\,dt+dM$ on
every finite window. In fact, writing $\ell=\lambda_{t-}$ and $k=I_{t-}$, \eqref{eq:var7} gives
\[
 dM_t=\sum_j\big[\theta_{kj}\ell Z_j(\theta_{kj}\ell)-P_{t-}\big]\,d\widetilde N_{kj}(t)
\]
using the reference menu in force at $t-$. The integrands and intensities are bounded, so compensation
remains valid over bounded elapsed times after entry.

\Needspace{8\baselineskip}
Apply the product rule to $e^{-\rho t}P_ty_t$. Its jump at $\tau$ includes $\Delta P_\tau\Delta y_\tau$,
so the term multiplying $\Delta y_\tau$ uses the \emph{post-jump} price $P_\tau$. For any finite $u$,
\[
\begin{aligned}
 e^{-\rho u}P_uy_u
 &=-\int_0^u e^{-\rho t}\mathcal G_t\eta_t\,dt
 -d\int_0^{u\wedge\tau}e^{-\rho t}B_tP_t\,dt\\
 &\quad+\int_0^u e^{-\rho t}y_{t-}\,dM_t
 +\ind_{\{\tau\le u\}}e^{-\rho\tau}P_\tau\Delta y_\tau .
\end{aligned}
\]
The stochastic integral has zero conditional mean, and the discounted endpoint tends to zero by
boundedness. At a transition to $j$,
\[
 P_\tau\Delta y_\tau
 =B_\tau\lambda_{\tau-}Z_j(\theta_{ij}\lambda_{\tau-})v_j .
\]
Taking expectations conditional on entry and letting $u\to\infty$ gives the welfare derivative in units
of entry-date utility,
\[
 \delta J=\E_{\mathrm{entry}}\!\int_0^\infty e^{-\rho t}\mathcal G_t\eta_t\,dt
 =\E_{\mathrm{entry}}\!\left[e^{-\rho\tau}P_\tau\Delta y_\tau
 -d\int_0^\tau e^{-\rho t}B_tP_t\,dt\right].
\]
On the natural filtration the no-jump path is deterministic given the entry history. Survival has
probability $e^{-q_it}$ and exit to $j$ has density $q_{ij}e^{-q_it}$. Substitution gives
\[
 \sum_j q_{ij}v_j\int_0^\infty e^{-(\rho+q_i)t}B_t\lambda_t
 \big[Z_j(\theta_{ij}\lambda_t)-Z_i(\lambda_t)\big]dt .
\]
At any fixed entry number we can make the change on an arbitrary event known at entry. The date-zero
derivative weights this conditional gain by a strictly positive discount factor. Testing each coordinate
with both signs gives \eqref{eq:var9} almost surely at each entry.

\emph{Debt of one strict sign.}
Multiply \eqref{eq:var9} by $q_{ij}\theta_{ij}$ and sum over $j$. By \eqref{eq:var7},
\[
 \int_0^\infty e^{-(\rho+q_i)t}B_t\lambda_t
 \frac{d}{dt}Z_i(\lambda_t)\,dt=0 .
\]
With the menu fixed, \eqref{eq:var7} is an autonomous scalar equation in $Z_i(\lambda)$ since $Z_i'<0$.
Its right-hand side is locally Lipschitz. Uniqueness makes a nonconstant solution strictly monotone with
derivative of one sign, contrary to the integral when debt keeps one strict sign. Hence $\lambda$ is
constant within the spell. Now each difference in \eqref{eq:var9} is constant and its weight integrates
to a nonzero number, so every active reset preserves $Z$.
\end{proof}

\subsection{Martingales and the sign of debt}\label{app:var7}

\begin{proof}[Proof of the debt sign in Theorem~\ref{thm:boundary}]
By Lemma~\ref{prop:var25}, uniform slack gives \eqref{eq:main-costate} on every finite horizon.
The household Euler equation \eqref{eq:unres-euler} gives $\lambda$ the same proportional drift.
Multiplication by $\exp(\int_0^t(r_u-\rho)\,du)/\lambda_0$ cancels both drifts.
The resulting local martingales $\Lambda$ and $\Lambda Z$ are bounded on every finite horizon since
rates are bounded, $K$ is compact and \eqref{eq:monotone} keeps $H_i'$ strictly positive on $K$. They
are therefore true martingales on $[0,T]$. Since $\Lambda_0=1$ and $\Lambda_T>0$,
\eqref{eq:main-densities} defines a probability law equivalent to $\Pp$ on $\mathcal F_T$. For $0\le
t\le t+s\le T$, Bayes' rule gives
\begin{equation}
 \E^{\mathbb Q_T}[Z_{t+s}\mid\mathcal F_t]
 =\frac{\E_t[\Lambda_{t+s}Z_{t+s}]}{\Lambda_t}=Z_t .
 \label{eq:pricing-martingale}
\end{equation}
Only these finite-horizon identities are needed.

\emph{Step 1. A common marginal value.}
Set $d=\inf_{u\ge0}\operatorname*{ess\,inf}Z_u$ under $\Pp$. Right continuity extends $Z_u\ge d$ from
rational dates to all dates on a single event of probability one. Conditional Markov's inequality
applied to $Z_{t+s}-d$ gives \eqref{eq:martingale-gap}. For each fixed $L>0$ and $0\le s\le L$, the
density ratio satisfies
\[
 \frac{\Lambda_{t+s}}{\Lambda_t}
 \ge \frac{\underline\lambda}{\overline\lambda}
       \exp\!\big[-\max\{\rho-\underline r,0\}L\big]=:c_L>0 .
\]
In particular, on $\{I_t=i\}$, for $0<s\le L$ and $T\ge t+s$,
\[
 \mathbb Q_T(I_{t+s}=j\mid\mathcal F_t)
 =\E_t\!\left[\frac{\Lambda_{t+s}}{\Lambda_t}\ind_{\{I_{t+s}=j\}}\right]
 \ge c_L(e^{sQ})_{ij}>0
\]
by irreducibility. For fixed $s$ the lower bound is uniform in $t$ and in the finitely many initial regimes.

Choose deterministic dates $t_n$ and events $E_n\in\mathcal F_{t_n}$ of positive probability on which
$Z_{t_n}\le d+1/n$. Intersect each event with a regime of positive conditional probability and pass to a
subsequence so that $I_{t_n}=i$ on every $E_n$ for a fixed $i$. Write $\mathbb P_n=\Pp(\,\cdot\mid E_n)$
and $\E_n$ for its expectation. For $0\le s\le L$, the martingale identity gives
\[
 0\le c_L\E_n|Z_{t_n+s}-d|
 \le \E_n\!\left[\frac{\Lambda_{t_n+s}}{\Lambda_{t_n}}(Z_{t_n+s}-d)\right]
 =\E_n[Z_{t_n}-d]\le\frac1n .
\]
\Needspace{3\baselineskip}
For each fixed $s>0$, $\mathbb P_n(I_{t_n+s}=j)=(e^{sQ})_{ij}>0$ independently of $n$. Thus
$\operatorname{dist}(d,Z_j(K))=0$ for every $j$. Compactness and strict monotonicity give a unique
$\ell_j=Z_j^{-1}(d)$ in $K$. By continuity of the inverses and boundedness of $K$,
$\E_n|\lambda_{t_n+s}-\ell_{I_{t_n+s}}|\to0$ for each fixed $s>0$. The same conclusion at $s=0$ follows
directly from the choice of $E_n$.

\emph{Step 2. Common debt from the fiscal present-value identity.} Write $h_j=H_j(\ell_j)$ and
$b_j=[(\rho I-Q)^{-1}h]_j/\ell_j$. By the conditional fiscal present-value identity~\eqref{eq:PV} in
Theorem~\ref{thm:effective-debt}, for every fixed $s\ge0$,
\[
 \mathbb{E}_n|B_{t_n+s}-b_{I_{t_n+s}}|\longrightarrow0 .
\]
More precisely, first compare $\lambda B$ with $[(\rho I-Q)^{-1}h]_{I}$. The contraction property of
conditional expectation bounds the error by the discounted integral of future values of
$\mathbb{E}_n|H_{I}(\lambda)-h_I|$. Apply pointwise convergence on finite intervals, uniform control of
the tails, and finally the positive lower bound on $\lambda$. If $|\dot B|\le C$, comparison of the two
endpoints on the event $I_{t_n+s}=j$ of fixed positive probability gives $|b_i-b_j|\le Cs$. Letting
$s\downarrow0$ shows that all $b_j$ have a common value $b$.

\emph{Step 3. The sign of debt.} A common $d$ implies a common $a=\gamma_\ell c^\sigma(c+g)^\chi>0$.
Holding $a$ fixed gives $dc/dg=-\chi c/[\sigma(c+g)+\chi c]\in(-1,0)$. Thus $\ell=c^{-\sigma}$ increases
with $g$, while $S=c-a(c+g)$ decreases since $c$ falls and $c+g$ rises. From $h=b(\rho I-Q)\ell$ we
obtain $S_j=b[\rho-(Q\ell)_j/\ell_j]$. The bracketed expression is at least $\rho$ in a highest-spending
regime and at most $\rho$ in a lowest-spending regime. Since the surplus is strictly lower in the
former, $b<0$.

\emph{Completion of the proof.} Since $Z_t\ge d$ and $Z_i'<0$, we have $\lambda_t\le\ell_{I_t}$.
Condition (A) and the order-preserving property of the fiscal present-value identity imply
\begin{equation}
 \lambda_t B_t\ \le\ \mathbb{E}_t\int_t^\infty e^{-\rho(s-t)}h_{I_s}ds
 =b\,\ell_{I_t}<0 .
 \label{eq:var10}
\end{equation}
Intersecting the probability-one events at rational dates and using right continuity gives the assertion
simultaneously at all dates. We need no separate positivity assumption for the rate in each regime.

Under SR the probability of surviving without a switch to any finite elapsed time is positive at each
entry. Thus \eqref{eq:var10} holds along the entire no-switch path for almost every entry history, as
required to apply Lemma~\ref{prop:var27}.
\end{proof}

\section{Stationary limits and long-run rates}\label{app:longrun}
\subsection{Stationarity of empirical limits}\label{app:stationary-occupation}
Let $A$ record the right-continuous menu with inactive entries set to one, and put $D_t=\int_0^t
r_s\,ds$. For $Z=(B,\lambda,I,A,D)$ set
\[
 (\Theta_s Z)_v=(B_{s+v},\lambda_{s+v},I_{s+v},A_{s+v},D_{s+v}-D_s),
 \qquad
 \mathcal P_T=\frac1T\int_0^T\delta_{\Theta_s Z}\dd s .
\]
A stationary feasible law is the law of an implementable SR process on a WF space that is invariant
under every shift $\Theta_s$. Let $\mathcal S_{\rm stat}$ collect its possible $(B,\lambda,I)$
marginals. Only the increments of the cumulative rate are shifted. At an ordinary observation date the
current menu is inherited until the next jump.

The state marginal at a fixed date is the law $\mathcal L(B_t,\lambda_t,I_t)$ across histories. The
empirical marginal on a single history averages observations over calendar time. Its expectation is the
Ces\`aro average of the fixed-date laws. Convergence of the latter averages alone does not imply
convergence of the fixed-date laws or almost sure convergence on individual histories.

\Needspace{3.2\baselineskip}
\begin{theorem}[Joint path laws and empirical state distributions]\label{thm:sr-empirical}
Under the hypotheses of Theorem~\ref{thm:sr-attainment} with an irreducible chain, fix any viable start
and any feasible SR plan. Almost surely the family $\mathcal P_T$ is relatively compact as $T\to\infty$,
and every weak limit is the law of a stationary feasible WF process with the inherited menu. The same
conclusions hold for $\E\mathcal P_T$. In particular,
\begin{equation}
 \widehat\mu_T=\frac1T\int_0^T\delta_{(B_t,\lambda_t,I_t)}\,dt,\qquad
 \operatorname{dist}_w(\widehat\mu_T,\mathcal S_{\rm stat})\longrightarrow0
 \quad\text{a.s.}
 \label{eq:empirical-set}
\end{equation}
Distance uses any metric for weak convergence on the compact state space. Almost surely the set of weak
accumulation points is nonempty, compact, connected and contained in $\mathcal S_{\rm stat}$. The same
conclusions hold for the expected measures $\E\widehat\mu_T$ and, with the corresponding projected set,
for the $(B,\lambda)$ marginals.
\end{theorem}
\begin{proof}
We work with weak convergence of laws on the vector path space with the local Skorokhod $J_1$ topology.
\paragraph{Tightness.}
Under the stationary initial regime law $\nu$, the finite irreducible chain is ergodic under time
shifts. Applying the ergodic theorem to a countable convergence-determining class on the regime path
space shows that its empirical shifted path laws converge weakly to the stationary chain law. This holds
from each initial regime because every $\nu_i>0$ and WF fixes the regime path law. In particular the
regime marginals are tight.

The remaining coordinates have a deterministic compactness property over any compact set of regime
paths. Indeed $B,D$ are uniformly Lipschitz on finite intervals, with bounded initial values for shifted
paths. Compensation and CP bound each active multiplier by
$[\underline\lambda/\overline\lambda,\overline\lambda/\underline\lambda]$ and SR keeps it constant on
each spell. The promise has uniformly bounded speed within each spell. Along a convergent sequence of
regime paths, the finitely many jumps match in time and direction on each continuity horizon. Piecewise
linear time changes aligning them, followed by compactness on each spell and a diagonal subsequence,
give joint $J_1$ precompactness. Thus the joint empirical laws are tight. For the expected laws the same
argument uses the tight regime laws obtained by mixing over the finitely many initial regimes.

\paragraph{Stationarity.}
All limit jumps occur at regime transitions, so there are almost surely no jumps at fixed dates. For
every bounded continuous path functional $f$ and fixed $u>0$,
\[
 \left|\int f\circ\Theta_u\dd\mathcal P_T-\int f\dd\mathcal P_T\right|
 \le 2u\|f\|_\infty/T .
\]
The shift is continuous at paths continuous at $u$. Passing to a limit gives $P\circ\Theta_u^{-1}=P$.

\paragraph{Preservation of information.}
An empirical path law need not itself preserve the regime intensities. To check this in the limit, fix
rational $0\le u<v$, a function $f$ on the regime set, and a bounded continuous cylinder function $G$ of
the shifted history through $u$, sampled at rational dates. Write
\[
 M_t^f=f(I_t)-f(I_0)-\int_0^t Qf(I_w)\dd w,\qquad
 U_s=G(\Theta_s Z)(M^f_{s+v}-M^f_{s+u}).
\]
The variable $U_s$ is uniformly bounded and has conditional mean zero given the information at $s+u$.
Thus $\E[U_s U_{s'}]=0$ when $|s-s'|\ge v-u$, and
\[
 \E\left|\frac1T\int_0^T U_s\dd s\right|^2
 \le \frac{2(v-u)\sup_s\|U_s\|_\infty^2}{T}.
\]
Borel--Cantelli along $T=n^2$, followed by bounded interpolation, gives almost sure convergence of the
averages to zero. Take a common full-probability event using a finite basis of $f$ and a countable
generating algebra of cylinder tests. These tests pass to each weak limit because evaluations at
rational dates are a.s. continuous and the integral of $Qf$ is continuous at these paths. A
monotone-class argument and right continuity extend the identities to the usual joint filtration. This
proves WF. For the expected empirical laws the tests already have mean zero.

\paragraph{Strict dynamics and household optimality.}
The matched jumps preserve SR, continuity of debt and the old-menu reset rule. Between consecutive
jumps, with $D$ recentered, the identities are
\begin{align*}
 \log\lambda_v-\log\lambda_u
 &= [\rho-J_i(A_u)](v-u)-(D_v-D_u),\\
 B_v &=e^{D_v}\left(B_0-\int_0^v e^{-D_w}S_{I_w}(\lambda_w)\dd w\right).
\end{align*}
The second identity holds across all jumps as well. Uniform convergence of $D,B$ on compact intervals
and bounded convergence of the integrals preserve these equations. The increment inequalities
$\underline r(v-u)\le D_v-D_u\le\overline r(v-u)$ are closed. Backward difference quotients recover a
predictable derivative $r$ a.e., and $A_{t-}$ gives the predictable reset control. Consequently we
retain strict controls. Reconstruct consumption, labor and taxes by the model's static formulas. The
stationary limit belongs to the bounded candidate class even with a random inherited menu. 
\paragraph{Borrowing capacity in the limit.}
Fix a rational $u\ge0$, an integer $m>0$ and a bounded nonnegative continuous cylinder
test $G$ of the shifted history through $u$. Put
\[
 U_s=G(\Theta_s Z)\big(\ind_{\{\mathcal R_{s+u}^{(m)}\le M\}}-\eta\big).
\]
Its conditional mean given $\mathcal H_{s+u}$ is nonnegative by \eqref{eq:bc}.
For each $x\in[0,m)$ the observations at $s=x+km$ are measurable by
$s+u+m$. Centering them at their respective conditional means gives orthogonal
martingale differences. Thus the expected square of the negative part of their
sum through $T$ is at most $4\|G\|_\infty^2(1+T/m)$. Integrate over $x$ and use
Cauchy--Schwarz to bound the expected square of the negative part of the time
average by $O(m/T)$ for $T\ge m$. Borel--Cantelli on squares and bounded
interpolation give a nonnegative limit inferior almost surely. For the expected
empirical law the inequality holds directly. Use a countable generating family of
tests and pass to each limit by the closed-threshold argument of
Lemma~\ref{lem:capacity-verify}. It yields \eqref{eq:bc}, then pathwise solvency
and global household optimality. The continuation argument in
Appendix~\ref{app:capacity-paste} also applies after conditioning on the initial
state and inherited menu.

\paragraph{State marginals.}
Evaluation at zero sends $\mathcal P_T$ to $\widehat\mu_T$ and is continuous in the joint path topology.
Hence every convergent subsequence of state marginals admits a further subsequence with a stationary
feasible path law inducing that marginal. If the distance in \eqref{eq:empirical-set} stayed positive
along any subsequence, tightness would give a further limit in $\mathcal S_{\rm stat}$, a contradiction.
The same reasoning applies to the expected measures.

\paragraph{Geometry of the limit set.}
For $\|f\|_\infty\le1$ and $h>0$,
\[
 |\widehat\mu_{T+h}(f)-\widehat\mu_T(f)|\le 2h/(T+h).
\]
This bound survives expectation. For either family the weak closure of each tail is connected as the
closure of a continuous image of an interval. It is compact because the state box is compact. The nested
intersection is nonempty, compact and connected. Continuous projection onto $(B,\lambda)$ maps it onto
the projected limit set by subsequence compactness. A finite connected set is a singleton, which implies
convergence here.
\end{proof}

\begin{proof}[Completion of the proof of Theorem~\ref{thm:stat-feas}]
By \eqref{eq:sr-ne} a feasible plan exists. Theorem~\ref{thm:sr-empirical} supplies at least one weak
limit and a stationary feasible law at each such limit. Its state marginal gives
\eqref{eq:empirical-main}.
\end{proof}

\subsection{Limit points of time-average interest rates}\label{app:rate-limits}
\begin{corollary}[A stationary representation of each limiting mean]\label{cor:rate-limits}
Under the hypotheses of Theorem~\ref{thm:stat-feas}, fix a feasible SR plan from any viable state.
Almost surely the set of subsequential limits of $D_T/T$ is
\[
 \left\{\bar r_\mu:\ \mathcal P_{T_n}\Rightarrow\mu
             \text{ for some }T_n\longrightarrow\infty\right\}.
\]
Each $\mu$ here is a stationary feasible path law, with $\bar r_\mu$ satisfying \eqref{eq:stationary-rate-interval}.
\end{corollary}
\begin{proof}
Work on the full-probability event of Theorem~\ref{thm:sr-empirical}. On the closed subspace where
$D_0=0$ and $D$ is Lipschitz with constant $L=\max_{r\in R}|r|$, the functional $G(Z)=D_1-D_0$ is
bounded and continuous in the local $J_1$ topology. It gives
\begin{align*}
 \int G\,d\mathcal P_T
 &=\frac{1}{T}\int_0^T(D_{s+1}-D_s)\,ds\\
 &=\frac{D_T}{T}+\frac{1}{T}\int_0^1
      (D_{T+v}-D_T-D_v)\,dv .
\end{align*}
The remainder has absolute value at most $L/T$. Thus along any subsequence with $\mathcal
P_{T_n}\Rightarrow\mu$ we have $D_{T_n}/T_n\to\int G\,d\mu=\bar r_\mu$. Conversely, along a subsequence
realizing any limiting rate, tightness supplies a further subsequence with convergent path laws. The
mean of that limit must equal the original limiting rate. This argument needs only cumulative interest,
since evaluation of an instantaneous rate need not be continuous under convergence of its integrals.
\end{proof}

\subsection{How optimal policies can have different empirical limits}\label{app:alternation-core}

The three-state example in Online Appendix~\ref*{app:sr-alternation}
satisfies nonemptiness directly, outside the fiscal coverage condition.
Feasibility pins debt at zero. At each entry into state 3 the promise
equals one, and two reset menus, $A$ and $B'$, tie for the maximum.
A fixed menu generates its own stationary law, $\mu_A$ or $\mu_{B'}$.

Prescribe $A$ and $B'$ on alternate calendar blocks, changing the active
menu only upon entry into state 3. If $\alpha_T$ is the share of
calendar time assigned to $A$, then almost surely
\[
 \widehat\mu_T=\alpha_T\mu_A+(1-\alpha_T)\mu_{B'}+o(1).
\]
The delay until the next entry has an exponential tail, so the cumulative
delay occupies a vanishing share of time for both schedules considered
here. Blocks beginning at $n^2$ give $\alpha_T\to1/2$. With blocks
beginning at $n!$, each new block eventually dominates all preceding
ones. The share approaches both zero and one along subsequences and,
by continuity, every value between them. Thus even from the same state
an optimal policy can have an entire segment of empirical limits.

\section{The value of an initial promise and the debt limit}\label{app:local}
We use the two-state calibration of Section~\ref{sec:common-zero-main}.
The first result varies initial debt near the first best. The second
holds initial conditions fixed and studies limits over time.
\subsection{The local value of choosing the initial promise}\label{app:baseline-slow}

Let $L(b)$ be the local branch of stationary promises through $L(B^*)=z$,
so that $H(L(b))=b A L(b)$. Fix the initial regime $i$ and put $d=b-B^*$.
Write $J_i^{\mathrm{inh}}(b)$ for the SR welfare supremum with
$\lambda_0=L_i(b)$ and $J_i^{0}(b)$ for the supremum with a free
initial promise. In both problems debt can move after entry.
Here the suprema range over admissible continuous-time SR plans with the
bounds of Section~\ref{sec:simulation}. For either problem a third-order
near-optimum has welfare within $C|d|^3$ of its own supremum for a fixed
constant $C$.

\begin{proposition}[Local cost of an inherited promise]\label{prop:baseline-slow}
As $b\to B^*$ from either side, there is a constant $\kappa_i>0$ such that
\begin{equation}\label{eq:baseline-local-cost}
\begin{aligned}
 \mathcal V^{FB}(i)-J_i^{\mathrm{inh}}(b)&=\kappa_i d^2+O(|d|^3),\\
 \mathcal V^{FB}(i)-J_i^{0}(b)&=\Theta(|d|^3).
\end{aligned}
\end{equation}
With a free initial promise, every third-order near-optimum on the
natural filtration starts at $\lambda_0=z_i B^*/b+O(|d|^{3/2})$.
For any fixed $T\ge0$, third-order near-optima satisfy
\begin{equation}\label{eq:baseline-local-gap}
 \E_i\int_T^{T+1}|B_t-B^*|^2\dd t
 \begin{cases}
 \ge c_0 d^2 & \text{with the inherited promise},\\
 = O_T(|d|^3) & \text{with a free initial promise}.
 \end{cases}
\end{equation}
The constant $c_0>0$ is independent of $T$. The required neighborhood
of $B^*$ may shrink with $T$.
\end{proposition}

\begin{proof}
\emph{A common estimate.}
For a real slope $\xi$ close to zero let $\ell_j(\xi)$ maximize
$F_j(\lambda)-\xi H_j(\lambda)$ on $K$ and define
\[
 h_j(\xi)=F_j(\ell_j(\xi))-\xi H_j(\ell_j(\xi)),\quad
 x(\xi)=R H(\ell(\xi)),\quad
 \beta_j(\xi)=x_j(\xi)/\ell_j(\xi).
\]
Here $\ell(0)=z$, $x(0)=B^* z$ and $\beta_j(0)=B^*$. Since
$H_j'>0$ and $Z_j=F_j'/H_j'$ has strictly negative derivative,
the maximizers are unique, interior and smooth for small $|\xi|$,
with $\ell_j'(0)=1/Z_j'(z_j)<0$. The support loss
$g_j(\xi,\lambda)=h_j(\xi)-F_j(\lambda)+\xi H_j(\lambda)$
is bounded above and below by positive constants times
$|\lambda-\ell_j(\xi)|^2$ uniformly on $K$. Indeed its second derivative
at the minimizer is $-H_j'(\ell_j)Z_j'(\ell_j)>0$, and compactness gives
the bounds away from the minimizer.

For any admissible plan $\pi$, the fiscal identity \eqref{eq:PV} gives
\[
 \mathcal L_\xi(\pi)
 :=\xi\,\E_i X_0+[Rh(\xi)]_i-J(\pi)
 =\E_i\int_0^\infty e^{-\rho t}g_{I_t}(\xi,\lambda_t)\dd t .
\]
The conditional version expresses $X_t-x_{I_t}(\xi)$ as the discounted
conditional integral of $H_{I_u}(\lambda_u)-H_{I_u}(\ell_{I_u}(\xi))$.
By Jensen's inequality and the Lipschitz bound on $H$,
\[
 \E_i|X_t-x_{I_t}(\xi)|^2\le C_1 e^{\rho t}\mathcal L_\xi(\pi).
\]
Using $B=X/\lambda$ and $\min K>0$ then gives
\begin{equation}\label{eq:baseline-window-estimate}
 \E_i\int_T^{T+1}\left(|B_t-\beta_{I_t}(\xi)|^2+
 |\lambda_t-\ell_{I_t}(\xi)|^2\right)\dd t
 \le C_2 e^{\rho(T+1)}\mathcal L_\xi(\pi).
\end{equation}

\emph{Free initial choice.}
At $\xi=0$ the loss is exactly the gap from first-best welfare.
Use the curve $\beta_a$ in Online Appendix~\ref*{app:bridge}, taking $a$ of the same sign as $d$ and fixing
$|a|$ sufficiently large. Since $\beta_a'(0)=-B^*>0$, we start with $|y|=O(|d|)$. The one-sided velocity
tends to $-H_j'(z_j)/(2a)$ in regime $j$, so each regime moves toward zero at speed bounded away from
zero. Uniformly for small $|d|$, rates lie strictly between $\rho/p$ and $r_+$ and all promises are
interior. Lemma~\ref*{lem:exist-household-verify} applies. This path reaches the first best in time
$O(|d|)$ with promise deviations of order at most $|d|$, so its loss is $O(|d|^3)$. Conversely, let
$M_B'>0$ bound the
absolute speed of debt, uniformly by compact promises, fiscal valuation
and the rate bounds. For $0\le t\le |d|/(2M_B')$ the debt gap is at
least $|d|/2$. Apply \eqref{eq:baseline-window-estimate} at $T=0$ to
obtain a positive lower bound proportional to $|d|^3$ on the loss of
any feasible plan. The same estimate at general $T$ gives the free
case in \eqref{eq:baseline-local-gap}. The pointwise bound for $X$ at
zero gives $b\lambda_0=B^*z_i+O(|d|^{3/2})$ for a nonrandom
initial promise.

\emph{The support slope for an inherited promise.}
Write $D_H=\operatorname{diag}(H_j'(z_j))$. The matrix
$D_H-B^*A$ is strictly row diagonally dominant with nonpositive
off-diagonal entries and has a nonnegative inverse with positive
diagonal. Since $Az=(r_j^*z_j)_j>0$, the implicit function theorem gives
a smooth branch with $L'(B^*)=(D_H-B^*A)^{-1}Az>0$. It is feasible
locally by strict interiority and $\min_j r_j^*>\rho/p$. Put
$X^G(b)=bL(b)=R H(L(b))$. Then
\[
 (X^G)'(B^*)=R D_H L'(B^*)>0,\qquad
 x'(0)=R D_H\ell'(0)<0,\qquad
 \beta_j'(0)=\frac{x_j'(0)-B^*\ell_j'(0)}{z_j}<0 .
\]
Choose $\xi$ uniquely near zero by $x_i(\xi)=X_i^G(b)$. Thus
$\xi=\eta_i d+O(d^2)$ with $\eta_i=(X_i^G)'(B^*)/x_i'(0)<0$.
At this slope the upper bound on inherited welfare is
$\xi x_i(\xi)+[Rh(\xi)]_i=[RF(\ell(\xi))]_i$.

\emph{An implementable policy close to the support bound.}
We show that the loss from this bound is $O(|\xi|^3)$ under SR.
Choose $0<a_-<a_+$ so that all numbers $-\beta_j'(0)$ and
$-1/\eta_i$ lie strictly between them. For small nonzero $\xi$, the
interval $J_\xi=\{B^*-a\xi:a_-\le a\le a_+\}$ contains $b$ and both
$\beta_j(\xi)$ with margins proportional to $|\xi|$. All estimates below are uniform across histories and spells.

Use the same slope throughout. At the start of a spell in $k$, with
other regime $j$, let $E=X_{\rm entry}=x_k(\xi)+e$. Initially $e=0$.
Lock $\theta=x_j(\xi)/E$ and put $\alpha=\rho+q_k(1-\theta)$. This ratio is positive and bounded near
the first best since $x_j(0)=B^*z_j<0$ for each $j$.
Define $\bar\ell$ by
\[
 H_k(\bar\ell)=\alpha E=H_k(\ell_k(\xi))+(\rho+q_k)e .
\]
Locally $\bar\ell-\ell_k(\xi)=O(|e|)$. Choose $m>0$ such that
$m H_k'(z_k)>r_k^*$ in each regime and choose $v>0$ so small that
$r_k^*\pm v/z_k$ both lie strictly between $\rho/p$ and $r_+$.
With $Y=X-E$ and $D=\lambda-\bar\ell-mY$, take
\[
 \dot D=-v\operatorname{sgn}D,\qquad
 \dot Y=\alpha Y-[H_k(\lambda)-H_k(\bar\ell)],\qquad
 r=\alpha-(m\dot Y+\dot D)/\lambda .
\]
Hold $D=0$ once it reaches zero. These equations implement both state
equations. A jump delivers $X^+=x_j(\xi)+\theta Y^-$, hence the new
entry error is $e^+=\theta Y^-$.

Suppose first that $B_{\rm entry}\in J_\xi$ and $|e|\le|\xi|$.
Then $Y_{\rm entry}=0$ and $D_{\rm entry}=O(|\xi|)$. For the secant
slope $h$ of $H_k$ between $\bar\ell$ and $\lambda$,
$\dot Y=-(mh-\alpha)Y-hD$ with $mh-\alpha$ uniformly positive near
the first best. Up to any exit from this neighborhood,
\[
 |Y|\le (\sup h)\int_0^\infty (|D_{\rm entry}|-vt)_+\dd t
 \le C_3|\xi|^2 .
\]
Since $\lambda=\bar\ell+mY+D$, this bound prevents exit for sufficiently
small $|\xi|$. Taking $M>C_3\sup\theta$ and shrinking $|\xi|$ until
$M|\xi|^2\le|\xi|$ shows that the sharper bound $|e|\le M|\xi|^2$
is preserved after any jump, provided entry debt stays in $J_\xi$.

Under this sharper bound, at the edges of $J_\xi$,
\[
 D=\ell_k(\xi)\frac{\beta_k(\xi)-B}{B}+O(|\xi|^2).
\]
It is negative at the lower edge and positive at the upper one.
For $D\ne0$, the budget gives
$\dot B=(vB^*/z_k)\operatorname{sgn}D+O(|\xi|)$, strictly inward at
both edges. At $D=0$ debt lies within $O(|\xi|^2)$ of $\beta_k(\xi)$.
Debt continuity at jumps closes the induction. The promise remains
interior and the rates remain uniformly above $\rho/p$ and below
$r_+$. Lemma~\ref*{lem:exist-household-verify} verifies household optimality
and solvency.

Each spell has a promise deviation from $\ell_k(\xi)$ of order
$O(|\xi|)$ for at most $O(|\xi|)$ units of time, followed by a
deviation of order $O(|\xi|^2)$. The expected discounted count of
spell starts is at most $1+\max_j q_j/\rho$ by compensation.
Hence $\mathcal L_\xi=O(|\xi|^3)$ for this policy.

\emph{Welfare and debt adjustment.}
The inherited supremum is therefore within $O(|\xi|^3)$ of
$[RF(\ell(\xi))]_i$. A Taylor expansion at the first best, using
$F'_j(z_j)=0$ and $F_j''(z_j)<0$, gives \eqref{eq:baseline-local-cost} with
\[
 \kappa_i=-\tfrac12\eta_i^2\sum_j R_{ij} F_j''(z_j)\ell_j'(0)^2>0.
\]
Every third-order near-optimum at the inherited promise has
$\mathcal L_\xi=O(|d|^3)$. Meanwhile
$\min_j|\beta_j(\xi)-B^*|\ge c|d|$ for a fixed $c>0$.
Apply the triangle inequality in mean square to
\eqref{eq:baseline-window-estimate}. For each fixed $T$, taking $|d|$
sufficiently small yields the inherited bound with $c_0=c^2/4$.
\end{proof}

\paragraph{The order of limits.}
Since $|L_i(b)-z_i|=O(|d|)$, an estimate of the form
$\E_i|B_t-B^*|^2\le C e^{-\nu t}(|d|^2+|L_i(b)-z_i|^2)$
with common $C,\nu>0$ would contradict the inherited lower bound
by taking $T$ large and then $|d|$ small. This rules out a uniform
local exponential rate of attraction in mean square for such
near-optimal policies, including the optimizers guaranteed by Theorems~\ref{thm:sr-attainment}
and~\ref{thm:sr-embedded-dpp}.
This argument alone does not determine long-run behavior at a fixed nonzero initial gap. We next
identify what a convergent marginal value would imply in that case.

\subsection{Marginal values, taxes and debt under the physical law}\label{app:physical-limit}

We prove Proposition~\ref{prop:physical-limit} under the two-state calibration of
Section~\ref{sec:common-zero-main}. Unless otherwise indicated, conditional expectations use $\Pp$. With
$A=\rho\Id-Q$ and $R=A^{-1}$, put
\[
 \ell_i(\xi)=Z_i^{-1}(\xi),\qquad
 \beta_i(\xi)=\frac{[R H(\ell(\xi))]_i}{\ell_i(\xi)},\qquad
 \mathcal I=Z_L(K)\cap Z_H(K).
\]
For arguments outside $Z_i(K)$, first project onto that interval. The inverses are Lipschitz because
$Z_i'$ is continuous and strictly negative on $K$. Here $\beta_i(\xi)$ is the debt implied by fiscal
valuation if the marginal value stays at $\xi$ in both regimes.

\begin{lemma}[A common debt at a common marginal value]\label{lem:tax-identification}
For $\xi\in\mathcal I$, $\beta_L(\xi)=\beta_H(\xi)$ holds exactly when $\xi=0$. In that case $\beta_L(0)=\beta_H(0)=B^*=-3$.
\end{lemma}
\begin{proof}A common $\xi$ gives a common net wage $w=1-\tau$. Define $c_i=c_i(w)$ by
$\gamma_\ell c_i^\sigma(c_i+g_i)^\chi=w$. Thus $\ell_i=c_i^{-\sigma}$,
$S_i=(1-w)c_i-wg_i$ and $c_L>c_H$. Put $u=\log(\ell_H/\ell_L)$ and
\[
 r_L(w)=\rho+q_L(1-e^u),\qquad r_H(w)=\rho+q_H(1-e^{-u}).
\]
If $\beta_L=\beta_H=b$, then $H(\ell)=bA\ell$, so $S_i=b r_i(w)$. In particular,
\begin{equation}
 0=r_H S_L-r_L S_H
   =(1-w)(r_Hc_L-r_Lc_H)-w(g_Lr_H-g_Hr_L).
 \label{eq:common-wage-test}
\end{equation}
At $w=1$, the calibration gives $r_i(1)=g_i/3$ and $b=-3$. We bound the two
terms in \eqref{eq:common-wage-test} for $w\ne1$.

For $\sigma=1.5$, $\chi=0.72$, $\gamma_\ell=0.5$, $(g_L,g_H)=(0.14,0.35)$ and
$\rho=0.05$, one has $0<q_L<0.05$ and $0.98<q_H<1$. These inequalities follow by
bracketing the two zero-tax roots in $(1.32259,1.32260)$ and $(1.26219,1.26220)$
and using $q_i=(\rho-g_i/3)/(z_j/z_i-1)$. Throughout the segment from $w$ to $1$,
consumption lies in $[0.9,1.45]$ and $0<w<1.4$. Implicit differentiation in $g$ gives
\[
 u(w)=\int_{g_L}^{g_H}
 \frac{\sigma\chi}{(\sigma+\chi)c(w,g)+\sigma g}\dd g,\qquad
 0.060<u<0.103,\qquad
 \left|\frac{\mathrm du}{\mathrm d\log w}\right|\leq u/\sigma .
\]
Indeed $c(w,g)$ decreases in $g$ and $0<\partial\log c/\partial\log w\leq1/\sigma$.
Consequently $r_Hc_L-r_Lc_H\geq0.9(r_H-r_L)
\geq0.9(0.98)(1-e^{-0.060})>0.051$. Since $g_Lr_H-g_Hr_L$ vanishes at $w=1$,
\[
 w|g_Lr_H-g_Hr_L|
 \leq 1.4(0.14+0.35\cdot0.05e^{0.103})\frac{0.103}{1.5}|w-1|
 <0.016|w-1|,
\]
where $w|\log w|\leq\max(1,w)|w-1|$. The equality in \eqref{eq:common-wage-test} forces $w=1$, hence $\xi=0$.
\end{proof}

\begin{proof}[Proof of Proposition~\ref{prop:physical-limit}]
\emph{Conditional tail oscillations.}
For any bounded right-continuous adapted process $U$, define
$O_t(U)=\sup_{s,v\ge t}|U_s-U_v|$. On the event where $U$ converges,
$\E_t O_t(U)\to0$ almost surely along rational times. To see this, for each
integer $n\le t$, use $\E_t O_t(U)\le\E_t O_n(U)$. The right side is a
bounded martingale converging to $O_n(U)$, which is $\mathcal F_\infty$-measurable.
Take the upper limit in $t$ and then let $n$ increase.

\emph{From $Z$ to $B$.} The fiscal identity \eqref{eq:PV} gives
\[
 \lambda_t B_t=\E_t\int_0^\infty e^{-\rho s}H_{I_{t+s}}(\lambda_{t+s})\dd s .
\]
Replacing $\lambda_{t+s}=\ell_{I_{t+s}}(Z_{t+s})$ by $\ell_{I_{t+s}}(Z_t)$
in this integral gives $[RH(\ell(Z_t))]_{I_t}$ in conditional expectation.
The Lipschitz bounds and $\lambda_t\geq\underline\lambda>0$ imply
\[
 |B_t-\beta_{I_t}(Z_t)|\leq C\,\E_t O_t(Z).
\]
On the event $Z_t\to\xi_\infty$, both regimes recur almost surely. Hence
$\xi_\infty\in\mathcal I=\bigcap_i Z_i(K)$ and $B_t-\beta_{I_t}(\xi_\infty)\to0$,
first at rational times and then, by right continuity, at all times.
Debt is continuous across arbitrarily late switches. Thus
$\beta_L(\xi_\infty)=\beta_H(\xi_\infty)$. Lemma~\ref{lem:tax-identification} gives $\xi_\infty=0$
and $B_t\to B^*$. Equation \eqref{eq:main-marginal-ratio} identifies $Z_t\to0$ with $\tau_t\to0$.

\emph{From $B$ to $Z$.} Put $Y_t=\lambda_t B_t-B^* z_{I_t}$ and let $a_t$ be the
secant slope of $H_{I_t}$ between $\lambda_t$ and $z_{I_t}$ divided by $-B^*$.
Use the derivative at equality. Because $B$ is continuous, the budget and
\eqref{eq:unres-euler} imply that $X_t=\lambda_t B_t$ has drift
$\rho X_{t-}-H_{I_{t-}}(\lambda_{t-})$, as in \eqref{eq:x-dynamics}. Subtracting the dynamics
of $B^* z_{I_t}$ and using $H(z)=B^* A z$ yields
\[
 \mathrm dY_t=[(\rho+a_t)Y_t-a_t\lambda_t(B_t-B^*)]\dd t+\mathrm dM_t^Y.
\]
Here $a_t$ is positive and bounded, $Y$ is bounded by fiscal valuation, and
the jump integrals are martingales on finite horizons. Discount at $\rho+a_t$,
condition and send the terminal date to infinity. This gives
$|Y_t|\le C(|B_t-B^*|+\E_t O_t(B))$. Thus $Y_t\to0$ on $\{B_t\to B^*\}$,
using right continuity again. Since $B^*\ne0$, $\lambda_t-z_{I_t}\to0$
and $Z_t\to0$. \end{proof}

\paragraph{Pricing and physical probabilities.}
Suppose $\Lambda$ and $\Lambda Z$ are $\Pp$-martingales on every
finite horizon, as in the proof of Theorem~\ref{thm:boundary} under
uniform slack. By \eqref{eq:main-densities}, $Z$ is then a bounded
martingale under each $\mathbb Q_T$. If these laws extend to a common
law $\mathbb Q$ on the infinite path space, martingale convergence gives
\begin{equation}\label{eq:pricing-limit}
 Z_t\longrightarrow Z_\infty\quad\mathbb Q\text{-a.s. and in }L^1(\mathbb Q),
 \qquad Z_t=\E^{\mathbb Q}[Z_\infty\mid\mathcal F_t].
\end{equation}
A zero limit under $\mathbb Q$ would therefore imply $Z_t=0$ at every
date. Equivalence of the two laws on each finite horizon need not
extend to $\mathcal F_\infty$.

At a switch $i\to j$, $\Lambda_t/\Lambda_{t-}=\theta_{ij,t}$,
so the intensity changes from $q_i$ under $\Pp$ to $q_i\theta_{ij,t}$
under $\mathbb Q_T$. Write
$\Delta_{ij}Z_t=Z_j(\theta_{ij,t}\lambda_{t-})-Z_i(\lambda_{t-})$.
Adding the physical compensator to the no-switch drift in
\eqref{eq:var7} gives the physical drift
$q_i(1-\theta_{ij,t})\Delta_{ij}Z_t$, which can be nonzero.
At a binding constraint the costate identity in
\eqref{eq:main-costate} itself needs separate justification.

\paragraph{A finite-horizon implication.}
Consider a feasible policy under this calibration. Let $\Lambda$ be as in \eqref{eq:main-densities}. If
$\Lambda$ and $\Lambda Z$ are $\Pp$-martingales on every finite horizon, then $Z_t=0$ and $B_t=B^*$ at
all dates almost surely. This implication can be proved without extending the pricing laws to an
infinite horizon.

\begin{proof} Following Appendix~\ref{app:var7}, let $d$ be either
$\inf_t\operatorname{ess\,inf}Z_t$ or $\sup_t\operatorname{ess\,sup}Z_t$.
Select dates $t_n$ and events $E_n\in\mathcal F_{t_n}$ of positive probability on which
$|Z_{t_n}-d|\le 1/n$ and $I_{t_n}=i$ for a fixed $i$, passing to a subsequence.
Write $\E_n=\E^{\Pp}[\,\cdot\mid E_n]$. For $0\le s\le L$ the density ratio
is bounded below by $c_L>0$. Since $Z-d$ has one sign, the martingale identities give
\[
 c_L\E_n|Z_{t_n+s}-d|\le
 \E_n\left[\frac{\Lambda_{t_n+s}}{\Lambda_{t_n}}|Z_{t_n+s}-d|\right]
 =\E_n|Z_{t_n}-d|\le 1/n.
\]
For fixed $s>0$ each state has positive probability, so $d\in\mathcal I$.
In \eqref{eq:PV}, replace future promises by $\ell_{I}(d)$, using this estimate on
bounded intervals and discounting the remaining tail. It follows that
$\E_n|B_{t_n+s}-\beta_{I_{t_n+s}}(d)|\to0$ for each $s\ge0$. Debt has bounded
speed $C_B$ by the budget equation and compactness. Conditioning on $I_{t_n+s}=j$,
whose probability is $(e^{sQ})_{ij}>0$, gives $|\beta_j(d)-\beta_i(d)|\le C_Bs$
in the limit. Send $s\downarrow0$. Lemma~\ref{lem:tax-identification} forces both extremes to equal zero.
Right continuity and fiscal valuation complete the proof. \end{proof}

\clearpage
\subsection{Debt adjustment near the first best}\label{app:local-figure}
\begingroup
\centering\singlespacing
\captionsetup{type=figure}
\makebox[\linewidth][c]{\includegraphics[width=.865\paperwidth,%
  height=.805\textheight,keepaspectratio]{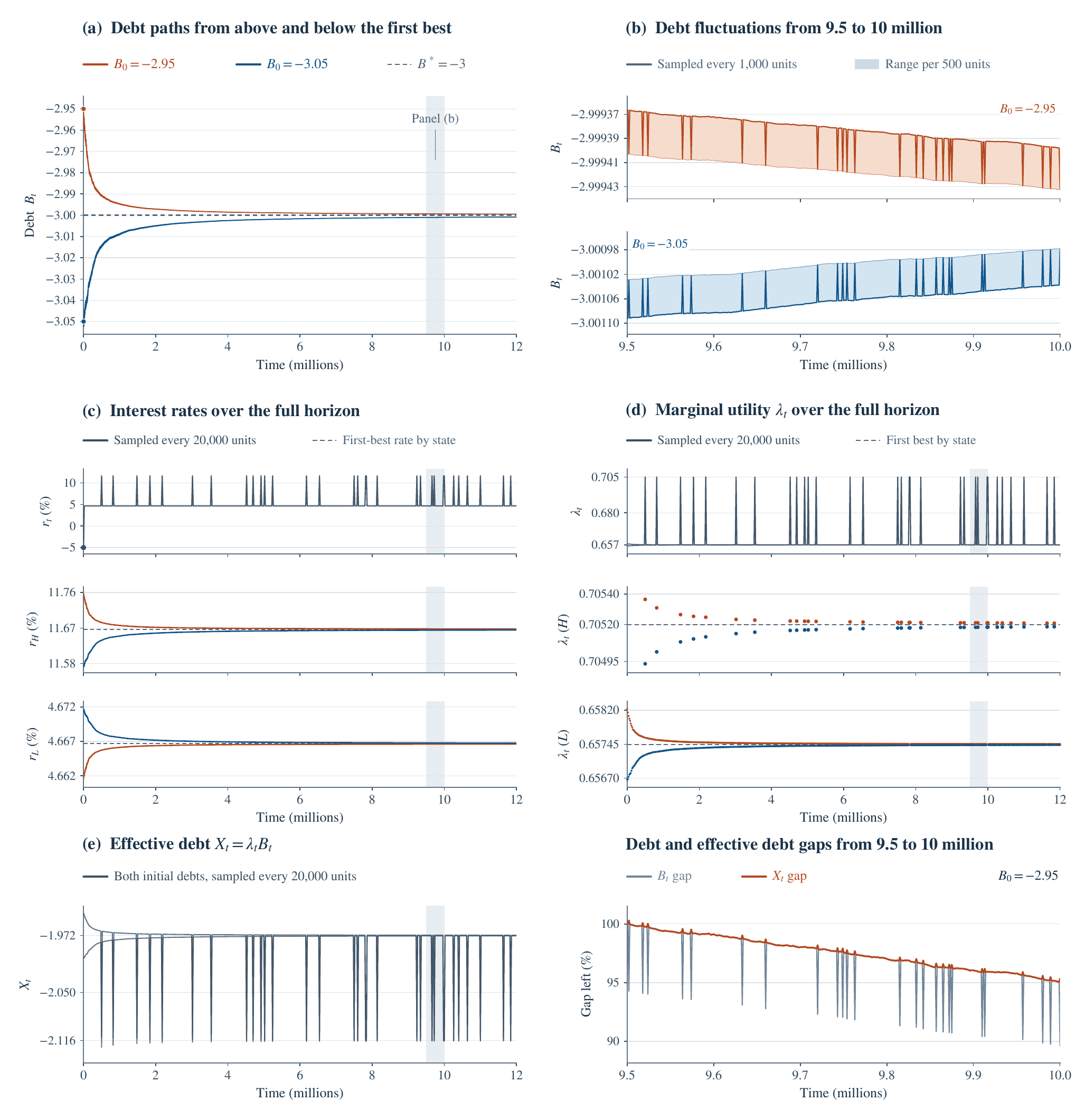}}\par
\captionsetup{font=small}
\caption{Adjustment near the first best. Both paths in Section~\ref{sec:baseline-local}
start in $L$ with inherited promises and share a spending history. Panel (b)
enlarges the shaded interval in (a). Panel (c) shows sampled rates and rates
after each initial adjustment. Panel (d) groups marginal utility by state.
Panel (e) shows $X_t$ on the left. On the right, for $b=-2.95$, the gaps
$B_t-B^*$ and $X_t-z_{I_t}B^*$ each equal 100 after normalization at
$t=9.5$ million (Online Appendix~\ref*{app:local-computation}).}
\label{fig:local-convergence}
\endgroup
\end{document}